\pdfoutput=1
\documentclass[aps,prl,reprint,superscriptaddress,floatfix]{revtex4-2}
\usepackage{amsmath,amssymb,bm,graphicx}
\usepackage{xcolor}
\usepackage[colorlinks=true,linkcolor=blue!50!black,citecolor=blue!50!black,urlcolor=blue!50!black]{hyperref}
\graphicspath{{figures/}}
\newcommand{\Tr}{\operatorname{Tr}}
\newcommand{\sgn}{\operatorname{sgn}}
\newcommand{\bsig}{\bm{\sigma}}
\newcommand{\Ssec}[1]{SM Sec.~\ref{S-#1}}
\newcommand{\id}{\openone}
\newcommand{\Meq}[1]{Eq.~(\ref{eq:#1})}
\newcommand{\Mfig}[1]{Fig.~\ref{fig:#1}}

\newcommand{\Mapp}[1]{Appendix~\ref{app:#1} of the main text}

\begin{document}

\title{Imaging the Superconducting Gap Sign via Spin-Resolved Tunneling around a Single Magnetic Atom}

\author{Payman Kazemikhah}
\email{payman@princeton.edu}
\affiliation{Laboratory for Topological Quantum Matter and Advanced Spectroscopy, Department of Physics, Princeton University, Princeton, NJ, USA.}
\affiliation{Department of Chemistry, Princeton University, Princeton, NJ, USA.}
\author{Xiangyu Luo}
\affiliation{Laboratory for Topological Quantum Matter and Advanced Spectroscopy, Department of Physics, Princeton University, Princeton, NJ, USA.}
\author{Byunghoon Kim}
\affiliation{Laboratory for Topological Quantum Matter and Advanced Spectroscopy, Department of Physics, Princeton University, Princeton, NJ, USA.}
\affiliation{Department of Chemistry, Princeton University, Princeton, NJ, USA.}
\author{Yu-Peng Zhu}
\affiliation{Laboratory for Topological Quantum Matter and Advanced Spectroscopy, Department of Physics, Princeton University, Princeton, NJ, USA.}
\author{Ruolun Zhang}
\affiliation{Laboratory for Topological Quantum Matter and Advanced Spectroscopy, Department of Physics, Princeton University, Princeton, NJ, USA.}
\author{Md. Shafayat Hossain}
\affiliation{Quantum Materials Intelligence \& Nano Devices (QMIND) Lab, Department of Materials Science and Engineering, University of California Los Angeles (UCLA), CA, USA.}
\author{M. Zahid Hasan}
\email{mzhasan@princeton.edu}
\affiliation{Laboratory for Topological Quantum Matter and Advanced Spectroscopy, Department of Physics, Princeton University, Princeton, NJ, USA.}
\date{\today}

\begin{abstract}
The superconducting gap can change sign between different parts of the Fermi surface. This sign structure constrains the pairing mechanism and, in topological superconductors, can determine the topological invariant. However, conventional scanning tunneling microscopy, despite its atomic resolution, cannot directly resolve these signs. Here we establish a theoretical method that images the relative gap sign between Fermi pockets using spin-resolved tunneling around a single magnetic adatom. Reversing the tunneling bias and tip magnetization separates the measured spectra into four charge and spin channels with distinct energy symmetries. Superconducting coherence factors make the charge and spin responses depend in opposite ways on the relative sign. For weak scattering, a ratio of the four channel signals at the wave vectors that connect the pockets therefore cancels the unknown couplings of the tip and the adatom. This ratio exceeds one for equal signs and falls below one for opposite signs. Exact scattering calculations on random band structures show that the reading survives moderate scattering, where about 98\% of the assigned signs are correct. We further extend the framework from signs to arbitrary phase differences between the gaps of different pockets and to topological invariants. Where vortex-core states are resolved, their spectra also reveal the chirality of chiral superconductors. These results open a route to phase-sensitive imaging of superconducting pairing and topology at the atomic scale.
\end{abstract}

\maketitle

The phase of the superconducting order parameter carries information about how electrons pair and, in certain superconductors, decides whether the paired state is topological. In multiband superconductors, spin-fluctuation-mediated pairing favors opposite gap signs on Fermi pockets connected by the dominant fluctuation wave vector, as in the $s_\pm$ state proposed for iron-based superconductors~\cite{Mazin2008,Kuroki2008,Hirschfeld2011}. Conventional phonon-mediated pairing instead generally favors sign-preserving $s_{++}$ order. In time-reversal-invariant superconductors with spin-split Fermi surfaces, the relative signs of the gaps can determine the $\mathbb{Z}_2$ topological invariant~\cite{QHZ2010,Qi2009,SatoFujimoto2009,SatoAndo2017}. Resolving this sign structure is therefore central to both problems.

However, measuring the gap sign remains difficult. Phase-sensitive Josephson experiments established the sign-changing $d$-wave order parameter in cuprates~\cite{VanHarlingen1995,TsueiKirtley2000}, but require specially designed junctions and probe spatially averaged phase differences. Scanning tunneling microscopy (STM), a central probe of topological quantum materials~\cite{HasanKane2010,YinPanHasan2021}, instead resolves superconducting spectra with atomic precision. Quasiparticle interference (QPI) reveals the momentum structure of the gap~\cite{Hoffman2002,McElroy2003,WangLee2003}. The local density of states, however, primarily measures the gap magnitude, leaving its sign hidden in the coherence factors of scattering processes. Existing approaches, including field-dependent QPI~\cite{Hanaguri2009,Hanaguri2010,Nagai2012}, phase-referenced QPI~\cite{Hirschfeld2015,Martiny2017,Altenfeld2018,Du2018}, and comparisons with neutron scattering~\cite{Das2012}, extract this information indirectly. Their interpretation can depend on a model of impurity scattering. Magnetic and potential scatterers have opposite coherence factors, a contrast proposed as a QPI signature of $s_\pm$ pairing~\cite{WangZhaiLee2010,SykoraColeman2011}. In zero field, however, an unpolarized tip does not detect magnetic scattering at first order~\cite{SykoraColeman2011}. Magnetic adatoms, which create Yu-Shiba-Rusinov states~\cite{Yu1965,Shiba1968,Rusinov1969,Yazdani1997,Balatsky2006,Heinrich2018} and can be examined with spin-polarized STM~\cite{Wiesendanger2009,Cornils2017}, offer both responses at one defect. To our knowledge, their charge and spin responses have not been combined to determine the gap sign.

\begin{figure*}[t]
\includegraphics[width=\textwidth]{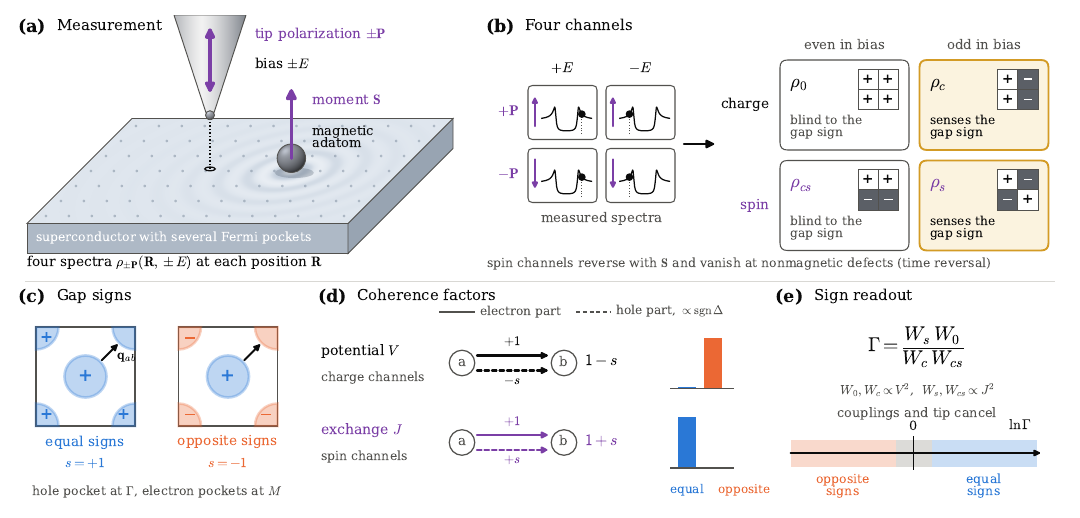}
\caption{\textbf{Four tunneling channels at a magnetic adatom reveal the relative gap sign.}
(a) A spin-polarized tip with reversible polarization $\pm\mathbf P$ measures tunneling spectra at biases $\pm E$ around an adatom with magnetic moment $\mathbf S$.
(b) Sums and differences of the four spectra isolate charge and spin channels with definite bias parity (sign matrices).
(c) Fermi pockets with equal ($s=+1$) or opposite ($s=-1$) superconducting gap signs.
(d) Potential scattering couples electron and hole components with opposite signs, whereas exchange scattering couples them with the same sign. The relative gap sign enters through the hole component and gives the coherence factors $1-s$ and $1+s$ at the gap edge.
(e) The double ratio $\Gamma=W_sW_0/(W_cW_{cs})$ of Fourier-space channel intensities cancels the common tip and impurity coupling factors. Positive and negative $\ln\Gamma$ identify equal- and opposite-sign gaps. Gray, no assignment. The sign dependence is shown at first order.}
\label{fig:concept}
\end{figure*}

Here we establish a phase-sensitive tunneling method that reveals the relative gap sign between two Fermi pockets from spin-resolved spectra around a single magnetic adatom (Fig.~\ref{fig:concept}). Superconducting coherence factors make potential and exchange scattering respond in opposite ways to this sign. At first order, a double ratio of the Fourier-space intensities of four charge and spin channels then cancels the unknown impurity and tip coupling strengths. Exact $T$-matrix calculations on random band structures test this reading beyond first order. We further extend the framework to arbitrary phase differences between pocket gaps, topological invariants, and chiral superconductors (Table~\ref{tab:inv}). Derivations and numerical tests are in the End Matter and the Supplemental Material (SM)~\cite{SM}.

Consider a superconductor with multiple Fermi pockets and a magnetic adatom described by a potential $V$ and exchange coupling $J$ to a static classical moment $\mathbf S$. A normal-metal tip with spin polarization $\mathbf P$ measures a differential conductance proportional to the spin-resolved local density of states $\rho_{\mathbf P}(\mathbf R,E)$ at position $\mathbf R$ and bias $E/e$~\cite{Tersoff1985}. Particle-hole symmetry relates the spectrum at negative energy to the hole contribution at positive energy, with the spin reversed (App.~\ref{app:formalism}). Sums and differences of the spectra at $\pm\mathbf P$ and $\pm E$ therefore isolate four charge and spin channels [Fig.~\ref{fig:concept}(b)]. For $E>0$ the spectra are exactly
\begin{equation}
\begin{aligned}
\rho_{s'\mathbf P}(s_EE)={}&\rho_0(E)+s_E\,\rho_c(E)\\
&+s'|\mathbf P|\,[s_E\,\rho_s(E)+\rho_{cs}(E)],
\end{aligned}
\label{eq:channels}
\end{equation}
where $s',s_E=\pm1$ specify the tip polarization and bias direction, and all four channels are evaluated at the positive energy $E$. This decomposition holds for arbitrary defect potentials, disorder, and spin-orbit coupling. The charge channels $\rho_0$ and $\rho_c$, even and odd under bias reversal, are the sum and difference of the electron and hole densities~\cite{Hirschfeld2015}. The spin channels $\rho_s$ and $\rho_{cs}$, odd and even, are those of the spin densities along $\hat{\mathbf P}$.

Time reversal reverses both the adatom moment $\mathbf S$ and the tip polarization $\mathbf P$. For a time-reversal-invariant host, including arbitrary spin-orbit coupling and nonmagnetic disorder, the two measurements are therefore identical:
\begin{equation}
\rho_{\mathbf P}(\mathbf R,E;\mathbf S)=\rho_{-\mathbf P}(\mathbf R,E;-\mathbf S).
\label{eq:parity}
\end{equation}
This relation holds at every energy and to all orders in $V$ and $J$, even when the tip exerts an exchange field (App.~\ref{app:trs}). Both spin channels therefore reverse sign with the adatom moment and vanish at a nonmagnetic defect in a time-reversal-invariant host. Conversely, a spin signal at a nonmagnetic defect, in zero field and without magnetic order, reveals broken time-reversal symmetry, provided spin-orbit coupling or triplet pairing permits it (\Ssec{sec:trsb}).

If two pockets are not coupled, their phases can be changed independently without affecting any tunneling spectrum. A normal-metal tip, which records only electron and hole densities, then gains no information about their relative phase, as we show with the Fisher-information inequalities of Refs.~\cite{Braunstein1994,Petz1996} (\Ssec{sec:disc}). A magnetic adatom removes this ambiguity, because it scatters quasiparticles between pockets $a$ and $b$ and lets the two gap regions interfere. This requires adatom matrix elements between the orbitals of the two pockets and a tip that couples to both orbitals (\Ssec{sec:orbitals}). The gap sign then appears in the Fourier transforms of the channel maps near $\mathbf q_{ab}$, which connects the pocket centers [Fig.~\ref{fig:concept}(c)].

Consider first-order scattering between the two pockets (App.~\ref{app:born}). Near the gap edge a quasiparticle is an equal mixture of an electron and a hole, and its hole part carries the sign of the gap. A potential couples to charge, and the two parts carry opposite charges, so it scatters them with opposite signs. An exchange field couples to spin, and both parts carry the same spin, so it scatters them with the same sign. For pockets of equal sign the two contributions cancel for the potential and add for the exchange field, and for opposite signs the reverse holds [Fig.~\ref{fig:concept}(d)]. At the edge of two equal gaps $\rho_c$ is therefore proportional to $1-s$ and $\rho_s$ to $1+s$, where $s=\pm1$ is the relative sign. The energy-even channels do not depend on $s$ at this order, because the sign-dependent parts of the electron and hole contributions cancel. For triplet pairing, $\rho_s\propto1+s\cos2\theta$ instead, with $\theta$ the angle between $\mathbf S$ and the gap vector $\mathbf d$, so the contrast vanishes for a moment perpendicular to $\mathbf d$ (App.~\ref{app:born}).

\begin{table}[b]
\caption{\textbf{Relative phases that each tunneling reference determines.}
Regions $i$ and $j$ have the relative gap sign $s=\sgn(\Delta_i\Delta_j)$ or, for complex gaps, the relative phase $\phi=\arg(\Delta_j/\Delta_i)$. Here $\delta_\pm$ are the gaps on the two helicity bands, $\chi$ is the superconducting chirality, and $B$ is the applied magnetic field.}
\label{tab:inv}
\begin{ruledtabular}
\begin{tabular}{p{0.44\columnwidth}p{0.44\columnwidth}}
\textbf{Tunneling measurement} & \textbf{Information obtained} \\
Normal-metal tip, disconnected pockets
    & Relative gap phase inaccessible \\
Unpolarized tip, nonmagnetic defect
    & Gap sign $s$, requiring a defect model \\
Spin-polarized tip, magnetic adatom
    & $s=\sgn(\ln\Gamma)$ from interpocket scattering \\
Spin-polarized tip, complex pairing
    & $\cos\phi$ from a calibrated response \\
Spin-polarized tip, Rashba superconductor
    & $\sgn(\delta_+\delta_-)$ with a band model \\
Spin-polarized tip, nonmagnetic defect
    & $\sin\phi\neq0$, requiring spin-orbit coupling or triplet pairing \\
Resolved vortex-core spectra at $\pm B$
    & Chirality relative to field, $\sgn(\chi B)$ \\
\end{tabular}
\end{ruledtabular}
\end{table}

For each channel $X$ we sum the squared Fourier amplitude of its map over interpocket vectors near $\mathbf q_{ab}$ and over energies from the gap edge upward. The resulting intensities $W_X$ form the double ratio
\begin{equation}
\Gamma=\frac{W_s\,W_0}{W_c\,W_{cs}}.
\label{eq:gamma}
\end{equation}
To first order in scattering, the charge intensities $W_0$ and $W_c$ scale as $V^2$, whereas the spin intensities $W_s$ and $W_{cs}$ scale as $(J\hat{\mathbf P}\cdot\mathbf S)^2$. When potential and exchange scattering share the same orbital structure, as for an adatom level hybridized with both pockets, their orbital and tip factors also cancel. The coherence factors give $\ln\Gamma>0$ for equal-sign gaps and $\ln\Gamma<0$ for opposite-sign gaps [Fig.~\ref{fig:concept}(e)]. In the first-order interpocket limit, reversing the relative gap sign exactly inverts the ratio, $\Gamma(-s)=1/\Gamma(s)$ (App.~\ref{app:born}). Fourier intensities do not depend on the adatom position or on the sign of its moment, so adatoms of one species can be combined.

\begin{figure*}[t]
\includegraphics[width=\textwidth]{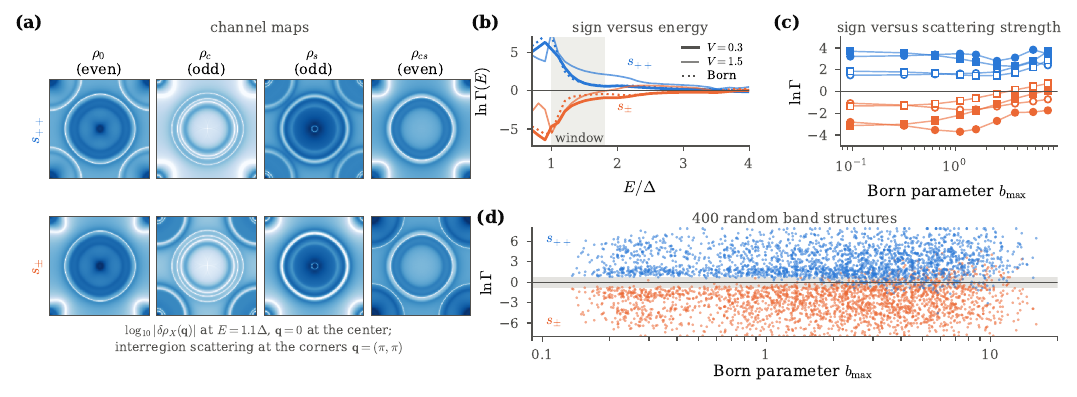}
\caption{\textbf{The double ratio reads the sign correctly beyond weak scattering.} Two-pocket model with the exact $T$ matrix ($160\times160$ sites, $\eta=0.1\Delta$, $J=0.6V$, \Ssec{sec:models}). (a)~Channel maps in momentum space at $E=1.1\Delta$ for $V=0.5$. (b)~$\ln\Gamma$ versus energy for $V=0.3$ (thick) and $1.5$ (thin), and at first order (dotted). (c)~$\ln\Gamma$ summed over the window versus $b_{\max}$, for hole and electron pockets (circles) and two electron pockets (squares), with gap ratios 1 (filled) and 0.7 (open). (d)~$\ln\Gamma$ near $\mathbf q_{ab}$ for the 400 random models not used to choose the rule, at six defect strengths. Gray, no assignment.}
\label{fig:bench}
\end{figure*}

Near the gap edge the enhanced density of states amplifies scattering and can invalidate first-order theory (\Ssec{sec:edge}). We therefore use the exact $T$ matrix. The largest Born parameter $b_{\max}$ in the energy window measures the scattering strength, and first-order theory requires $b_{\max}<1$. With a hole pocket at the zone center and an electron pocket at the corner, higher-order scattering makes all four channel maps sensitive to the gap sign [Fig.~\ref{fig:bench}(a)]. Nevertheless, $\ln\Gamma$ retains the correct sign up to $1.8\Delta$, even for strong scattering, but can reverse between $1.9\Delta$ and $3.4\Delta$ [Fig.~\ref{fig:bench}(b)]. Integrating from $\Delta$ to $1.8\Delta$ preserves the correct sign up to $b_{\max}\approx8$. For two electron pockets, the limits are $b_{\max}\approx5.7$ for equal gaps and $2.5$ for a gap ratio of $0.7$ [Fig.~\ref{fig:bench}(c)].

We next test random two-pocket band structures with gap ratios from 0.5 to 2. Summing over all interpocket wave vectors reads both signs correctly in 97\% of the calculations for hole and electron pockets with comparable gaps and $b_{\max}\le1$. Over all models with $b_{\max}\le2.5$ this fraction is only 87\% (\Ssec{sec:ensemble}). Nearly all errors misidentify $s_\pm$ as $s_{++}$ because intrapocket and multiple scattering introduce a predominantly positive offset in $\ln\Gamma$, which is weakest near $\mathbf q_{ab}$. We therefore restrict the Fourier sum to vectors within $0.5/a$ of $\mathbf q_{ab}$, about half the typical pocket radius, with $a$ the lattice constant. The energy window starts at the smaller gap. Chosen on half of 800 random models and tested on the other half, this rule identifies 99.0\% of gap signs for $b_{\max}\le2.5$, against 92.6\% for all interpocket vectors. Requiring $|\ln\Gamma|>0.8$ raises the accuracy to 99.8\% and assigns 93\% of the signs [Fig.~\ref{fig:bench}(d), \Ssec{sec:refined}]. For stronger scattering 94\% of the assigned signs are correct.

These models use one orbital matrix for potential and exchange. With two unrelated matrices, 97\% of the assigned signs are correct for one adatom and 99.8\% when two adatom species agree (\Ssec{sec:assumptions}). Spin-orbit coupling and temperatures up to $k_BT=0.1\Delta_{\max}$ hardly change the accuracy, while gap ratios above 3 often prevent an assignment.

When the pockets shrink by factors of two or three, the scattering offset reappears near the gap edge, reducing the restricted-vector rule's accuracy to 96\% and 90\%. A window from $1.4\Delta_{\max}$ to $1.8\Delta_{\max}$ over all interpocket vectors restores 98\% accuracy for $|\ln\Gamma|>0.4$ (\Ssec{sec:pockets}). Choosing between the two rules by the mean pocket radius $\bar k$, which QPI measures, assigns 91\% of the signs of 600 further models. Of these, 98.3\% are correct, and 95.5\% for $\bar k<0.3/a$ (\Ssec{sec:choice}). With more than two pockets, each pair is read at its own interpocket vector (\Ssec{sec:threepockets}). On a single connected Fermi surface, as in a $d$-wave superconductor, some vectors do not preserve the sign contrast (\Ssec{sec:dwave}).

\begin{figure}[t]
\includegraphics[width=\columnwidth]{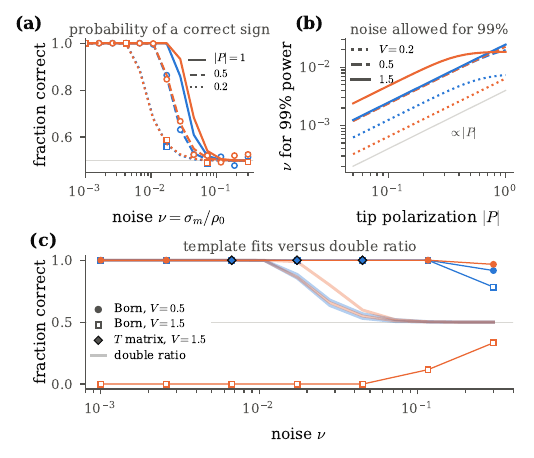}
\caption{\textbf{Noise allowed for a reliable sign reading.}
Results for a two-pocket superconductor using $128\times128$ spatial pixels and nine energies. Blue and orange denote $s_{++}$ and $s_\pm$ pairing, respectively.
(a) Probability of correctly identifying the gap sign at $V=0.5$ as a function of normalized measurement noise $\nu=\sigma_m/\rho_0$, for tip polarizations $|\mathbf P|=1$, $0.5$, and $0.2$. Analytical predictions from Eq.~(\ref{eq:power}) (lines) agree with Monte Carlo simulations (symbols).
(b) Maximum noise compatible with 99\% sign-detection probability versus tip polarization.
(c) Accuracy of fits with first-order templates (circles and squares) and exact $T$-matrix templates (diamonds), and of the double ratio (thick curves), at $|\mathbf P|=0.5$.}
\label{fig:stats}
\end{figure}

For random measurement noise, white with standard deviation $\sigma_m$ per pixel and energy, the probability of a correct sign follows from the means and variances of the channel intensities (App.~\ref{app:stats}).  For $V=0.5$, $|\mathbf P|=0.5$, nine energies and $128\times128$ pixels, a correct sign with probability 0.99 requires $\sigma_m\le0.012\,\rho_0$, with $\rho_0$ the density of states at $1.2\Delta$ [Fig.~\ref{fig:stats}(a)]. The allowed noise grows linearly with $|\mathbf P|$ for weakly polarized tips [Fig.~\ref{fig:stats}(b)]. Over the random models the median requirement is $0.0024\,\rho_0$, and $0.0011\,\rho_0$ for small pockets (\Ssec{sec:randompower}). For strong scattering, fits with first-order templates pick the wrong sign, unlike the double ratio [Fig.~\ref{fig:stats}(c)]. A 5\% gain difference or a misregistration of $0.05a$ between the maps of the two tip polarizations shifts $\ln\Gamma$ by less than 1 without changing its sign (\Ssec{sec:noise}).

Self-consistent gap suppression at the adatom, further adatoms and larger lattices never turned a correct sign with $b_{\max}\le2.5$ into a wrong one (\Ssec{sec:selfconsistent}). Nonmagnetic defects in the field of view do harm, because by time reversal they add charge but almost no spin intensity (\Ssec{sec:defects}).

For a general relative phase $\phi$, the energy-odd intensities depend on $\cos\phi$. A calibration curve computed with the exact $T$ matrix and accurate band parameters reads $\cos\phi$ to about $\pm0.01$ near $\phi=\pi/2$ at $\sigma_m=0.002\,\rho_0$ (\Ssec{sec:phase}).

\begin{figure}[t]
\includegraphics[width=\columnwidth]{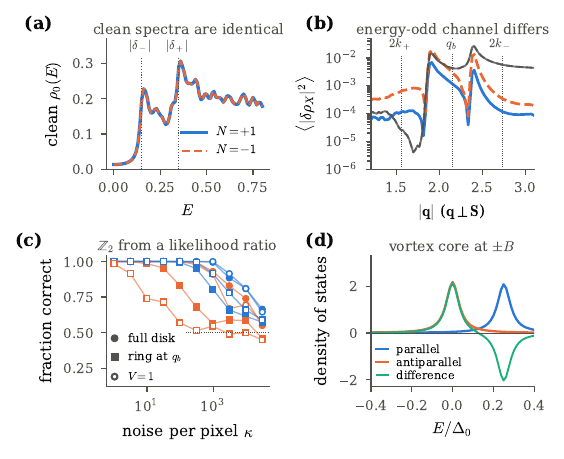}
\caption{\textbf{The four channels read the $\mathbb Z_2$ invariant, and vortex spectra the chirality.} (a) to (c)~Rashba superconductor ($\alpha=0.6$) with $(\Delta_s,\Delta_p)=(0.25,0.10)$, $N=+1$ (blue), and $(0.10,0.25)$, $N=-1$ (orange), which have equal $|\delta_\pm|$. (a)~Clean local spectra. (b)~First-order radial profiles of $\rho_c$ (color) and $\rho_0$ (gray) for $\mathbf q\perp\mathbf S$, with $q_b=k_++k_-$. (c)~Fraction of correct $N$ from the likelihood-ratio test versus the noise variance $\kappa$, for $0.1<|\mathbf q|<3$ (circles) or near $q_b$ (squares), at $V=0.3$ (filled) and $1$ (open). (d)~Density of states at a vortex center in a chiral $p$-wave superconductor, for vorticity parallel or antiparallel to the chirality.}
\label{fig:topo}
\end{figure}

In a two-dimensional superconductor with Rashba spin-orbit coupling $\alpha$ and both singlet ($\Delta_s$) and triplet ($\Delta_p$) pairing~\cite{GorkovRashba2001,Frigeri2004}, the two helicity bands carry the gaps $\delta_\pm=\Delta_s\pm\Delta_p$. Both helicity Fermi surfaces enclose the zone center, so $N=\sgn(\delta_+\delta_-)$ is the $\mathbb Z_2$ invariant, and $N=-1$ marks a topological superconductor~\cite{QHZ2010,SatoFujimoto2009}. Clean local spectra are the same for $N=\pm1$ [Fig.~\ref{fig:topo}(a)]. The spin texture of the helicity bands~\cite{Strozecka2011} makes their energy-odd channels differ by factors of 2.5 to 10 [Fig.~\ref{fig:topo}(b)]. A likelihood-ratio test with templates for both values assigns $N$ [Fig.~\ref{fig:topo}(c)]. With exact templates it is correct in 99.9\% of 600 random Rashba superconductors, at a noise variance of 100 times the mean charge intensity (\Ssec{sec:helicity}).

Vortex-core spectra also reveal the handedness of a chiral superconducting order parameter, if the core states are resolved. For $\Delta_{\mathbf k}\propto\sin k_x+i\chi\sin k_y$, time reversal reverses both the chirality $\chi$ and the magnetic field $B$, so local tunneling can give their relative orientation. A field along $+\hat{\mathbf z}$ creates vortices with winding $n_v=-\sgn B$, whose zero modes carry angular momentum $\ell=(n_v+\chi)/2$~\cite{Volovik1999,ReadGreen2000,KallinBerlinsky2016}. When the vortex winding opposes the chirality, $\ell=0$ and a zero-bias peak appears at the vortex center, whereas the reversed field produces a node. The contrast between the fields reaches a factor of 45 [Fig.~\ref{fig:topo}(d)] and gives the correct $\sgn(\chi B)$ in all 400 calculations on 100 random models (\Ssec{sec:chiral}).

These predictions can be tested with established spin-polarized STM in four steps (\Ssec{sec:protocol}). (i) Verify in zero field that the spin channels of an antiferromagnetic tip vanish at a nonmagnetic defect. (ii) Acquire constant-height maps at both tip polarizations and biases $\pm E$ around isolated magnetic adatoms, away from nonmagnetic defects. A small field can hold the moment, which must not follow the tip. Reversing this field~\cite{WangD2021} is then equivalent to reversing the tip (\Ssec{sec:trs}). (iii) Check that the charge channel shows the interpocket scattering contours. Then evaluate $\Gamma$ with the rule chosen by $\bar k$, and assign the sign only above its threshold. (iv) Repeat with a second adatom species and a narrower energy window. The sign of $\ln\Gamma$ must not change.

Iron-based superconductors are natural first platforms. FeSe and LiFeAs contain hole and electron pockets, (Li,Fe)OHFeSe only electron pockets, and existing QPI measurements~\cite{Sprau2017,Chi2014,Du2018} provide direct benchmarks. Ba$_{1-x}$K$_x$Fe$_2$As$_2$, with reported time-reversal-symmetry breaking~\cite{Grinenko2020}, provides a test of complex pairing phases (\Ssec{sec:protocol}).

More broadly, this approach extracts superconducting phase information from local spectra without a specially fabricated junction. It opens a route to following the gap, its relative phase and its topological character near defects, interfaces, and vortices. Extending the four channels to zero-energy bound states, such as Majorana zero modes, is a natural direction for future work.

\section*{Data availability}
The data that support the findings of this article are available from the authors upon reasonable request.

\bibliography{references}

\section*{End Matter}
\setcounter{secnumdepth}{1}
\makeatletter
\let\SMsave@hangfrom@section\@hangfrom@section
\let\SMsave@sectioncntformat\@sectioncntformat
\makeatother
\appendix

\section{Formalism and the four channels}\label{app:formalism}
We use the Balian-Werthamer spinor $(c_{\uparrow},c_{\downarrow},c^\dagger_{\downarrow},-c^\dagger_{\uparrow})$ for each orbital~\cite{BalianWerthamer1963}, with Pauli matrices $\tau$ in Nambu and $\bsig$ in spin space. In this basis spin operators act as $\tau_0\otimes\bsig$ on electrons and holes alike. The Bogoliubov-de Gennes Hamiltonian is $H=\tau_z\otimes h_e+\tau_0\otimes h_o+(\tau_+\otimes D+\mathrm{H.c.})$, with $\tau_\pm=(\tau_x\pm i\tau_y)/2$. Here $h_e$ and $h_o$ are the parts of the normal-state Hamiltonian that are even and odd under time reversal $\Theta=i\sigma_yK$, and $D$ is the pairing matrix. The adatom enters as $U=V\tau_z+J\tau_0\,\mathbf S\cdot\bsig$. The gauge rotation $e^{i\theta\tau_z/2}$ maps $D\to e^{i\theta}D$, so only relative phases between regions $i$ and $j$ of the Fermi surface are physical, and for real gaps $s=\sgn(\Delta_i\Delta_j)$ (\Ssec{sec:conv}).

A normal-metal tip with polarization $\mathbf P$ and a real orbital filter $F$ measures~\cite{Tersoff1985}
\begin{equation}
\rho_{\mathbf P}(\mathbf R,E)=-\frac1\pi\,\mathrm{Im}\Tr\bigl[P_e\otimes F\otimes(1+\mathbf P\cdot\bsig)\,G(\mathbf R,\mathbf R;E)\bigr],
\label{eq:tip}
\end{equation}
with $P_e=(1+\tau_z)/2$ and $G$ the retarded Green function. Particle-hole symmetry $\Xi=\tau_y\sigma_yK$ gives $G(-E)=-U_\Xi G(E)^*U_\Xi^\dagger$ with $U_\Xi=\tau_y\sigma_y$. Under this map the operators $X=\tau_0,\ \tau_z,\ \tau_0\hat{\mathbf P}\cdot\bsig,\ \tau_z\hat{\mathbf P}\cdot\bsig$, each multiplied by $F$, are even, odd, odd and even in energy. With $\rho_X=-(2\pi)^{-1}\mathrm{Im}\Tr[X\,G(\mathbf R,\mathbf R;E)]$ at $E>0$, this gives Eq.~(\ref{eq:channels}) for any $H$ (\Ssec{sec:channels}). The weight $P_e$ selects the electron part of the states. At $-E$ the same weight measures the hole part of the states at $+E$, with $\hat{\mathbf P}\cdot\bsig$ reversed, which is the statement of the main text.

\section{Time reversal}\label{app:trs}
For an antiunitary operation $A=U_AK$, the Green function of $AHA^{-1}$ is $U_AG_H^{T}U_A^\dagger$. Hence $\rho_W[AHA^{-1}]=\rho_{A^{-1}WA}[H]$ for any Hermitian weight $W$, at every energy (\Ssec{sec:trs}). For $A=\Theta$ the adatom term maps from $\mathbf S$ to $-\mathbf S$. An exchange field of the tip, $c\,\tau_0\otimes w\otimes\mathbf P\cdot\bsig$, maps from $\mathbf P$ to $-\mathbf P$, and so does the tip weight for real $F$. A host invariant under $\Theta$ therefore gives Eq.~(\ref{eq:parity}). An applied field $\mathbf B$ is reversed as well, so $\rho_{-\mathbf P}(\mathbf S,\mathbf B)=\rho_{\mathbf P}(-\mathbf S,-\mathbf B)$. Reversing the field together with the moment that it holds thus replaces the reversal of the tip. Without spin-orbit coupling and with singlet pairing, a spin rotation by $\pi$ about an axis perpendicular to $\mathbf P$ gives the same null at nonmagnetic defects. This holds even when time reversal is broken, as in an $s+is$ state. A spin signal at a nonmagnetic defect thus requires broken time reversal together with spin-orbit coupling or triplet pairing. Applied to the relative phase $\phi$, the same map makes the tip-even data even and the tip-odd data odd in $\epsilon=\phi-\pi$. Only the spin channels therefore detect a small $\epsilon$ at linear order (\Ssec{sec:trsb}).

\section{First order and the double ratio}\label{app:born}
Consider first order in $U$, singlet gaps, and scattering from $\mathbf k$ in region $i$ to $\mathbf k'=\mathbf k-\mathbf q$ in region $j$. Each channel map is then a sum over $\mathbf k$ of a numerator divided by $(z^2-E_{\mathbf k}^2)(z^2-E_{\mathbf k'}^2)$, with $z=E+i0$ and $E_{\mathbf k}$ the quasiparticle energy. The numerators are (\Ssec{sec:born})
\begin{equation}
\begin{aligned}
N_{0,cs}&=z(\xi+\xi')\pm i\,\mathrm{Im}\,\Delta_i^*\Delta_j,\\
N_{c,s}&=z^2+\xi\xi'\mp\mathrm{Re}\,\Delta_i^*\Delta_j,
\end{aligned}
\label{eq:numerators}
\end{equation}
with the normal-state energies $\xi=\xi_{\mathbf k}$ and $\xi'=\xi_{\mathbf k'}$, the upper signs for $\rho_0$ and $\rho_c$, and the factor $V$ for the charge and $J\hat{\mathbf P}\cdot\mathbf S$ for the spin channels. The imaginary parts vanish for real gaps, and for complex gaps they cancel between the processes $i\to j$ and $j\to i$ of inversion-symmetric bands. The energy-even channels therefore do not depend on the relative phase. At the edge of two equal gaps, $\xi=\xi'=0$ and $z^2=|\Delta_i\Delta_j|$ on the Fermi surfaces, the charge numerator vanishes for equal signs and the spin numerator for opposite signs. These are the coherence factors of Fig.~\ref{fig:concept}(d).

For real gaps, reversing the sign exchanges the energy-odd kernels $K_\pm$, whose numerators are $z^2+\xi\xi'\pm|\Delta_i\Delta_j|$. Suppose that the summed vectors receive only scattering between the two regions and that the exchange vertex is $\zeta$ times the potential vertex. The intensities are then $W_0=V^2\Sigma_e$, $W_{cs}=(\zeta J\hat{\mathbf P}\cdot\mathbf S)^2\Sigma_e$, $W_c=V^2\Sigma_{-s}$ and $W_s=(\zeta J\hat{\mathbf P}\cdot\mathbf S)^2\Sigma_s$, where $\Sigma_e$ and $\Sigma_\pm$ are the summed squares of the kernels. Hence $\Gamma(s)=\Sigma_s/\Sigma_{-s}$ and $\Gamma(-s)=1/\Gamma(s)$ (\Ssec{sec:gamma}). Near the gap edge $|K_+|>|K_-|$, so $\ln\Gamma>0$ for equal signs. Scattering within one region adds terms that do not depend on $s$. They shift $\ln\Gamma(s_{++})+\ln\Gamma(s_\pm)$ away from zero, mostly to positive values, which is the offset discussed in the main text.

Consider triplet pairing along a common unit vector $\hat{\mathbf n}$, $D=d\,\hat{\mathbf n}\cdot\bsig$. The spin trace of the exchange vertex is then $\Tr[(\hat{\mathbf P}\cdot\bsig)(\hat{\mathbf n}\cdot\bsig)(\mathbf S\cdot\bsig)(\hat{\mathbf n}\cdot\bsig)]/2=2(\hat{\mathbf P}\cdot\hat{\mathbf n})(\mathbf S\cdot\hat{\mathbf n})-\hat{\mathbf P}\cdot\mathbf S$ instead of $\hat{\mathbf P}\cdot\mathbf S$. For $\hat{\mathbf P}\parallel\mathbf S$ this multiplies the gap term of $N_s$ by $\cos2\theta$, with $\theta$ the angle between $\mathbf S$ and $\hat{\mathbf n}$, while $N_c$ keeps its form. A moment along $\hat{\mathbf n}$ gives the singlet result. For a moment perpendicular to $\hat{\mathbf n}$, $N_s$ and $N_c$ coincide, and $\Gamma=1$ at first order, so the rule assigns no sign rather than a wrong one (\Ssec{sec:triplet}).

\section{Statistics of the sign}\label{app:stats}
Let each of the four spectra carry independent white noise of standard deviation $\sigma_m$ per pixel and energy. The channels of Eq.~(\ref{eq:channels}) then carry independent noise, with variance $\sigma_m^2/4$ for the charge and $\sigma_m^2/4|\mathbf P|^2$ for the spin channels. After subtraction of the noise floor, the intensities $\tilde W_X$ are unbiased, with variances $v_X$ given in \Ssec{sec:stats}. The sign is read from $\tilde D=\tilde W_s\tilde W_0-\tilde W_c\tilde W_{cs}$, which is defined for every noise realization, unlike $\ln\tilde\Gamma$. Its mean is $D=W_sW_0-W_cW_{cs}$, and its variance is $\sigma_D^2=v_sv_0+v_sW_0^2+v_0W_s^2+v_cv_{cs}+v_cW_{cs}^2+v_{cs}W_c^2$. In the Gaussian approximation the probability of a correct sign is
\begin{equation}
P_{\rm correct}=\Phi\bigl(|D|/\sigma_D\bigr),
\label{eq:power}
\end{equation}
with $\Phi$ the standard normal distribution function. It agrees with Monte Carlo simulations and is conservative where the probability is high [Fig.~\ref{fig:stats}(a)]. This model describes the random error of the measurement. Correlated noise and systematic differences between the maps of the two tip polarizations are treated in \Ssec{sec:noise}.

\clearpage
\onecolumngrid
\makeatletter
\let\@hangfrom@section\SMsave@hangfrom@section
\let\@sectioncntformat\SMsave@sectioncntformat
\@removefromreset{equation}{section}
\def\theequation@prefix{}
\makeatother
\setcounter{secnumdepth}{2}
\setcounter{section}{0}
\setcounter{subsection}{0}
\setcounter{equation}{0}
\setcounter{figure}{0}
\setcounter{table}{0}
\renewcommand{\thesection}{S\arabic{section}}
\renewcommand{\thesubsection}{\Alph{subsection}}
\renewcommand{\theequation}{S\arabic{equation}}
\renewcommand{\thefigure}{S\arabic{figure}}
\renewcommand{\thetable}{S\arabic{table}}
\renewcommand{\theHsection}{S\arabic{section}}
\renewcommand{\theHsubsection}{S\arabic{section}.\Alph{subsection}}
\renewcommand{\theHequation}{S\arabic{equation}}
\renewcommand{\theHfigure}{S\arabic{figure}}
\renewcommand{\theHtable}{S\arabic{table}}
\raggedbottom
\begin{center}
{\large\bfseries Supplemental Material for ``Imaging the Superconducting Gap Sign via Spin-Resolved Tunneling around a Single Magnetic Atom''}
\end{center}
\medskip
\noindent This Supplemental Material gives the derivations behind the main text, the models and numerical methods, the tests of the sign rule and of its extensions over random band structures, and the limitations of the method. Equations, figures, sections and tables carry the prefix S. Unprefixed numbers refer to the main text, and equation numbers with a letter refer to its End Matter. As in the main text, STM stands for scanning tunneling microscopy and QPI for quasiparticle interference.

\section{Conventions and symmetries}\label{S-sec:conv}
We set $\hbar=1$ and write energies in units of the nearest-neighbor hopping. For each site and orbital we use the Balian-Werthamer spinor $\Psi=(c_{\uparrow},c_{\downarrow},c^\dagger_{\downarrow},-c^\dagger_{\uparrow})^T$~\cite{BalianWerthamer1963}. Matrices act on Nambu $\otimes$ orbital $\otimes$ spin space, in this order, with Pauli matrices $\tau_a$ and $\sigma_a$ ($a=0,x,y,z$). The second-quantized Hamiltonian is $\mathcal H=\frac12\Psi^\dagger H\Psi$ up to a constant. Let $h=h_e+h_o$ be the normal-state Hamiltonian, with
\begin{equation}
h_e=\tfrac12\bigl(h+\sigma_yh^*\sigma_y\bigr),\qquad h_o=\tfrac12\bigl(h-\sigma_yh^*\sigma_y\bigr)
\label{S-eq:heho}
\end{equation}
its parts that are even and odd under time reversal (complex conjugation acts on all indices, including sites). In the Balian-Werthamer basis the hole components transform with $i\sigma_y$, so the hole block of the normal part is $-\sigma_yh^*\sigma_y=-h_e+h_o$. The pairing term $\frac12\sum c^\dagger_\alpha(D\,i\sigma_y)_{\alpha\beta}c^\dagger_\beta+\mathrm{H.c.}$ defines the pairing matrix $D$, with $D=\psi$ for singlet and $D=\mathbf d\cdot\bsig$ for triplet pairing. Together this gives the Hamiltonian of \Mapp{formalism},
\begin{equation}
H=\tau_z\otimes h_e+\tau_0\otimes h_o+\tau_+\otimes D+\tau_-\otimes D^\dagger,\qquad \tau_\pm=\tfrac12(\tau_x\pm i\tau_y).
\label{S-eq:H}
\end{equation}
The antisymmetry of the pair wave function, $(D\,i\sigma_y)^T=-D\,i\sigma_y$, is equivalent to $\sigma_yD^T\sigma_y=D$, and therefore to $D^\dagger=\sigma_yD^*\sigma_y$. For a singlet gap $D=\Delta$ the pairing part is $\mathrm{Re}\Delta\,\tau_x-\mathrm{Im}\Delta\,\tau_y$. In this basis spin operators act on both Nambu components in the same way, $\tau_0\otimes\bsig$. This expresses a physical fact. A Bogoliubov quasiparticle of a singlet superconductor has a definite spin, which its electron part and its hole part share, while the two parts carry opposite charges.

Time reversal, particle-hole conjugation and global gauge rotations are
\begin{equation}
\Theta=U_TK,\quad U_T=\tau_0\otimes\id\otimes i\sigma_y,\qquad
\Xi=U_\Xi K,\quad U_\Xi=\tau_y\otimes\id\otimes\sigma_y,\qquad
U_\theta=e^{i\theta\tau_z/2}\otimes\id\otimes\id .
\label{S-eq:symops}
\end{equation}
With $\sigma_y\bsig^*\sigma_y=-\bsig$, $\tau_y\tau_z\tau_y=-\tau_z$ and $\tau_y\tau_+\tau_y=-\tau_-$ one finds $\Xi H\Xi^{-1}=U_\Xi H^*U_\Xi^\dagger=-H$ for every $H$ of the form~\eqref{S-eq:H}. Time reversal $\Theta H\Theta^{-1}$ maps $h_o\to-h_o$ and $D\to\sigma_yD^*\sigma_y$, and the gauge rotation $U_\theta HU_\theta^\dagger$ maps $D\to e^{i\theta}D$. Time reversal therefore holds when $h_o=0$ and $D=\sigma_yD^*\sigma_y$, with complex conjugation acting on the site indices as well. A singlet gap $\psi_{ij}=\psi_{ji}$ must then be real in the site basis, so that $\psi_{\mathbf k}=\psi_{-\mathbf k}$ is real. A triplet gap $\mathbf d_{ij}=-\mathbf d_{ji}$ must be imaginary in the site basis, which makes $\mathbf d_{\mathbf k}=-\mathbf d_{-\mathbf k}$ real in momentum space. A point defect with potential $V$ and exchange coupling $J$ to a classical moment $\mathbf S$ is
\begin{equation}
U=V\,\tau_z\otimes V_{\rm orb}\otimes\sigma_0+J\,\tau_0\otimes J_{\rm orb}\otimes\mathbf S\cdot\bsig ,
\label{S-eq:defect}
\end{equation}
with real symmetric orbital matrices. Its scalar part is even and its magnetic part odd under $\Theta$. A Zeeman field enters like the magnetic part, and it is part of $h_o$.

A region is a set of orbitals or of bands, for example one Fermi pocket, with gap $\Delta_i$. The global gauge freedom makes only relative phases $\phi_{ij}=\arg(\Delta_j/\Delta_i)$ physical. When time reversal holds, all gaps are real up to one global phase, and $s_{ij}=\sgn(\Delta_i\Delta_j)=e^{i\phi_{ij}}$ is the relative sign. For spin-split bands the band gap must be defined with the time-reversed partner state. Following Qi, Hughes and Zhang~\cite{QHZ2010}, $\delta_{\lambda\mathbf k}=\langle\Theta\psi_{\lambda\mathbf k}|\Delta|\psi_{\lambda\mathbf k}\rangle$ does not depend on the phase of the band state, and $N=\prod_\lambda[\sgn\delta_\lambda]^{m_\lambda}$ is the $\mathbb Z_2$ invariant of a time-reversal-invariant superconductor in two dimensions, with $m_\lambda$ the number of time-reversal-invariant momenta enclosed by Fermi surface $\lambda$. For the Rashba model of \Mfig{topo}, the pairing $D=\Delta_s+\Delta_p\hat{\mathbf g}_{\mathbf k}\cdot\bsig$ commutes with the helicity projectors, and $\delta_\lambda=\Delta_s+\lambda\Delta_p$ (Sec.~\ref{S-sec:helicity}).

\section{The four tunneling channels}\label{S-sec:channels}
A normal-metal tip with a flat density of states, polarization $\mathbf P$ ($|\mathbf P|\le1$) and overlaps $w_o$ with the sample orbitals $o$ at the site under the apex measures, at zero temperature~\cite{Tersoff1985},
\begin{equation}
\frac{dI}{dV}(eV=E)\propto\rho_{\mathbf P}(\mathbf R,E)=-\frac1\pi\,\mathrm{Im}\Tr\bigl[W_{\mathbf P}\,G(\mathbf R,\mathbf R;E+i\eta)\bigr],\qquad
W_{\mathbf P}=P_e\otimes F\otimes(\sigma_0+\mathbf P\cdot\bsig),
\label{S-eq:tip}
\end{equation}
with $P_e=(\tau_0+\tau_z)/2$ and the orbital filter $F=\sum_{\rm tip\ orbitals}w\,w^T$, a real symmetric matrix for real overlaps. We write $\hat{\mathbf P}=\mathbf P/|\mathbf P|$.

Particle-hole symmetry relates the Green functions at opposite energies. For $z=E+i\eta$ and every $H$ of the form~\eqref{S-eq:H},
\begin{equation}
G(-E+i\eta)=-U_\Xi\,G(E+i\eta)^*\,U_\Xi^\dagger .
\label{S-eq:phsG}
\end{equation}
This follows from $H^*=-U_\Xi^\dagger HU_\Xi$, which gives $G(z)^*=(z^*-H^*)^{-1}=U_\Xi^\dagger(z^*+H)^{-1}U_\Xi=-U_\Xi^\dagger G(-z^*)U_\Xi$, with $-z^*=-E+i\eta$. The relation holds for any disorder, defect, spin-orbit coupling and magnetism, for the exact $T$ matrix, and for any self-energy $\Sigma$ with $\Sigma(-E)=-U_\Xi\Sigma(E)^*U_\Xi^\dagger$, in particular for a constant broadening. Physically, a tunneling event at $-E$ removes an electron, which is the same as adding the hole part of a state at $+E$.

This relation fixes the energy parity of each channel. For Hermitian $X$ define $\rho_X(E)=-(2\pi)^{-1}\mathrm{Im}\Tr[XG(\mathbf R,\mathbf R;E+i\eta)]$. Equation~\eqref{S-eq:phsG} and $\mathrm{Im}\Tr[AB^*]=-\mathrm{Im}\Tr[A^*B]$ give
\begin{equation}
\rho_X(-E)=\rho_{\bar X}(E),\qquad \bar X=\bigl(U_\Xi^\dagger XU_\Xi\bigr)^* .
\label{S-eq:parity}
\end{equation}
For $X=\tau_a\otimes F\otimes\sigma_b$ with real $F$ one has $\bar X=\epsilon_a\epsilon_b X$, with $\epsilon_0=1$ and $\epsilon_z=-1$ for $\tau_a$, and $\epsilon_0=1$ and $\epsilon_{x,y,z}=-1$ for $\sigma_b$, because $(\sigma_y\sigma_b\sigma_y)^*=-\sigma_b$ for $b=x,y,z$. The four operators
\begin{equation}
X_0=\tau_0\otimes F\otimes\sigma_0,\quad X_c=\tau_z\otimes F\otimes\sigma_0,\quad X_s=\tau_0\otimes F\otimes\hat{\mathbf P}\cdot\bsig,\quad X_{cs}=\tau_z\otimes F\otimes\hat{\mathbf P}\cdot\bsig
\label{S-eq:Xops}
\end{equation}
are therefore even, odd, odd and even in energy. In words, $\rho_0$ and $\rho_c$ are the sum and the difference of the electron and hole densities, and $\rho_s$ and $\rho_{cs}$ the sum and the difference of the electron and hole spin densities along $\hat{\mathbf P}$.

The measured spectra then separate into four channels. Since $W_{\mathbf P}=\frac12(X_0+X_c)+\frac12|\mathbf P|(X_s+X_{cs})$, the spectrum at $+E$ is $\rho_{\mathbf P}(E)=\rho_0+\rho_c+|\mathbf P|(\rho_s+\rho_{cs})$ with $\rho_X\equiv\rho_X(E)$. The parities~\eqref{S-eq:parity} and the spectrum of the reversed tip then give \Meq{channels}. Its inversion is
\begin{equation}
\begin{aligned}
\rho_0&=\tfrac14\bigl[\rho_{\mathbf P}(E)+\rho_{\mathbf P}(-E)+\rho_{-\mathbf P}(E)+\rho_{-\mathbf P}(-E)\bigr], &
\rho_c&=\tfrac14\bigl[\rho_{\mathbf P}(E)-\rho_{\mathbf P}(-E)+\rho_{-\mathbf P}(E)-\rho_{-\mathbf P}(-E)\bigr],\\
\rho_s&=\tfrac{1}{4|\mathbf P|}\bigl[\rho_{\mathbf P}(E)-\rho_{\mathbf P}(-E)-\rho_{-\mathbf P}(E)+\rho_{-\mathbf P}(-E)\bigr], &
\rho_{cs}&=\tfrac{1}{4|\mathbf P|}\bigl[\rho_{\mathbf P}(E)+\rho_{\mathbf P}(-E)-\rho_{-\mathbf P}(E)-\rho_{-\mathbf P}(-E)\bigr].
\end{aligned}
\label{S-eq:inversion4}
\end{equation}
The electron and hole densities of states at $+E$ are $\rho_0\pm\rho_c$, so $\rho_c$ is the particle-hole asymmetry used in phase-referenced QPI~\cite{Hirschfeld2015}. For a generic defect and tip, Eq.~\eqref{S-eq:inversion4} reproduces all four computed spectra to machine precision.

Five aspects of a real experiment bear on this separation. (i)~The filter must be real. A Hermitian filter $F=F_R+iF_I$ with an antisymmetric imaginary part has $\bar X$ built with $F^*$, so the $F_I$ part enters with the opposite energy parity and mixes the channels. Real tip orbitals ($s$, $p_z$, $d_{z^2}$) with real sample orbitals give real $F$. (ii)~At finite temperature, $dI/dV(eV)=\int dE\,\rho(E)[-f'(E-eV)]$, and $-f'$ is even, so the thermal convolution commutes with $E\to-E$ and preserves the parities. (iii)~An energy-dependent barrier transmission or tip density of states breaks the parities at relative order $eV/\phi_{\rm work}\sim10^{-3}$ for millielectronvolt biases. (iv)~Normalizing each spectrum by the current at a setpoint bias multiplies it by a factor that depends on $\mathbf P$ and on $\mathbf R$, which mixes the channels. Constant-height data avoid this. (v)~If the two polarizations have unequal magnitudes $P_\pm$, the difference $\rho_{+}-\rho_{-}$ remains purely odd in the tip, while the sum acquires a leak $(P_+-P_-)(\rho_s+\rho_{cs})$ into the tip-even channels.

\section{Time reversal and the spin channels}\label{S-sec:trs}
Let $A=U_AK$ be antiunitary, $H'=AHA^{-1}=U_AH^*U_A^\dagger$, and $W$ Hermitian. Then
\begin{equation}
\rho_W[H'](E)=\rho_{A^{-1}WA}[H](E),\qquad A^{-1}WA=(U_A^\dagger WU_A)^*,
\label{S-eq:covariance}
\end{equation}
for every $E$ and broadening, where $\rho_W[H]=-\pi^{-1}\mathrm{Im}\Tr[WG_H]$. To see this, note that $G_{H'}(z)=(z-U_AH^*U_A^\dagger)^{-1}=U_A[(z^*-H)^{-1}]^*U_A^\dagger=U_AG_H(z)^TU_A^\dagger$, because $(z^*-H)^{-1}=G_H(z)^\dagger$. Hence $\Tr[WG_{H'}]=\Tr[(U_A^\dagger WU_A)G_H^T]=\Tr[(U_A^\dagger WU_A)^TG_H]$, and $(U_A^\dagger WU_A)^T=(U_A^\dagger WU_A)^*$ for Hermitian $W$. The identity holds for the full trace, not only for its imaginary part.

We now apply this covariance to the reversal of the tip. Let the host $H_0$ be invariant under $\Theta$, with arbitrary spin-orbit coupling, orbital content, nonmagnetic disorder and time-reversal-invariant pairing. Let the defect be Eq.~\eqref{S-eq:defect}, and let the tip add under its apex its own exchange field $V_{\rm tip}(\mathbf P)=c\,\tau_0\otimes w\otimes\mathbf P\cdot\bsig$, with $w$ real symmetric, and any time-reversal-even potential. The measured spectrum is $M(\mathbf P,\mathbf S)=\rho_{W_{\mathbf P}}[H_0+U(\mathbf S)+V_{\rm tip}(\mathbf P)]$. Since $\Theta U(\mathbf S)\Theta^{-1}=U(-\mathbf S)$, $\Theta V_{\rm tip}(\mathbf P)\Theta^{-1}=V_{\rm tip}(-\mathbf P)$ and $\Theta^{-1}W_{-\mathbf P}\Theta=W_{\mathbf P}$ for real $F$, Eq.~\eqref{S-eq:covariance} gives
\begin{equation}
M(\mathbf P,\mathbf S)=M(-\mathbf P,-\mathbf S),
\label{S-eq:tipparity}
\end{equation}
which is \Meq{parity}, at all energies and to all orders in $V$, $J$ and $c$. The tip-odd part $\frac12[M(\mathbf P,\mathbf S)-M(-\mathbf P,\mathbf S)]=\frac12[M(\mathbf P,\mathbf S)-M(\mathbf P,-\mathbf S)]$ is odd in $\mathbf S$, and the tip-even part is even. Combined with the energy parities of Sec.~\ref{S-sec:channels}, the channels of Eq.~\eqref{S-eq:inversion4} obey
\begin{equation}
\rho_{0,c}(\mathbf S)=\rho_{0,c}(-\mathbf S),\qquad \rho_{s,cs}(\mathbf S)=-\rho_{s,cs}(-\mathbf S).
\label{S-eq:Sparity}
\end{equation}
The exchange field of the tip makes the Green function depend on the sign of $\mathbf P$, so the measured channels of Eq.~\eqref{S-eq:inversion4} contain admixtures of order $c$, for example the spin density that the field of the tip induces in $\rho_0$. These admixtures respect Eq.~\eqref{S-eq:Sparity}, which rests only on Eq.~\eqref{S-eq:tipparity}.

At $\mathbf S=0$, or $J=0$, Eq.~\eqref{S-eq:tipparity} gives $M(\mathbf P)=M(-\mathbf P)$. The tip-odd channels then vanish identically in a time-reversal-invariant host, for any spin-orbit coupling and disorder and in the presence of the exchange field of the tip. This is a generalized Kramers degeneracy. Numerically the tip-odd part is below $10^{-15}$ of the tip-even part.

A second null result follows from spin rotations. Let $R=\tau_0\otimes\id\otimes(-i\mathbf n\cdot\bsig)$ be the spin rotation by $\pi$ about a unit vector $\mathbf n\perp\mathbf P$. It maps $\mathbf P\cdot\bsig\to-\mathbf P\cdot\bsig$, so $R^\dagger W_{\mathbf P}R=W_{-\mathbf P}$ and $RV_{\rm tip}(\mathbf P)R^\dagger=V_{\rm tip}(-\mathbf P)$. If $R$ commutes with $H_0+U$, unitary covariance gives $M(\mathbf P)=M(-\mathbf P)$ whether or not time reversal holds. This is the case without spin-orbit coupling, with singlet pairing, and with a defect that is nonmagnetic or has $\mathbf S\parallel\mathbf n$. Without spin-orbit coupling the tip-odd channels therefore vanish at nonmagnetic defects even for a time-reversal-breaking $s+is$ state, and at magnetic defects with $\mathbf S\perp\mathbf P$, in agreement with the factor $\hat{\mathbf P}\cdot\mathbf S$ of the first-order numerators (Sec.~\ref{S-sec:born}).

These results assume that the moment stays fixed while the tip is reversed, at zero field. Three practical cases follow from the same covariance. First, a magnetic field $\mathbf B$ enters $h_o$ through the Zeeman term and through Peierls phases, and $\Theta$ reverses it. A host that is time-reversal invariant at zero field then obeys $M(\mathbf P,\mathbf S,\mathbf B)=M(-\mathbf P,-\mathbf S,-\mathbf B)$, and therefore
\begin{equation}
M(-\mathbf P,\mathbf S,\mathbf B)=M(\mathbf P,-\mathbf S,-\mathbf B).
\label{S-eq:fieldtip}
\end{equation}
Reversing the field together with the moment that it holds, at a fixed tip, gives the same spectrum as reversing the tip at fixed field and moment. If vortices are present, their winding must reverse as well. This route suits antiferromagnetic tips, whose polarization a small field does not change. It has been used for Fe adatoms on Fe(Te,Se), where $\pm20$~mT reversed the adatom moment while the polarization of a Cr tip stayed fixed~\cite{WangD2021}. In a field the spin channels at a nonmagnetic defect need not vanish. The null test therefore belongs at zero field.

Second, the moment of a single adatom can fluctuate. Let it switch between $+\mathbf S$ and $-\mathbf S$, slowly on electronic time scales and fast compared with the measurement, with mean polarization $m$. By Eq.~\eqref{S-eq:Sparity} the average leaves $\rho_0$ and $\rho_c$ unchanged and multiplies $\rho_s$ and $\rho_{cs}$ by $m$. Both spin intensities scale with $m^2$, so $\Gamma$ does not change, exactly and to all orders. Only the signal decreases, as for a tip with the smaller polarization $m|\mathbf P|$. A moment without mean polarization gives no spin signal. The moment must therefore be held by magnetic anisotropy or by a small field.

Third, a moment that follows the exchange field of the tip reverses with it. Equation~\eqref{S-eq:tipparity} then makes the two spectra identical, and the spin channels vanish at every position. This case is recognized by the missing spin signal at the adatom. Equation~\eqref{S-eq:fieldtip}, the fluctuating moment and the moment that follows the tip were checked on disordered lattices with spin-orbit coupling, a field and a vortex, to $3\times10^{-15}$.

\section{Detecting broken time reversal}\label{S-sec:trsb}
Combining the two results of Sec.~\ref{S-sec:trs}, a tip-odd signal at a nonmagnetic defect requires both broken time reversal and the absence of spin-rotation symmetry about every axis perpendicular to $\mathbf P$, which spin-orbit coupling, triplet pairing or magnetism provide.

Consider two regions with $\Delta_b=r\Delta_ae^{i\phi}$ and a nonmagnetic defect. Time reversal maps $H(\phi)\to H(-\phi)$, and Eq.~\eqref{S-eq:covariance} gives $M(\mathbf P;\phi)=M(-\mathbf P;-\phi)$. The tip-even channels are thus even functions of $\phi$, and the tip-odd channels odd functions. Because $\phi$ is defined modulo $2\pi$, both statements also hold about $\phi=\pi$. With $\epsilon=\phi-\pi$,
\begin{equation}
\rho_{0,c}(\pi+\epsilon)=\rho_{0,c}(\pi-\epsilon),\qquad \rho_{s,cs}(\pi+\epsilon)=-\rho_{s,cs}(\pi-\epsilon).
\label{S-eq:epsparity}
\end{equation}
Near an $s_\pm$ state every tip-even observable changes as $\epsilon^2$, while the tip-odd signal is in general linear in $\epsilon$. For Gaussian data with fixed noise, the Fisher information about $\epsilon$ is $\sum(\partial_\epsilon\mu)^2/\sigma^2$. It vanishes at $\epsilon=0$ for tip-even data and is finite for tip-odd data. Time-reversal-even observables therefore cannot detect a small time-reversal-breaking admixture at linear order.

\begin{figure}[t]
\includegraphics[width=0.75\textwidth]{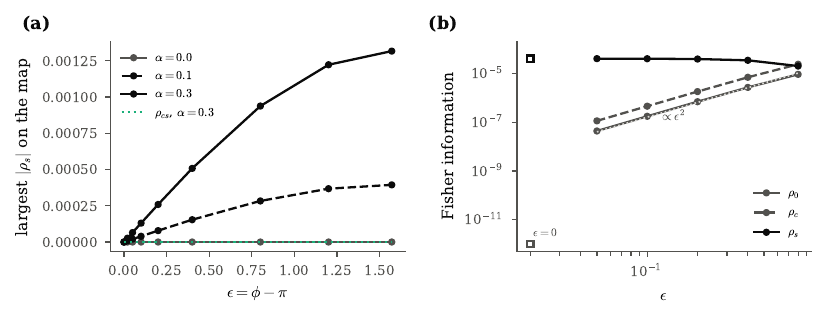}
\caption{\textbf{A spin signal at a nonmagnetic defect requires broken time reversal and spin-orbit coupling.} (a)~Largest $|\rho_s|$ on the map at a nonmagnetic defect versus the time-reversal-breaking phase $\epsilon=\phi-\pi$, for Rashba couplings $\alpha=0$, $0.1$ and $0.3$, and largest $|\rho_{cs}|$ for $\alpha=0.3$ (dotted). Two-pocket model with two electron pockets, $r=0.8$, $t_{ab}=0.1$, $40\times40$ sites, $E=0.36$, $\eta=0.03$. (b)~Fisher information per unit noise variance, $\sum_{\mathbf R}(\partial_\epsilon\rho_X)^2$, of the tip-even channels $\rho_0$ and $\rho_c$ and of the tip-odd channel $\rho_s$, for $\alpha=0.3$. Squares, the values at $\epsilon=0$, with values below $10^{-12}$ shown at $10^{-12}$.}
\label{S-fig:trsb}
\end{figure}

Figure~\ref{S-fig:trsb} shows the tip-odd signal of the two-pocket model (Sec.~\ref{S-sec:models}) with two electron pockets, host hybridization $t_{ab}=0.1$, $r=0.8$, Rashba coupling $\alpha$ on both orbitals, a nonmagnetic defect with $V=0.8$ and interorbital ratio $0.5$, and an in-plane tip, at $E=0.36$. Without spin-orbit coupling the tip-odd channels vanish to machine precision for every $\phi$. With $\alpha>0$ the largest $|\rho_s|$ on the map grows linearly with $\epsilon$, and its slope grows with $\alpha$. In this model, whose gaps do not depend on momentum, the energy-even tip-odd channel $\rho_{cs}$ vanishes to machine precision as well, while an anisotropy of the gaps makes it finite. For a $\cos4\theta$ anisotropy of 30\% on one pocket, $\max|\rho_{cs}|/\max|\rho_s|=0.08$ to $0.09$, and for the same anisotropy on both pockets it is $0.04$, nearly independent of $\epsilon$. The Fisher information of the tip-even maps about $\epsilon$ vanishes as $\epsilon^2$, while that of $\rho_s$ is finite at $\epsilon=0$ [Fig.~\ref{S-fig:trsb}(b)].

In 120 disordered real-space hosts of up to $32\times32$ sites, the covariance \Meq{parity} holds to $1.3\times10^{-14}$. The tip-odd channels at a nonmagnetic defect vanish to $3\times10^{-15}$ in time-reversal-invariant hosts and in $s+is$ hosts without spin-orbit coupling, and they reach at least $3.3\times10^{-5}$ of the tip-even channels in $s+is$ hosts with spin-orbit coupling.

\section{Why the relative sign needs a connecting process}\label{S-sec:disc}
Let $Q_r$ be orbital projectors onto regions $r$, acting as $\tau_0\otimes Q_r\otimes\sigma_0$, with $\sum_rQ_r=\id$. Suppose that the host and the defect are block diagonal, $H=\sum_rQ_rHQ_r$ and $U=\sum_rQ_rUQ_r$, and let the tip filter $F$ be arbitrary. Then $G$ is block diagonal, and $\Tr[XG]=\sum_r\Tr[Q_rXQ_rG]$ for every channel operator $X$. The region-dependent gauge rotation $\mathcal U=\sum_rQ_re^{i\theta_r\tau_z/2}$ maps $H$ to the Hamiltonian with $\Delta_r\to e^{i\theta_r}\Delta_r$, and it commutes with every $Q_rXQ_r$, because $X$ contains only $\tau_0$ or $\tau_z$. Hence
\begin{equation}
\rho_X[\mathcal UH\mathcal U^\dagger]=-\frac1{2\pi}\mathrm{Im}\sum_r\Tr\bigl[\mathcal U^\dagger Q_rXQ_r\,\mathcal U\,G\bigr]=\rho_X[H]
\label{S-eq:discnull}
\end{equation}
for all four channels, at every position, energy and spin polarization, and to all orders in the defect. The relative phases are invisible, and each channel is a sum of single-region contributions that depend only on $|\Delta_r|$. The interregion elements of $F$ drop out because the interregion blocks of $G$ vanish, so a tip whose orbital filter overlaps with both regions does not help.

\begin{figure}[t]
\includegraphics[width=0.75\textwidth]{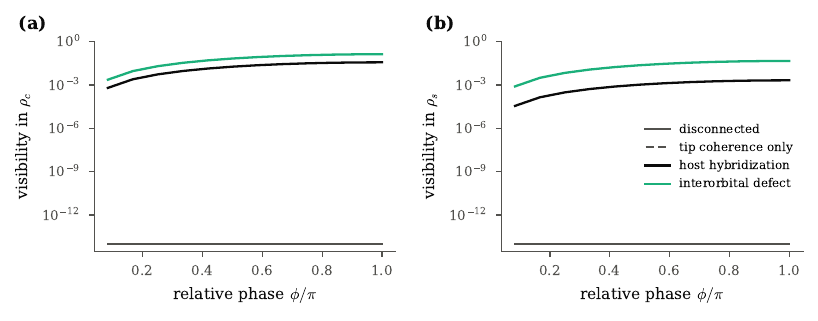}
\caption{\textbf{The relative phase is invisible without a process that connects the pockets.} Visibility of the relative phase $\phi$ in the channel maps of the two-pocket model with two electron pockets and $r=0.8$, with a defect ($V=0.9$, $J=0.5$, $E=0.36$, $\eta=0.04$, $32\times32$ sites), for regions that are not connected, for the same regions probed by a tip whose filter overlaps with both orbitals, with host hybridization $t_{ab}=0.2$, and with a defect that has interorbital elements. (a)~Energy-odd charge channel $\rho_c$. (b)~Energy-odd spin channel $\rho_s$. Values below $10^{-14}$ are shown at $10^{-14}$.}
\label{S-fig:disc}
\end{figure}

Any interregion matrix element breaks this argument, such as host hybridization, $Q_aHQ_b\neq0$, or a defect with $Q_aUQ_b\neq0$. Figure~\ref{S-fig:disc} shows the visibility $\max_{\mathbf R}|\rho_X(\phi)-\rho_X(0)|/\max_{\mathbf R}|\rho_X(0)|$ of the relative phase in the two-pocket model with two electron pockets and $r=0.8$ for four cases. It vanishes to machine precision without a connecting process, with or without a tip that overlaps with both orbitals. It is finite with host hybridization ($t_{ab}=0.2$), and larger with a defect that has interorbital elements. The same statement underlies the use of interregion scattering vectors in the main text. A superconducting tip whose pair field couples coherently to both regions would itself provide a connecting process, through the magnitude of the combined local pair amplitude $|t_a^2f_a+t_b^2f_be^{i\phi}|$.

\subsection{Fisher information and the limits of normal tips}\label{S-sec:qfi}
At energy $E$ and site $\mathbf R$ the spectral operator $A=i[G-G^\dagger]/2\pi\ge0$, restricted to the site, acts on Nambu $\otimes$ orbital $\otimes$ spin space. We call $\hat\varrho=A/\Tr A$ the local Nambu state. A tip with effect $W$ ($0\le W\le\id$) counts tunneling electrons with the Poisson mean $\mathcal C_W=\beta\Tr[WA]=\beta\,\Tr A\,\Tr[W\hat\varrho]$, with $\beta$ set by the tunneling amplitude and the counting time.

Normal tips see only a dephased version of this state. At $+E$ a normal tip has an effect $W_{\mathbf P}$ of Eq.~\eqref{S-eq:tip}. At $-E$, Eq.~\eqref{S-eq:parity} maps its spectrum to that of the effect $\bar W_{\mathbf P}=P_h\otimes F\otimes(\sigma_0-\mathbf P\cdot\bsig)$ at $+E$, with $P_h=\id-P_e$. All normal-tip effects at $\pm E$ are thus block diagonal in the electron-hole decomposition, $W=P_eWP_e+P_hWP_h$, and $\Tr[W\hat\varrho]=\Tr[W\mathcal D(\hat\varrho)]$ with the Nambu dephasing
\begin{equation}
\mathcal D(\hat\varrho)=P_e\hat\varrho P_e+P_h\hat\varrho P_h .
\label{S-eq:dephasing}
\end{equation}
For a complete set of such effects $\{W_k\}$, $\sum_kW_k=\id$, the Fisher information of the Poisson counts about a parameter $\lambda$ is
\begin{equation}
F_C=\sum_k\frac{(\partial_\lambda\mathcal C_k)^2}{\mathcal C_k}=\beta\left[\frac{(\partial_\lambda\Tr A)^2}{\Tr A}+\Tr A\sum_k\frac{(\partial_\lambda p_k)^2}{p_k}\right],\qquad p_k=\Tr[W_k\mathcal D(\hat\varrho)],
\label{S-eq:FCpoisson}
\end{equation}
where the cross term vanishes because $\sum_k\partial_\lambda p_k=0$. By the Braunstein-Caves inequality~\cite{Braunstein1994} the sum over $k$ is at most $F_Q[\mathcal D(\hat\varrho)]$. Because $\mathcal D$ is completely positive, trace preserving and independent of $\lambda$, monotonicity~\cite{Petz1996} gives $F_Q[\mathcal D(\hat\varrho)]\le F_Q[\hat\varrho]$. For the block-diagonal state $\mathcal D(\hat\varrho)$ the quantum Fisher information splits exactly as
\begin{equation}
F_Q[\mathcal D(\hat\varrho)]=\frac{(\partial_\lambda p_e)^2}{p_e(1-p_e)}+p_eF_Q[\hat\varrho_e]+p_hF_Q[\hat\varrho_h],\qquad
\hat\varrho_{e}=\frac{P_e\hat\varrho P_e}{p_e},\ p_e=\Tr[P_e\hat\varrho],
\label{S-eq:flag}
\end{equation}
and similarly for the hole block. The anomalous blocks $P_e\hat\varrho P_h$, which carry the pair amplitude, never enter.

If the regions are not connected, Eq.~\eqref{S-eq:discnull} applied to all block-diagonal operators shows that $\Tr A$, $p_e$, $\hat\varrho_e$ and $\hat\varrho_h$ do not depend on the relative phase $\phi$. Every term of Eqs.~\eqref{S-eq:FCpoisson} and~\eqref{S-eq:flag} then vanishes, so no normal tip, with any polarization, filter or bias, carries Fisher information about $\phi$. The full state does depend on $\phi$, through its anomalous block. In a minimal example the two regions give a Nambu qubit with Bloch vector $\mathbf r=[n_ir_i(1,0,0)+n_jr_j(\cos\phi,-\sin\phi,0)]/(n_i+n_j)$, with densities of states $n_{i,j}$ and $r_{i,j}=|\Delta_{i,j}|/E$. Its quantum Fisher information $F_Q=|\partial_\phi\mathbf r|^2+(\mathbf r\cdot\partial_\phi\mathbf r)^2/(1-r^2)$ is finite, while the dephased state has $\mathbf r_\perp=0$ and $F_Q[\mathcal D(\hat\varrho)]=0$. A defect or hybridization makes $\hat\varrho_e$ depend on $\phi$ and restores $F_C>0$. Over random hosts with regions that are not connected, the Fisher information of normal tips about the relative phase stays below $2.3\times10^{-24}$, while the quantum Fisher information is at least 0.055.

Deciding between $\phi=0$ and $\phi=\pi$ is a discrimination problem, governed by distances between the two data distributions rather than by the Fisher information. For one copy of the local state the smallest possible error is the Helstrom error $\frac12(1-\frac12\|\hat\varrho_0-\hat\varrho_\pi\|_1)$~\cite{Helstrom1976}, and for many copies the error decays with the quantum Chernoff exponent~\cite{Audenaert2007}. For Gaussian data with covariance $\Sigma$ and predictions $\bm\mu_\pm$, the optimal test with equal prior probabilities has the error $\Phi(-d/2)$ with $d^2=(\bm\mu_+-\bm\mu_-)^T\Sigma^{-1}(\bm\mu_+-\bm\mu_-)$. The likelihood-ratio tests of Secs.~\ref{S-sec:stats} and~\ref{S-sec:helicity} approach this bound when the templates are correct.

\section{Coherence factors at first order}\label{S-sec:born}
At the gap edge a Bogoliubov quasiparticle is an equal superposition of an electron and a hole, $u=v$ in magnitude, and the hole amplitude carries the sign of the local gap. A scalar potential $V\tau_z$ acts with opposite signs on the two parts, because they carry opposite charges. A magnetic exchange field $J\tau_0\,\mathbf S\cdot\bsig$ acts with the same sign on both parts, because they carry the same spin. Scattering from a state with gap $\Delta_i$ to a state with gap $\Delta_j$ therefore comes with the coherence factor $uu'-vv'$ for the potential and $uu'+vv'$ for the exchange field. These are the two cases of Bardeen, Cooper and Schrieffer, which make ultrasound attenuation and nuclear spin relaxation behave differently below $T_c$~\cite{BCS1957}. At the common edge of two equal gaps, $uu'-vv'\propto1-s$ and $uu'+vv'\propto1+s$. The tunneling vertex of each channel adds a second coherence factor of the same kind, and the result is the first-order structure derived below.

For a defect $U$ at the origin of a translation-invariant host, the Dyson equation gives $\delta G(\mathbf R,\mathbf R)=G_0(\mathbf R,0)\,T\,G_0(0,\mathbf R)$, with the on-site $T$ matrix $T=U(1-g_0U)^{-1}$ and $g_0=G_0(0,0)$. The Born approximation replaces $T$ by $U$. On an $N\times N$ lattice, $G_0(\mathbf R,0)=N^{-2}\sum_{\mathbf k}e^{i\mathbf k\cdot\mathbf R}G(\mathbf k)$, so that
\begin{equation}
\delta A_X(\mathbf q)\equiv\sum_{\mathbf R}e^{-i\mathbf q\cdot\mathbf R}\Tr[X\delta G(\mathbf R,\mathbf R)]=\frac1{N^2}\sum_{\mathbf k}\Tr\bigl[X\,G(\mathbf k)\,T\,G(\mathbf k-\mathbf q)\bigr].
\label{S-eq:dA}
\end{equation}
The measured map is the imaginary part in real space, $\delta\rho_X(\mathbf R)=-(2\pi)^{-1}\mathrm{Im}\Tr[X\delta G(\mathbf R,\mathbf R)]$, whose Fourier transform is
\begin{equation}
\delta\rho_X(\mathbf q)=\frac{i}{4\pi}\bigl[\delta A_X(\mathbf q)-\delta A_X(-\mathbf q)^*\bigr].
\label{S-eq:drhoq}
\end{equation}
Equation~\eqref{S-eq:dA} is linear in $T$, which we use for the exact templates of Sec.~\ref{S-sec:stats}.

Let region $i$ have dispersion $\xi$ and singlet gap $\Delta_i$, so that $G_i(\mathbf k)=\mathcal N_i/(z^2-E_{\mathbf k}^2)\otimes\sigma_0$ with $\mathcal N_i=z+\xi\tau_z+\mathrm{Re}\Delta_i\,\tau_x-\mathrm{Im}\Delta_i\,\tau_y$ and $E_{\mathbf k}^2=\xi^2+|\Delta_i|^2$. For scattering from $\mathbf k$ in region $i$ to $\mathbf k'=\mathbf k-\mathbf q$ in region $j$, the orbital trace gives the weight $w^X_{ij}=F_{ji}(V_{\rm orb})_{ij}$ for the tip-even channels, which see the scalar vertex, and $w^X_{ij}=F_{ji}(J_{\rm orb})_{ij}$ for the tip-odd channels, which see the magnetic vertex. The spin trace of the scalar vertex with $\sigma_0$ is 2 and with $\hat{\mathbf P}\cdot\bsig$ is 0, while that of the magnetic vertex $\mathbf S\cdot\bsig$ is 0 with $\sigma_0$ and $2\hat{\mathbf P}\cdot\mathbf S$ with $\hat{\mathbf P}\cdot\bsig$. The tip-even channels therefore see only $V$ and the tip-odd channels only $J$. What remains is a Nambu trace $\mathcal N_X=\frac12\Tr[\tau_a\mathcal N_i\tau_v\mathcal N_j]$, with $(\tau_a,\tau_v)=(\tau_0,\tau_z)$, $(\tau_z,\tau_z)$, $(\tau_0,\tau_0)$ and $(\tau_z,\tau_0)$ for $X=0,c,s,cs$. With $a=\mathrm{Re}\Delta_i$, $b=-\mathrm{Im}\Delta_i$ and primes for region $j$, $\tau_z\mathcal N_i\tau_z=z+\xi\tau_z-a\tau_x-b\tau_y$ gives
\begin{equation}
\mathcal N_c=\tfrac12\Tr\bigl[(z+\xi\tau_z-a\tau_x-b\tau_y)(z+\xi'\tau_z+a'\tau_x+b'\tau_y)\bigr]=z^2+\xi\xi'-aa'-bb'=z^2+\xi\xi'-\mathrm{Re}\,\Delta_i^*\Delta_j,
\label{S-eq:Nc}
\end{equation}
and in the same way $\mathcal N_s=z^2+\xi\xi'+\mathrm{Re}\,\Delta_i^*\Delta_j$. For the energy-even channels, $\tau_z\mathcal N_j=z\tau_z+\xi'+ia'\tau_y-ib'\tau_x$ gives $\mathcal N_0=z(\xi+\xi')+i(ba'-ab')=z(\xi+\xi')+i\,\mathrm{Im}\,\Delta_i^*\Delta_j$, and $\mathcal N_{cs}=z(\xi+\xi')-i\,\mathrm{Im}\,\Delta_i^*\Delta_j$. These are \Meq{numerators}. The first-order maps are
\begin{equation}
\delta A_X(\mathbf q)=4c_X\bigl[w^X_{ij}S^X_{ij}(\mathbf q)+w^X_{ji}S^X_{ji}(\mathbf q)\bigr],\qquad S^X_{ij}(\mathbf q)=\frac1{N^2}\sum_{\mathbf k}\frac{\mathcal N_X(\mathbf k,\mathbf k-\mathbf q)}{(z^2-E_{\mathbf k}^2)(z^2-E_{\mathbf k-\mathbf q}^2)},
\label{S-eq:bornmaps}
\end{equation}
with $c_0=c_c=V$ and $c_s=c_{cs}=J\hat{\mathbf P}\cdot\mathbf S$. The factor 4 combines the spin trace, 2 or $2\hat{\mathbf P}\cdot\mathbf S$, with the Nambu trace $2\mathcal N_X$, and in $S^X_{ij}$ the momentum $\mathbf k$ lies in region $i$ and $\mathbf k-\mathbf q$ in region $j$. The numerators agree with explicit traces to $2\times10^{-15}$ for random arguments. The process $j\to i$ has the same $\mathcal N_c$ and $\mathcal N_s$ and the opposite imaginary parts in $\mathcal N_0$ and $\mathcal N_{cs}$. For inversion-symmetric dispersions, $\xi(\mathbf k)=\xi(-\mathbf k)$, the substitution $\mathbf k\to\mathbf q-\mathbf k$ maps its denominators onto those of the process $i\to j$, and with real symmetric orbital matrices its weight is $w^X_{ji}=w^X_{ij}$. The terms $\pm i\,\mathrm{Im}\,\Delta_i^*\Delta_j$ therefore cancel in the sum of the two processes, and at first order the energy-even channels do not depend on the relative phase at all.

The numerators $\mathcal N_c$ and $\mathcal N_s$ are even in $z$ with real coefficients. The resulting $\delta A$ obeys $\delta A(-E+i\eta)=\delta A(E+i\eta)^*$, so its imaginary part is odd in $E$, as required for $\rho_c$ and $\rho_s$. The numerators $z(\xi+\xi')$ of $\rho_0$ and $\rho_{cs}$ are odd in $z$ and give even channels. A time-reversal-breaking relative phase thus leaves the energy-even channels unchanged at first order. Beyond first order it enters the tip-even channels at a nonmagnetic defect only as an even function of $\phi-\pi$ (Sec.~\ref{S-sec:trsb}), so that unpolarized QPI detects a small time-reversal-breaking admixture only at second order.

For real gaps with $s=\sgn(\Delta_i\Delta_j)$, define the kernels $K_e$, $K_+$ and $K_-$ of Eq.~\eqref{S-eq:bornmaps} with the numerators $z(\xi+\xi')$ and $z^2+\xi\xi'\pm|\Delta_i\Delta_j|$. Then
\begin{equation}
\delta A_0\propto VK_e,\quad \delta A_{cs}\propto J\hat{\mathbf P}\cdot\mathbf S\,K_e,\quad \delta A_c\propto VK_{-s},\quad \delta A_s\propto J\hat{\mathbf P}\cdot\mathbf S\,K_{s}.
\label{S-eq:kernels}
\end{equation}
The energy-even channels do not depend on $s$, and reversing $s$ exchanges the energy-odd kernels of the charge and spin channels. The reason is visible in the electron and hole densities. For a potential the gap term $\Delta_i\Delta_j$ enters them with opposite signs and cancels in their sum $\rho_0$. For an exchange field it enters both with the same sign and cancels in the difference $\rho_{cs}$ of the spin densities. We checked both statements numerically for purely interorbital defects and filters, where only interregion terms exist. They are exact for regions without hybridization. Host hybridization mixes the orbitals of the two regions and gives the gap interband components, which make the energy-even channels weakly sign dependent. In the hole-electron geometry with $t_{ab}=0.15$ and the adatom of Sec.~\ref{S-sec:models} ($V=0.5$), the interregion window intensities $W_0$ and $W_{cs}$ change by $0.4\%$ and $0.7\%$ between $s_{++}$ and $s_\pm$, while $W_c$ and $W_s$ change by factors of $22.5$ and $16.5$. The real-space maps of $\rho_0$ and $\rho_{cs}$ change by up to $8\%$ and $16\%$, mostly through vectors outside the interregion region.

For bands with spin-orbit coupling or orbital mixing, the Green function is $\sum_nG_n(\mathbf k)\otimes P_n(\mathbf k)$ with band projectors $P_n$ in orbital $\otimes$ spin space, and the traces acquire form factors $\Tr[F\sigma_XP_n(\mathbf k)\,O\,P_{n'}(\mathbf k')]$, with $O$ the orbital and spin structure of the vertex. Time reversal still forbids first-order cross terms between the scalar vertex and the tip-odd channels, and between the magnetic vertex and the tip-even channels, after the sum over $\mathbf k$ (Sec.~\ref{S-sec:trs}). The scalar and magnetic form factors differ in general (Sec.~\ref{S-sec:helicity}).

\subsection{Triplet pairing}\label{S-sec:triplet}
For triplet pairing the pairing matrix is $D=\mathbf d\cdot\bsig$ in the Balian-Werthamer basis (Sec.~\ref{S-sec:conv}). Let the gap vectors of both regions point along a common unit vector $\hat{\mathbf n}$, $\mathbf d_i=d_i\hat{\mathbf n}$. The scalar vertex in the tip-even channels keeps the spin factor $\Tr[(\hat{\mathbf n}\cdot\bsig)^2]/2=1$, so $\mathcal N_c$ keeps the form of Eq.~\eqref{S-eq:Nc}. The magnetic vertex in the tip-odd energy-odd channel acquires the spin factor
\begin{equation}
\tfrac12\Tr\bigl[(\hat{\mathbf P}\cdot\bsig)(\hat{\mathbf n}\cdot\bsig)(\mathbf S\cdot\bsig)(\hat{\mathbf n}\cdot\bsig)\bigr]=2(\hat{\mathbf P}\cdot\hat{\mathbf n})(\mathbf S\cdot\hat{\mathbf n})-\hat{\mathbf P}\cdot\mathbf S
\label{S-eq:tripletfactor}
\end{equation}
in its gap term, instead of $\hat{\mathbf P}\cdot\mathbf S$ for singlet gaps. For $\hat{\mathbf P}\parallel\mathbf S$ the gap term of $\mathcal N_s$ is therefore multiplied by $\cos2\theta$, with $\theta$ the angle between $\mathbf S$ and $\hat{\mathbf n}$. At the gap edge $\rho_c\propto1-s$ as before, while $\rho_s\propto1+s\cos2\theta$. A moment along $\hat{\mathbf n}$ gives the singlet result, including the exact inversion of Sec.~\ref{S-sec:gamma}. For a moment perpendicular to $\hat{\mathbf n}$ the numerators $\mathcal N_s$ and $\mathcal N_c$ coincide, $W_s/W_c=W_{cs}/W_0$, and $\Gamma=1$ at first order, so the rule assigns no sign rather than a wrong one. Between the two the contrast is reduced. The dependence on the moment direction can also be used in reverse. Adatoms with moments along and perpendicular to a candidate direction tell whether $\mathbf d$ points along it.

Odd parity adds a second condition. A triplet gap changes sign between $\mathbf k$ and $-\mathbf k$, so the relative sign of two regions is defined between parallel momenta, $\sgn[\mathbf d_i(\hat{\mathbf k})\cdot\mathbf d_j(\hat{\mathbf k})]$. The vectors near the pocket-center vector join nearly parallel points of the two pockets, so the restricted rule reads this relative sign. On a single connected Fermi surface every vector joins points of both relative signs, as for the $d$-wave octet (Sec.~\ref{S-sec:dwave}), and the rule does not apply.

We tested two models with the hole-electron geometry of Sec.~\ref{S-sec:models}, the same form of $\mathbf d$ on both pockets and a relative sign $s$ between parallel momenta ($V=0.5$, $J=0.6V$, $128\times128$ sites, nine energies from 0.26 to 0.47, core of radius $0.5/a$). For the chiral state $\mathbf d=\hat{\mathbf z}(\sin k_x+i\sin k_y)$, a moment and a tip along $\hat{\mathbf z}$, parallel to $\mathbf d$, give $\ln\Gamma=+1.31$ and $-1.26$ in the Born approximation and $+1.59$ and $-1.80$ with the $T$ matrix ($b_{\max}=0.91$). Along $\hat{\mathbf x}$, perpendicular to $\mathbf d$, the Born values vanish to $2\times10^{-16}$, and the $T$ matrix gives $+0.02$ and $-0.28$, below the threshold of the main text. For the helical, time-reversal-invariant state $\mathbf d=(\sin k_y,-\sin k_x,0)$, a moment along $\hat{\mathbf z}$ is perpendicular to $\mathbf d$ everywhere and gives the same null. An in-plane moment along $\hat{\mathbf x}$ makes every angle with $\mathbf d$ around the pockets and gives the correct signs with a reduced contrast, $+0.59$ and $-0.71$ in the Born approximation and $+0.63$ and $-1.22$ with the $T$ matrix.

\section{The double ratio}\label{S-sec:gamma}
The double ratio inverts exactly when the relative sign is reversed, under four conditions. (a)~The Born approximation holds. (b)~The region $Q$ of scattering vectors receives only interregion scattering between regions $i$ and $j$. (c)~The magnetic and scalar interregion vertices are proportional, $j_{ij}(\mathbf k,\mathbf k')=\zeta\,v_{ij}(\mathbf k,\mathbf k')$ with a constant $\zeta$, including all orbital and spin factors other than the Nambu structure. This holds for an adatom level that hybridizes with both regions, for which the potential and the exchange arise from the same hybridization. (d)~The regions are spin degenerate, with real singlet gaps. Let $L_Y(\mathbf q,E)$ denote the map of Eq.~\eqref{S-eq:drhoq} built from Eq.~\eqref{S-eq:bornmaps} with numerator $Y\in\{z(\xi+\xi'),\,z^2+\xi\xi'\pm|\Delta_i\Delta_j|\}$ and weight $w=F_{ji}v_{ij}$ inside the sum over $\mathbf k$. Then
\begin{equation}
W_0=V^2\Sigma_e,\quad W_{cs}=(\zeta J\hat{\mathbf P}\cdot\mathbf S)^2\Sigma_e,\quad W_c(s)=V^2\Sigma_{-s},\quad W_s(s)=(\zeta J\hat{\mathbf P}\cdot\mathbf S)^2\Sigma_{s},
\qquad \Sigma_Y=\sum_{E\in\mathcal W}\sum_{\mathbf q\in Q}|L_Y|^2,
\label{S-eq:Wborn}
\end{equation}
so that
\begin{equation}
\Gamma(s)=\frac{W_sW_0}{W_cW_{cs}}=\frac{\Sigma_s}{\Sigma_{-s}},\qquad \Gamma(-s)=\frac1{\Gamma(s)} .
\label{S-eq:inversionS}
\end{equation}
The couplings $V$, $J$ and $\zeta$, the tip polarization, the orbital weights and the sign of $\hat{\mathbf P}\cdot\mathbf S$ all cancel. The gap magnitudes enter only through the denominators of the kernels, which do not depend on $s$. The result holds for unequal gap magnitudes, anisotropic dispersions and any window.

The sign of $\ln\Gamma$ near the gap edge follows from the kernels. Let $|\Delta_i|=|\Delta_j|=\Delta$. As $E\to\Delta^+$ the sums over $\mathbf k$ are dominated by the states near the two Fermi surfaces with $E_{\mathbf k}\approx E$, where $\xi,\xi'\to0$. There the numerator of $K_-$ vanishes, $z^2-\Delta^2\to0$, while that of $K_+$ approaches $2\Delta^2$, so $\Sigma_+\gg\Sigma_-$ and $\ln\Gamma(+1)\to+\infty$ as the broadening goes to zero. For unequal magnitudes the window starts at $\Delta_{\max}=\max(|\Delta_i|,|\Delta_j|)$, where the on-shell numerators are $\Delta_{\max}(\Delta_{\max}\pm\Delta_{\min})$, with contrast $(\Delta_{\max}+\Delta_{\min})/(\Delta_{\max}-\Delta_{\min})$. Far above the gap both numerators approach $z^2+\xi\xi'$ and $\Gamma\to1$. At intermediate energies the sign of $\ln\Gamma$ is not fixed by a general argument. In the two-pocket model with $V=0.3$ it is correct from the gap edge to $3.6\Delta$ with the $T$ matrix and to $3.5\Delta$ in the Born approximation. For $V=1.5$ the $s_{++}$ value keeps its sign, while the $s_\pm$ value is correct only up to $1.8\Delta$ and positive between $1.9\Delta$ and $3.4\Delta$ [\Mfig{bench}(b)]. Windows must therefore start at the gap edge, and a consistency check with a second window should narrow the window rather than shift it.

Off-shell scattering within one region also contributes at interregion vectors. Its numerators $z^2+\xi\xi'\mp|\Delta_i|^2$ do not depend on $s$, so it adds sign-independent terms $B_c$ and $B_s$ to the energy-odd maps, $W_c(s)=V^2\sum|L_{-s}+B_c|^2$ and similarly for $W_s$, and then $\Gamma(s)\Gamma(-s)\neq1$. In the Born limit of the two-pocket model, $\ln\Gamma(s_{++})+\ln\Gamma(s_\pm)=0.49$ for the hole-electron geometry and $0.62$ for two electron pockets, small compared with $|\ln\Gamma|\approx3$. Over random models this offset is positive in 81\% of the Born calculations, with a median of 0.15, and it reverses the Born sign for 3\% of the models, mostly with strongly unequal gaps (Sec.~\ref{S-sec:ensemble}). It therefore favors $s_{++}$. With the exact $T$ matrix the offset is concentrated at the largest interregion vectors, $|\mathbf q-\mathbf q_{ab}|\approx k_a+k_b$, and has a median close to zero within $0.5/a$ of the vector $\mathbf q_{ab}$ that joins the pocket centers, where the sign-dependent part is largest. The restricted rule of Sec.~\ref{S-sec:refined} keeps only these vectors.

\begin{figure}[t]
\includegraphics[width=\textwidth]{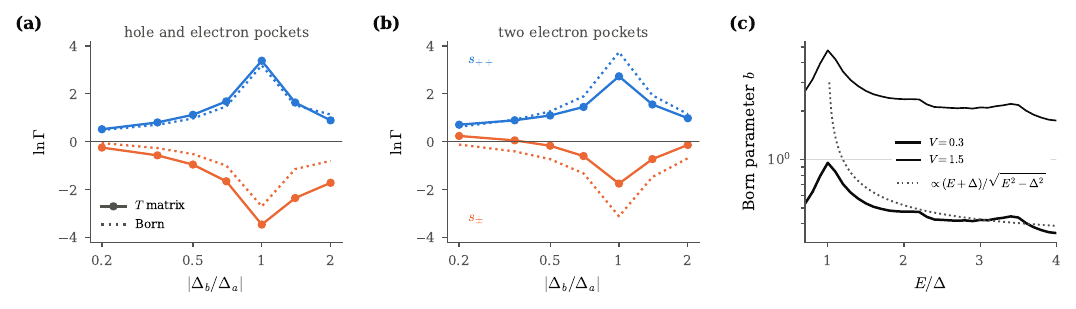}
\caption{\textbf{Unequal gaps reduce the contrast, and first-order theory fails near the gap edge.} (a), (b)~Window-integrated $\ln\Gamma$ versus the gap ratio for the hole-electron and electron-electron geometries of the two-pocket model, with the $T$ matrix (solid, $V=0.5$) and in the Born approximation (dotted), for $s_{++}$ (blue) and $s_\pm$ (orange) ($128\times128$ sites, window $[\Delta_{\max},1.8\Delta_{\max}]$). (c)~Largest Born parameter of the defect versus energy for $V=0.3$ and $V=1.5$ (hole-electron geometry, $\eta=0.1\Delta$), with the flat-band form of Sec.~\ref{S-sec:edge} scaled to the $V=0.3$ curve.}
\label{S-fig:gapratio}
\end{figure}

Figure~\ref{S-fig:gapratio} shows the window-integrated $\ln\Gamma$ versus $|\Delta_b/\Delta_a|$ at $V=0.5$ ($b_{\max}=1.6$ to $2.0$), with the window starting at $\Delta_{\max}$. For the hole-electron geometry the sign is correct from $|\Delta_b/\Delta_a|=0.2$ to $2$, in the Born approximation and with the $T$ matrix. At the smallest ratio $|\ln\Gamma|$ has fallen from $3.4$ at equal magnitudes to between $0.25$ and $0.5$ with the $T$ matrix, and the Born value for $s_\pm$ is only $-0.06$. For two electron pockets the $T$ matrix fails for $|\Delta_b/\Delta_a|\le0.35$, where $\ln\Gamma(s_\pm)=+0.24$ and $+0.06$, and the margin is small at $0.5$. Over random models (Sec.~\ref{S-sec:ensemble}) the Born approximation gives the correct sign for 84\% of the models with $|\Delta_b/\Delta_a|\ge1.4$, against 98 to 99\% for smaller ratios. Strongly unequal gaps therefore require a likelihood-ratio test with exact templates.

When the form factors of potential and exchange scattering are not proportional, condition (c) fails, and Eq.~\eqref{S-eq:Wborn} holds with separate weights $w_v$ and $w_j$ inside the sums, and
\begin{equation}
\Gamma(s)\,\Gamma(-s)=\frac{\Sigma^{j}_{s}\Sigma^{j}_{-s}}{\Sigma^{v}_{s}\Sigma^{v}_{-s}}\left(\frac{\Sigma^{v}_e}{\Sigma^{j}_e}\right)^2\neq1 .
\label{S-eq:nonprop}
\end{equation}
The zero threshold then acquires an offset. A moment that couples only within each orbital is the opposite extreme of a hybridized adatom level. Its interregion magnetic vertex vanishes, and the tip-odd interregion intensities arise at second order. With the $T$ matrix the sign rule nevertheless holds in this case ($\ln\Gamma=+1.35$ and $-2.94$, Table~\ref{S-tab:robust}). In the Born approximation the ratio $W_{cs}/W_0$ equals $(\zeta J\hat{\mathbf P}\cdot\mathbf S/V)^2\,\Sigma^j_e/\Sigma^v_e$ and does not depend on $s$, so comparing it at intraregion and interregion vectors would test condition (c). Multiple scattering changes this ratio, however, and strongly so near the gap edge of an $s_\pm$ state, where nonmagnetic interregion scattering is pair breaking and resonant. In the Born approximation the baseline two-pocket model gives $\ln(W_{cs}/W_0)=2\ln(J/V)=-1.02$ at interregion and intraregion vectors for both signs. With the $T$ matrix at $V=0.1$ ($b_{\max}=0.32$) we find $-1.06$ and $-1.09$ for $s_{++}$, but $-0.61$ and $-1.12$ for $s_\pm$. The comparison is therefore not a reliable test beyond the Born regime, and the proposed experiment uses a second adatom species and a second window instead. Over random models the comparison predicts errors only weakly. Keeping the 26\% of the readings in which the two logarithms differ by less than 0.1 raises their accuracy from 91.1\% to 96.2\%.

Intensities do not depend on the origin of the Fourier transform, because a shift of the defect multiplies $\delta\rho_X(\mathbf q)$ by a phase. No phase referencing is needed. Since the rule compares channels of the same defects at the same vectors, the defect density does not enter.

For $n$ identical adatoms at positions $\mathbf R_m$ with parallel moments, and without multiple scattering between them, $\delta G$ is a sum of translated single-adatom terms. Every channel map then acquires the same structure factor, $\delta\rho_X(\mathbf q)=S(\mathbf q)\,\delta\rho^{(1)}_X(\mathbf q)$ with $S(\mathbf q)=\sum_me^{-i\mathbf q\cdot\mathbf R_m}$. The weight $|S(\mathbf q)|^2$ is common to all four channels, so Eq.~\eqref{S-eq:inversionS} holds with $\Sigma_Y=\sum|S|^2|L_Y|^2$ for any positions, and adatoms of one species add their signals. For random positions $|S|^2$ averages to $n$. Antiparallel moments give the tip-odd channels the structure factor $\sum_m\pm e^{-i\mathbf q\cdot\mathbf R_m}$ and the tip-even channels $S(\mathbf q)$, which shifts the threshold. Adatoms close enough to scatter between each other go beyond this argument, and Sec.~\ref{S-sec:defects} treats them with exact multiple scattering. A nonmagnetic defect is different. It contributes only to the tip-even channels (Sec.~\ref{S-sec:trs}), so its intensity enters $W_0$ and $W_c$ but not $W_s$ and $W_{cs}$, and $\Gamma$ no longer compares the adatom with itself.

\subsection{Orbital requirements}\label{S-sec:orbitals}
Interregion scattering needs a connecting process (Sec.~\ref{S-sec:disc}). At an adatom this is its matrix element between the orbitals of the two regions. The interference that it creates enters the measured spectrum through the interregion elements of the tip filter $F$, or through hybridization of the host. A tip that couples to the orbital of one region only therefore sees no interregion signal, whatever the adatom. The filter must also be real (Sec.~\ref{S-sec:channels}), and potential and exchange vertices with different orbital forms shift the threshold, Eq.~\eqref{S-eq:nonprop}. Table~\ref{S-tab:robust} shows that the interorbital ratio $\gamma$ of the adatom changes the contrast but not the sign.

Three calculations show what happens when these conditions fail (hole-electron geometry, $V=0.5$, $J=0.3$, $\gamma=0.5$, exact $T$ matrix, $128\times128$ sites, core). With a tip on both orbitals the core gives $\ln\Gamma=+2.07$ and $-2.35$, and its charge intensity is 0.27 of the intraregion intensity. With a tip on orbital $a$ only, the core intensity falls to 0.014 of the intraregion intensity. The remaining background does not depend on the sign and sets $\ln\Gamma$, so both signs read positive, $+1.60$ and $+1.33$, and the threshold does not catch the error. Host hybridization $t_{ab}=0.1$ does not restore the signal (0.012 of the intraregion intensity, $+1.96$ and $+0.87$), because the pockets lie far apart in momentum and mix little. Without interorbital elements of the adatom, both signs give $\ln\Gamma=+0.94$, as the disconnection argument requires. The interregion charge intensity thus tests these conditions directly. Step (iii) of the protocol in the main text therefore asks for the interpocket scattering contours in the charge channel before the sign is read.

\section{Uniform gaps: a tunneling form of Anderson's theorem}\label{S-sec:anderson}
Let the gap be the same real singlet $\Delta$ on all orbitals and bands, $D=\Delta\id$, and let the host and the defects be time-reversal invariant and nonmagnetic, so that they enter only through $h_e$ (a nonmagnetic defect is $\tau_z\otimes V_{\rm orb}$). Then $H=\tau_z\otimes h+\tau_x\otimes\Delta$, with $h$ the full normal-state Hamiltonian including disorder, and $\{\tau_z,\tau_x\}=0$ with $[h,\Delta\id]=0$ gives $H^2=\tau_0\otimes(h^2+\Delta^2)$. Hence
\begin{equation}
G(z)=(z+H)(z^2-H^2)^{-1}=(z+\tau_zh+\tau_x\Delta)(\varepsilon^2-h^2)^{-1},\qquad \varepsilon^2=z^2-\Delta^2,\ \mathrm{Im}\,\varepsilon>0 .
\label{S-eq:Ganderson}
\end{equation}
With $G_N(w)=(w-h)^{-1}$, $h(\varepsilon^2-h^2)^{-1}=\frac12[G_N(\varepsilon)+G_N(-\varepsilon)]$ and $(\varepsilon^2-h^2)^{-1}=(2\varepsilon)^{-1}[G_N(\varepsilon)-G_N(-\varepsilon)]$. The Nambu traces give
\begin{equation}
\rho_c(E)=\tfrac12\bigl[\rho_N(\varepsilon)-\rho_N(-\varepsilon^*)\bigr],\qquad
\rho_0(E)=-\frac1{2\pi}\mathrm{Im}\Bigl\{\frac z\varepsilon\Tr_{o\sigma}\bigl[F\bigl(G_N(\varepsilon)-G_N(-\varepsilon)\bigr)\bigr]\Bigr\},
\label{S-eq:andersonS}
\end{equation}
where $\rho_N(w)=-\pi^{-1}\mathrm{Im}\Tr_{o\sigma}[FG_N(w)]$ is the normal-state local density of states for $\mathrm{Im}\,w>0$. We used that $G_N(-\varepsilon)$, with $\mathrm{Im}(-\varepsilon)<0$, is the advanced function $G_N(-\varepsilon^*)^\dagger$. For $\eta\to0$ and $E>\Delta$, $\varepsilon$ is real and positive, and Eq.~\eqref{S-eq:andersonS} becomes $\rho_c(E)=\frac12[\rho_N(\varepsilon)-\rho_N(-\varepsilon)]$. The identity holds to all orders in the disorder, for any spin-orbit coupling and hybridization, at every position. Numerically it holds to $10^{-15}$ for defect potentials up to $V=20$, with hybridization, interorbital defect elements and Rashba coupling.

The identity has four consequences. (i)~For a uniform gap the energy-odd charge channel is the normal-state particle-hole asymmetry evaluated at $\varepsilon=(E^2-\Delta^2)^{1/2}$. It vanishes linearly in $\varepsilon$ at the gap edge, while $\rho_0$ diverges as $E/\varepsilon$. On the lattice $|\rho_c|/|\rho_0|\le0.024$ at $E=1.03\Delta$. (ii)~For $s_{++}$ with equal magnitudes, $D=\Delta\id$ holds even when the two regions are coupled by hybridization or by interorbital defect elements. The suppression of the energy-odd charge channel at the gap edge is then exact to all orders, which is the all-orders form of the vanishing first-order numerator $\mathcal N_c$. (iii)~For $s_\pm$, $D=\Delta\,\mathrm{diag}(1,-1)$ anticommutes with the interregion parts of $h$ and $U$, the identity fails, and the energy-odd charge channel at interregion vectors is not suppressed. (iv)~Magnetic defects enter as $\tau_0\otimes M$ with $M=J\mathbf S\cdot\bsig$, which commutes with $\tau_x\Delta$ instead of anticommuting with it. Then $H^2=\tau_0\otimes(h^2+\Delta^2+M^2)+\tau_z\otimes\{h,M\}+2\tau_x\otimes\Delta M$, and the identity fails for any sign structure. This is the pair breaking that limits Anderson's theorem~\cite{Anderson1959}.

\section{The gap edge beyond first order}\label{S-sec:edge}
For a band with flat normal density of states $N_0$ and a constant singlet gap, $g_0(z)=N_0\int d\xi\,(z+\xi\tau_z+\Delta\tau_x)/(z^2-\xi^2-\Delta^2)$. The $\xi\tau_z$ term integrates to zero, and
\begin{equation}
g_0(z)=-\pi N_0\frac{z+\Delta\tau_x}{\sqrt{\Delta^2-z^2}},\qquad \|g_0\|=\pi N_0\frac{E+\Delta}{\sqrt{E^2-\Delta^2}}\quad(E>\Delta),
\label{S-eq:g0flat}
\end{equation}
with the branch that makes the electron component retarded. The norm follows from the eigenvalues $z\pm\Delta$ of $z+\Delta\tau_x$.

The Born series converges if $b=\|U\|\,\|g_0\|<1$, and then $\|T-U\|\le\|U\|b/(1-b)$. With $x=(\pi N_0\|U\|)^2$, the condition $x(E+\Delta)^2<(E-\Delta)(E+\Delta)$ gives $E>\Delta(1+x)/(1-x)$ for $x<1$. For $x\ge1$ the Born series diverges at every energy above the gap. On the lattice the divergence is cut off by the broadening. For the two-pocket model with $N=256$ and $\eta=0.0015$ we find $\|g_0\|\propto(E-\Delta)^{-0.40}$ between $E-\Delta=0.004$ and $0.064$, close to the flat-band exponent $-1/2$. Figure~\ref{S-fig:gapratio}(c) shows the Born parameter of the defects used in the main text.

Multiple scattering changes the $T$ matrix at the gap edge. Since $g_0T=(1-g_0U)^{-1}-1$,
\begin{equation}
T=-g_0^{-1}+g_0^{-1}(1-g_0U)^{-1}.
\label{S-eq:Tsplit}
\end{equation}
Let $P_R$ project onto the subspace $R$ in which $g_0$ diverges at the gap edge. The $T$ matrix approaches the defect-independent unitary limit $-g_0^{-1}$ in $R$ if $\delta=\|P_R(1-g_0U)^{-1}P_R\|\to0$, which requires that $U$ couple $R$ to itself. For a flat band, $g_0=g_+Q_++g_-Q_-+c\,\tau_z$ with $Q_\pm=\frac12(1\pm\tau_x)$, $g_\pm=-\pi N_0(z\pm\Delta)/\sqrt{\Delta^2-z^2}$, and $c$ the real part of the normal-state local Green function at the Fermi level, which vanishes in the particle-hole symmetric case of Eq.~\eqref{S-eq:g0flat}. Near the edge $g_+$ diverges and $g_-$ vanishes, with $g_+g_-=-(\pi N_0)^2$ at all energies. A magnetic defect $\tau_0\otimes J\mathbf S\cdot\bsig$ commutes with $\tau_x$ and keeps $R$, so that $\delta\simeq1/(J|g_+|)\propto(E-\Delta)^{1/2}$. A nonmagnetic potential $V\tau_z$ anticommutes with $\tau_x$ and maps $R$ onto the subspace where $g_0$ vanishes. In the basis $(Q_+,Q_-)$ the matrix $1-g_0U$ has the diagonal elements $1-cV$ and the off-diagonal elements $-Vg_\pm$. Its determinant $(1-cV)^2+(\pi N_0V)^2$ does not depend on energy, and
\begin{equation}
\delta=\frac{|1-cV|}{(1-cV)^2+(\pi N_0V)^2}
\label{S-eq:deltaflat}
\end{equation}
at every energy. For $c=0$, Eq.~\eqref{S-eq:Tsplit} becomes $T=[x/(1+x)](-g_0^{-1})+U/(1+x)$ with $x=(\pi N_0V)^2$. Nonmagnetic scattering within one region, or between regions of equal sign, therefore leaves a defect-dependent $T$ matrix at the gap edge and reaches the unitary limit only for $V\to\infty$. Between regions of opposite sign the divergent eigenvectors have opposite $\tau_x$, $V\tau_z$ couples them, and nonmagnetic interregion scattering is pair breaking and resonant. The two-pocket model with two electron pockets and equal gaps confirms the three cases ($256\times256$ sites, $\eta=0.0005$, $E$ from $1.04\Delta$ to $1.003\Delta$). For a magnetic defect with $J=0.5$, $\delta$ falls from $0.80$ to $0.30$. For $V=0.5$ within each orbital it stays between $0.73$ and $0.76$, close to the value $0.76$ of Eq.~\eqref{S-eq:deltaflat} with the lattice $c$ and $N_0$. For purely interorbital scattering with $V=0.5$ it falls from $0.79$ to $0.29$ for $s_\pm$ and stays near $1.4$ for $s_{++}$. Close to the gap edge, pair-breaking defects thus look alike, and gap-preserving ones do not. Magnetic defects also bind Yu-Shiba-Rusinov states inside the gap, at $E_0=\Delta(1-\alpha^2)/(1+\alpha^2)$ with $\alpha=\pi N_0J|\mathbf S|$ for a classical spin in a flat band~\cite{Shiba1968,Balatsky2006}. The windows used here start at the gap edge and avoid these resonances, but their tails matter for strong coupling.

\section{Models and numerical methods}\label{S-sec:models}
The two-pocket model has two orbitals $a$ and $b$ on a square lattice, with dispersions $\xi_o=-2t_o(\cos k_x+\cos k_y)-4t'_o\cos k_x\cos k_y-\mu_o$, singlet gaps $\Delta_a$ and $\Delta_b=r\Delta_ae^{i\phi}$, an optional host hybridization $t_{ab}$ (a constant interorbital hopping), an optional gap anisotropy $\Delta_o(\mathbf k)=\Delta_o[1+A_o\cos4\theta_o(\mathbf k)]$ with $\theta_o$ the angle around the pocket center, and an optional Rashba coupling $\alpha(\sin k_y\sigma_x-\sin k_x\sigma_y)$ on both orbitals. In the hole-electron geometry, $(t_a,\mu_a)=(-1,3)$ gives a hole pocket of radius $k_a=\pi/3$ around $\Gamma$, and $(t_b,\mu_b)=(-1,-3.4)$ an electron pocket of radius $k_b=0.795$ around $M=(\pi,\pi)$. In the electron-electron geometry, $(t_a,\mu_a)=(1,-3)$ gives an electron pocket of the same radius around $\Gamma$. We use $t'_o=0$, $\Delta_a=0.3$, and $\phi=0$ ($s_{++}$) or $\pi$ ($s_\pm$). The adatom is Eq.~\eqref{S-eq:defect} with $V_{\rm orb}=J_{\rm orb}=\bigl(\begin{smallmatrix}1&\gamma\\ \gamma&1\end{smallmatrix}\bigr)$, $\gamma=0.5$, $J=0.6V$ and $\mathbf S=\hat{\mathbf z}$. The tip has $\hat{\mathbf P}=\hat{\mathbf z}$ and the filter $F=\frac12\bigl(\begin{smallmatrix}1&1\\1&1\end{smallmatrix}\bigr)$, the projector on $(a+b)/\sqrt2$.

The $d$-wave model has one band with $t=1$, $t'=-0.3$, $\mu=-1$ and $\Delta_{\mathbf k}=\frac12\Delta_0(\cos k_x-\cos k_y)$, $\Delta_0=0.4$, on $256\times256$ sites with $\eta=0.012$ (Sec.~\ref{S-sec:dwave}).

The Rashba model has one band with $\xi=-2(\cos k_x+\cos k_y)+3$, Rashba coupling $\alpha=0.6$ and $D=\Delta_s+\Delta_p\hat{\mathbf g}_{\mathbf k}\cdot\bsig$, $\mathbf g=(\sin k_y,-\sin k_x,0)$. The helicity Fermi radii along $(1,0)$ are $k_+=0.780$ and $k_-=1.363$. We compare $(\Delta_s,\Delta_p)=(0.25,0.10)$ ($N=+1$) with $(0.10,0.25)$ ($N=-1$), which have the same $|\delta_\pm|=(0.35,0.15)$. The defect has an in-plane moment $\mathbf S=\hat{\mathbf x}$ and $J=0.6V$, and the tip has $\hat{\mathbf P}=\hat{\mathbf x}$ (Sec.~\ref{S-sec:helicity}).

The chiral model is a spinless $p$-wave superconductor on an open $L\times L$ lattice ($L=40$) with $t=1$, $\mu=-2$ and bond pairing $D_{i,i+\hat x}=-\frac i2\Delta_0f\,e^{in_v\theta}$, $D_{i,i+\hat y}=\frac\chi2\Delta_0f\,e^{in_v\theta}$, so that $\Delta_{\mathbf k}=\Delta_0(\sin k_x+i\chi\sin k_y)$ without a vortex. The vortex sits at the central plaquette, or at the central site for odd $L$, with $f=\tanh(r/\xi_v)$, $\xi_v=2$, and $(r,\theta)$ the polar coordinates of the bond center (Sec.~\ref{S-sec:chiral}).

For translation-invariant hosts we evaluate $G(\mathbf k,z)=(z-H_{\mathbf k})^{-1}$ on an $N\times N$ grid and obtain $G(\mathbf R)$ by a fast Fourier transform, which is exact on the torus. The defect-induced local Green function is $\delta G(\mathbf R,\mathbf R)=G(\mathbf R)TG(-\mathbf R)$ with the exact on-site $T$ matrix, and the maps follow from Eq.~\eqref{S-eq:drhoq}. The broadening is $\eta=0.03=0.1\Delta_a$ unless stated otherwise. Interregion vectors are the disk $|\mathbf q-(\pi,\pi)|<2.2$ (torus distance), intraregion vectors the annulus $0.3<|\mathbf q|<2.6$, and the energy window has nine energies from $\Delta$ to $1.8\Delta$. The two-orbital results are converged in the lattice size. The baseline gives $\ln\Gamma=+3.38$ and $-3.46$ at both $N=128$ and $N=160$. Over baseline variants with both geometries, two gap ratios, two defect strengths and three broadenings, $\ln\Gamma$ changes by at most 0.023 between $N=192$ and 256, and by at most 0.053 between $N=128$ and 256. One reading close to zero changes sign with $N$, for two electron pockets with $|\Delta_b/\Delta_a|=0.7$, $V=1.5$ ($b_{\max}=6.6$) and $\eta=0.05\Delta_{\max}$, where $\ln\Gamma(s_\pm)=-0.010$ at $N=96$ and $+0.016$, $+0.075$ and $+0.069$ at $N=128$, 192 and 256. Table~\ref{S-tab:robust} lists $\ln\Gamma$ for single variations around the baseline. Every variation keeps the sign.

\begin{table}[t]
\caption{\textbf{Single changes of the model keep the sign of $\ln\Gamma$.} Window-integrated $\ln\Gamma$ with the exact $T$ matrix for variations around the baseline of the two-pocket model (hole-electron geometry, $V=0.5$, $N=160$), and the largest Born parameter in the window.}
\label{S-tab:robust}
\begin{tabular}{lrrr}
\hline\hline
Variant & $\ln\Gamma(s_{++})$ & $\ln\Gamma(s_\pm)$ & $b_{\max}$\\
\hline
baseline & $+3.38$ & $-3.46$ & $1.59$\\
interorbital ratio $\gamma=0.2$ & $+2.49$ & $-1.26$ & $1.27$\\
interorbital ratio $\gamma=1$ & $+3.26$ & $-4.10$ & $2.12$\\
tip filter $\bigl(\begin{smallmatrix}1&0.3\\0.3&0.3\end{smallmatrix}\bigr)$ & $+2.58$ & $-0.31$ & $1.59$\\
hybridization $t_{ab}=0.1$ & $+3.39$ & $-3.53$ & $1.59$\\
hybridization $t_{ab}=0.2$ & $+3.40$ & $-3.57$ & $1.59$\\
gap anisotropy $A=0.25$ & $+2.63$ & $-2.84$ & $1.15$\\
$|\Delta_b/\Delta_a|=0.5$ & $+1.12$ & $-0.96$ & $1.59$\\
$|\Delta_b/\Delta_a|=0.7$ & $+1.68$ & $-1.65$ & $1.59$\\
$\eta=0.05\Delta$ & $+3.62$ & $-3.84$ & $2.21$\\
$\eta=0.2\Delta$ & $+2.78$ & $-2.78$ & $1.16$\\
moment within each orbital & $+1.35$ & $-2.94$ & $1.39$\\
moment and tip along $\hat{\mathbf x}$ & $+3.38$ & $-3.46$ & $1.59$\\
$V=2$ & $+3.83$ & $-1.85$ & $6.36$\\
two electron pockets & $+2.74$ & $-1.75$ & $1.59$\\
\hline\hline
\end{tabular}

\end{table}

The tests of Secs.~\ref{S-sec:random} and~\ref{S-sec:phase} to~\ref{S-sec:chiral} use random models whose parameters are drawn from fixed distributions, described in each section. Each model is computed for both relative signs with the same draw. We report statistics over models and defect strengths, and we keep the selection of rules strictly apart from the models used to test them. In total these tests comprise about 64\,000 exact calculations, of which 38\,000 belong to Sec.~\ref{S-sec:assumptions}.

We checked every analytic identity of this Supplemental Material numerically on lattice models. These include the particle-hole relation and the channel decomposition, the covariance under time reversal and its consequences for the spin channels, the spin-rotation argument, the absence of information for regions that are not connected, the first-order numerators and kernels, the tunneling form of Anderson's theorem, the helicity selection rules, the symmetry of the chiral vortex under time reversal, and the first-order null of the double ratio for a moment perpendicular to a triplet gap vector. All hold to machine precision, below $10^{-13}$, except where a lattice approximates a continuum statement, as stated in the text.
\section{The sign rule over random band structures}\label{S-sec:random}
This section tests the sign rule beyond the two-pocket model of the main text. Random two-pocket band structures probe how general the rule is, show where it fails, and lead to the restricted rule of the main text and to its variant for small pockets. Throughout, a calculation is one model at one defect strength, evaluated for both relative signs, and a reading is the sign assigned to one of them.

\subsection{Random two-pocket models}\label{S-sec:ensemble}
Random two-pocket models draw the pocket radii $k_a\in[0.7,1.2]$ and $k_b\in[0.55,1]$, the hoppings $|t_o|\in[0.7,1.3]$ and $t'_o\in[-0.15,0.15]|t_o|$, $\cos4\theta$ gap anisotropies $A_o\le0.3$, the hybridization $t_{ab}\le0.2$, the interorbital ratio $\gamma\in[0.2,1]$ of the adatom, $J/V\in[0.3,1]$, a moment along $\hat{\mathbf z}$ or $\hat{\mathbf x}$ with the tip along the moment, and a rank-one tip filter $F=ww^{\rm T}$ with $w=(\cos\beta,\sin\beta)$, $\beta\in[0.25,\pi/2-0.25]$. The gap ratio $|\Delta_b/\Delta_a|$ is drawn log-uniformly from $[0.7,1.4]$ (similar gaps) or $[0.5,2]$ (wide ratios). Both geometries of Sec.~\ref{S-sec:models} are used, with six defect strengths from $V=0.1$ to $2.5$. The window is $[\Delta_{\max},1.8\Delta_{\max}]$ with nine energies on $128\times128$ sites, and $\eta=0.1\Delta_{\max}$. Models whose intraregion annulus reaches the interregion disk, so that interregion vectors receive on-shell intraregion scattering, are excluded from the statistics of this subsection. This removes 179 of the 600 models of the first set below and 265 of the 800 models of the second. The exclusion matters for rules that sum over all interregion vectors. The restricted rule does not need it (Sec.~\ref{S-sec:refined}), and the main text quotes all its numbers without any exclusion.

\begin{figure}[t]
\includegraphics[width=\textwidth]{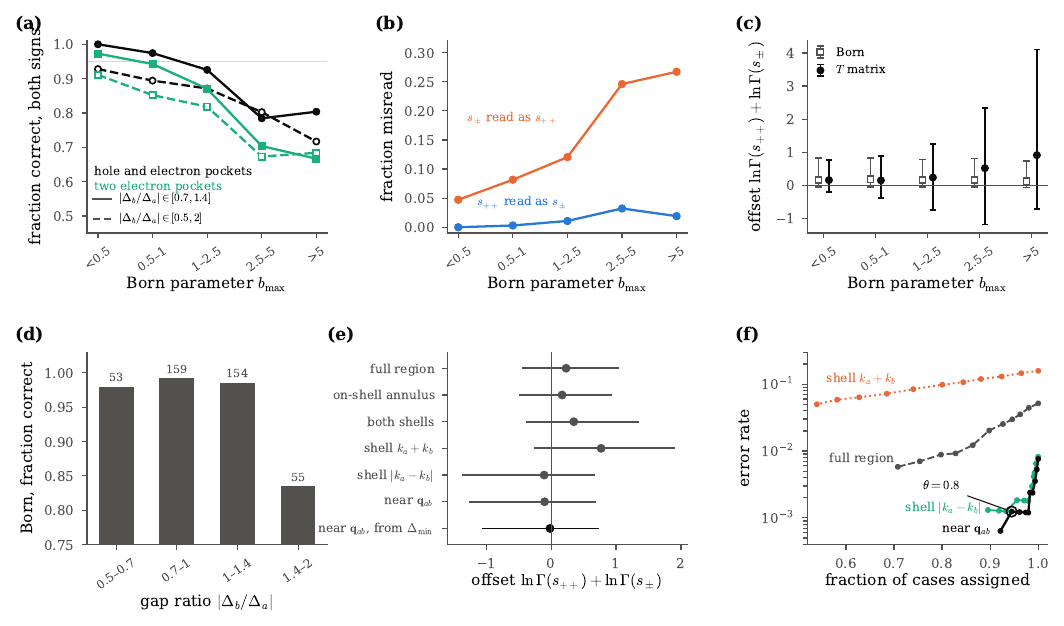}
\caption{\textbf{Over random band structures the errors are one-sided, and the restricted rule removes most of them.} Exact $T$ matrix, $128\times128$ sites. (a)~Fraction of calculations in which both relative signs are read correctly from all interregion vectors (window $[\Delta_{\max},1.8\Delta_{\max}]$) versus the largest Born parameter, for hole and electron pockets (black) and two electron pockets (green), with similar (solid) and wide (dashed) gap ratios. The gray line marks 95\%. (b)~Fractions of $s_{++}$ states with $\ln\Gamma<0$ and of $s_\pm$ states with $\ln\Gamma>0$. (c)~Offset $\ln\Gamma(s_{++})+\ln\Gamma(s_\pm)$, median and 10th to 90th percentiles, in the Born approximation and with the $T$ matrix. (d)~Fraction of models for which the Born approximation gives the correct sign versus the gap ratio, with the number of models. (e)~Offset by region of scattering vectors for the 1766 calculations of the second set with $b_{\max}\le2.5$, window $[\Delta_{\max},1.8\Delta_{\max}]$ unless noted. (f)~Error rate of the assigned readings versus the fraction of readings assigned, as the threshold $\theta$ rises from 0 (right) to 1 (left), on the models not used to choose the rule ($b_{\max}\le2.5$). The circle marks the rule of the main text.}
\label{S-fig:signrandom}
\end{figure}

We first use all interregion vectors. Over 421 models in the two geometries (2526 calculations), the exact $T$ matrix gives both signs correctly in 97.3\% of the calculations with similar gaps and $b_{\max}\le1$, and in 90.7\% of all calculations with $b_{\max}\le2.5$. With hole and electron pockets, similar gaps and $b_{\max}\le1$, both signs are correct in 178 of 180 calculations, and with two electron pockets in 189 of 197. The fraction falls with the Born parameter, to 74\% for $2.5\le b_{\max}<5$, and it is lower for two electron pockets and for wide gap ratios [Fig.~\ref{S-fig:signrandom}(a)]. A second, independent set of 800 models gives the same picture, with 91.0\% of 1766 calculations with $b_{\max}\le2.5$, and 248 of 250 with hole and electron pockets, similar gaps and $b_{\max}\le1$. Without the exclusion, both signs are correct in 87.0\% of the 4603 calculations of the two sets with $b_{\max}\le2.5$, and in 586 of 606 with hole and electron pockets, similar gaps and $b_{\max}\le1$.

The failures are nearly all $s_\pm$ states read as $s_{++}$ [Fig.~\ref{S-fig:signrandom}(b)]. For $b_{\max}\le2.5$ an $s_{++}$ state gives $\ln\Gamma<0$ in 8 of 1403 calculations, while an $s_\pm$ state gives $\ln\Gamma>0$ in 125. The cause is a positive offset of $\ln\Gamma(s_{++})+\ln\Gamma(s_\pm)$ [Fig.~\ref{S-fig:signrandom}(c)]. In the Born approximation it is the intraregion background of Sec.~\ref{S-sec:gamma}, positive in 81\% of the calculations with a median of 0.15. Multiple scattering adds a broadly distributed shift, which raises the median to 0.52 for $2.5\le b_{\max}<5$. A negative $\ln\Gamma$ at an isolated adatom is therefore strong evidence for a sign change. For equal prior probabilities of the two signs it implies $s_\pm$ with probability 0.994 for $b_{\max}\le2.5$, 0.999 for $b_{\max}\le1$ and 0.982 over all calculations, whereas a positive value implies $s_{++}$ with probability 0.92, 0.94 and 0.86. Readings with $|\ln\Gamma|<0.5$ are the least reliable. Discarding them for $b_{\max}\le2.5$ keeps 97\% of the $s_{++}$ and 84\% of the $s_\pm$ readings and raises their accuracy to 99.9\% and 96.6\%.

The Born approximation gives the correct sign for 96.9\% of the models, independently of $V$. Nine of its 13 failures have $|\Delta_b/\Delta_a|\ge1.4$, and it is correct for 84\% of these models against 98 to 99\% otherwise [Fig.~\ref{S-fig:signrandom}(d)], so a larger gap on the pocket at $M$ enhances the background. Under the conditions of the exact inversion (Sec.~\ref{S-sec:gamma}), without intraregion elements of the adatom, the Born sign is correct for all 600 models of a dedicated set with $|\Delta_b/\Delta_a|=0.5$, 1 and 2, and Eq.~\eqref{S-eq:inversionS} holds to $1.3\times10^{-15}$. The intraregion elements of a realistic adatom reverse the Born sign there for 31\% (hole-electron) and 51\% (electron-electron) of the models with $|\Delta_b/\Delta_a|=2$, and for at most 6\% at the other ratios.

\subsection{Vectors near the pocket-center vector}\label{S-sec:refined}
To find where the offset arises, the second set of 800 models records the exact intensities at 16 energies from $0.5$ to $2\Delta_{\max}$ in six regions of interregion vectors around $\mathbf q_{ab}=(\pi,\pi)$, in units of $1/a$. The regions are the full disk $|\mathbf q-\mathbf q_{ab}|<k_a+k_b+0.25$, the on-shell annulus $|k_a-k_b|-0.15\le|\mathbf q-\mathbf q_{ab}|\le k_a+k_b+0.15$, shells of half-width 0.15 around $|\mathbf q-\mathbf q_{ab}|=k_a+k_b$ and $|k_a-k_b|$, separately and together, and the core $|\mathbf q-\mathbf q_{ab}|<0.5$, about half the pocket radii. Figure~\ref{S-fig:signrandom}(e) resolves the offset by region. Its median is 0.23 on the disk and 0.77 on the shell $|\mathbf q-\mathbf q_{ab}|\approx k_a+k_b$, whose vectors join antiparallel points of the two pockets and lie nearest to the intraregion vectors around $\Gamma$. On the shell $|\mathbf q-\mathbf q_{ab}|\approx|k_a-k_b|$ and on the core, whose vectors join nearly parallel points of the pockets, it is $-0.11$ and $-0.10$. The sign-dependent part $[\ln\Gamma(s_{++})-\ln\Gamma(s_\pm)]/2$ behaves oppositely, with medians of 0.94 on the outer shell, 1.42 on the disk and 2.07 on the core. Starting the window at the smaller gap $\Delta_{\min}$ instead of $\Delta_{\max}$, so that it contains the gap edges of both pockets, raises it to 1.99 on the disk and 2.36 on the core. For $b_{\max}\le2.5$ the energy of the Yu-Shiba-Rusinov state does not predict failures. The accuracy with all interregion vectors is 94.7\%, 95.7\% and 95.2\% for $|E_{\rm YSR}|/\Delta_{\min}$ in $[0.5,0.8)$, $[0.8,0.95)$ and $[0.95,1]$, the last including spectra without an in-gap peak.

To find a better rule, we considered 34 candidate rules. They combine each region with each of five windows ($[1,1.4]$, $[1,1.8]$, $[1,2]$ and $[1.4,1.8]\Delta_{\max}$, and from the first energy above $\Delta_{\min}$ to $1.8\Delta_{\max}$), and four of them require two regions or windows to agree. Each rule has a threshold $\theta$ between 0 and 1. A reading with $|\ln\Gamma|\le\theta$ gives no assignment. On half of the models (914 calculations with $b_{\max}\le2.5$) we chose the rule with the highest accuracy among those that assign at least 80\% of the readings, and then the highest fraction assigned. This gives the core with the window from $\Delta_{\min}$ to $1.8\Delta_{\max}$ and $\theta=0.8$. On the other half (852 calculations of 259 models) this restricted rule assigns 94.5\% of the readings with an accuracy of 99.9\% (two errors in 1610). Without a threshold it is correct for 99.2\% of the readings (13 errors in 1704), against 94.8\% for all interregion vectors [Fig.~\ref{S-fig:signrandom}(f) and \Mfig{bench}(d)]. Its misreadings are balanced, 0.5\% for $s_{++}$ and 1.1\% for $s_\pm$. For equal prior probabilities a negative value therefore implies $s_\pm$ with probability 0.995 and a positive one $s_{++}$ with probability 0.990, against 0.996 and 0.909 for all vectors. Without a threshold it is correct for 98.9\% and 99.2\% of the readings with hole and electron pockets for similar and wide gap ratios, and for 100\% and 99.0\% with two electron pockets, against 93\% to 97\% for all vectors. All 13 errors have $b_{\max}>1.7$, and 11 of them have $|\ln\Gamma|\le0.8$. For $b_{\max}>2.5$ (1444 calculations of both halves), the restricted rule is correct for 92.7\% of the readings without a threshold and for 96.1\% of the 88\% it assigns, against 86.2\% for all vectors. Both changes contribute. On the test half, the core with the window from $\Delta_{\max}$ gives 97.5\%, and the full disk with the window from $\Delta_{\min}$ gives 96.4\%. The shell $|\mathbf q-\mathbf q_{ab}|\approx|k_a-k_b|$ with the window from $\Delta_{\min}$ gives 99.2\% as well, but unlike the core it requires the pocket radii.

The numbers above leave out the models in which intraregion scattering reaches the interregion disk. The restricted rule works equally well for them. On all 400 models of the test half (1302 calculations with $b_{\max}\le2.5$) it is correct for 99.0\% of the readings without a threshold (25 errors in 2604), against 92.6\% for all interregion vectors. With the threshold it assigns 93.3\% of the readings with an accuracy of 99.8\% (5 errors in 2430). For $b_{\max}>2.5$ (1098 calculations) it is correct for 90.2\% without a threshold and for 94.3\% of the 85.8\% it assigns. These are the numbers of the main text and of \Mfig{bench}(d).

The Born parameter is not measured directly, but the deepest bound state inside the gap is. Over all defect strengths of the test half, 98.0\% of the assigned readings are correct when this state lies above half of the smaller gap (4024 assigned readings), and 89.3\% when it lies deeper (291). Adatoms with bound states near the gap edge are therefore preferable.

\subsection{Small pockets}\label{S-sec:pockets}
Real materials often have smaller pockets than the random models above. We therefore drew 200 new two-pocket models as above, each at six defect strengths, and computed each as three scaled copies. The first has the pocket radii of the models above ($128\times128$ sites). In the other two the pocket radii and the hybridization are multiplied by $1/2$ and $1/3$ and the gaps by $1/4$ and $1/9$ ($256\times256$ and $384\times384$ sites). The copies share $\Delta/E_F$, the hybridization relative to the gap, and the numbers of pixels and level spacings covered by the pockets and the cores, and they have similar Born parameters (median $b_{\max}=0.93$, 0.91 and 0.93). Only the Fermi energy becomes a smaller fraction of the bandwidth. The mean pocket radius $\bar k=(k_a+k_b)/2$ lies between $0.65/a$ and $1.09/a$ for the full size, $0.33/a$ and $0.54/a$ for half size, and $0.22/a$ and $0.36/a$ for one third. We test the restricted rule with its core scaled to the pockets, $|\mathbf q-\mathbf q_{ab}|<0.6\,\bar k$, with the factor 0.6 fixed from the full-size models.

\begin{figure}[t]
\includegraphics[width=\textwidth]{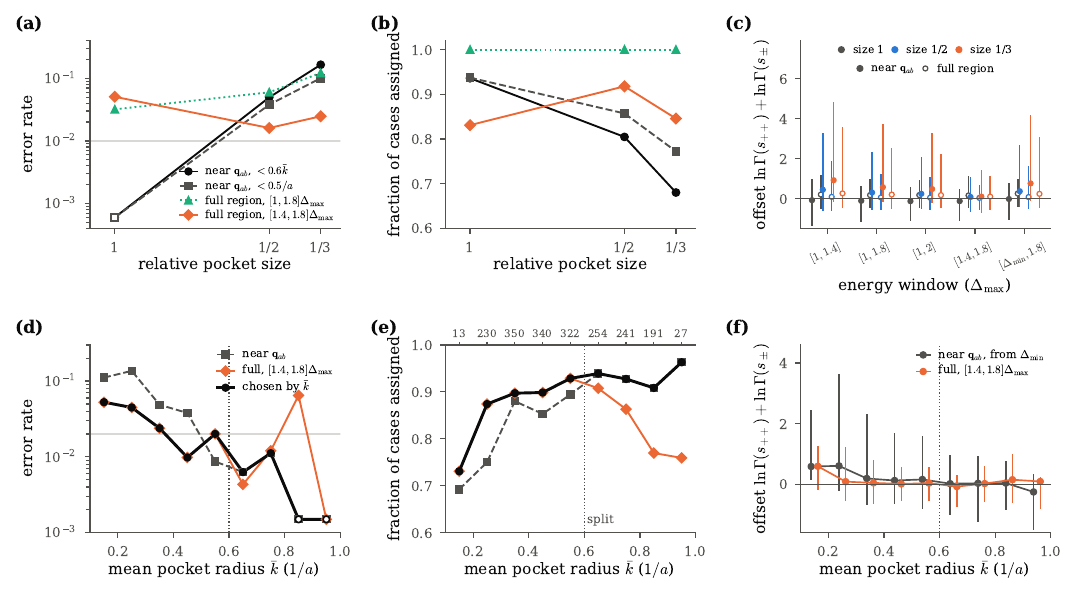}
\caption{\textbf{For small pockets the bias returns at the gap edge, and a window above it largely restores the reading.} (a)~Error rate of the assigned readings and (b)~fraction of readings assigned for four rules versus the relative pocket size, for scaled copies of 200 random models (pocket radii and hybridization times 1, $1/2$ and $1/3$, gaps times 1, $1/4$ and $1/9$, on $128\times128$, $256\times256$ and $384\times384$ sites, $b_{\max}\le2.5$). The rules are the core scaled to $0.6\bar k$ and the fixed core $0.5/a$ with the window from $\Delta_{\min}$ and $\theta=0.8$, all interregion vectors with the window $[1,1.8]\Delta_{\max}$, and all interregion vectors with the window $[1.4,1.8]\Delta_{\max}$ and $\theta=0.4$. Open symbols, no error. (c)~Offset $\ln\Gamma(s_{++})+\ln\Gamma(s_\pm)$ by energy window, median and 10th to 90th percentiles, for the scaled core (filled) and all interregion vectors (open). (d)~Error rate and (e)~fraction assigned versus the mean pocket radius $\bar k$, in bins of $0.1/a$ with the number of calculations at the top of (e), for 600 further models with continuous pocket sizes, for the restricted rule, the small-pocket rule, and the choice between them at $\bar k=0.6/a$ (dotted line). (f)~Offset of the two rules versus $\bar k$, median and 10th to 90th percentiles.}
\label{S-fig:pockets}
\end{figure}

For smaller pockets the offset returns at the gap edge. At full size the scaled core assigns 93.6\% of the 876 readings with $b_{\max}\le2.5$, all 820 correctly, as does the fixed core $0.5/a$ (821 of 821). For smaller pockets it fails, with accuracies of 95.0\% at 80.5\% assigned for half size and 83.5\% at 68.0\% for one third. Neither the fixed core nor all interregion vectors reach 99\% (96.2\% and 94.0\% for half size, 89.9\% and 87.8\% for one third) [Fig.~\ref{S-fig:pockets}(a), (b)]. The errors are again nearly all $s_\pm$ read as $s_{++}$ (51 of 54 and 143 of 150). The offset of the scaled core rises from a median of $-0.03$ at full size to 0.36 and 0.76, with 90th percentiles of 0.73, 2.65 and 4.15, while the sign-dependent part falls from 2.43 to 1.42 and 0.83. The offset sits at the gap edge. For one third its median is 0.92 in the window $[\Delta_{\max},1.4\Delta_{\max}]$ but 0.095 in $[1.4,1.8]\Delta_{\max}$, where the sign-dependent part stays at 0.85 [Fig.~\ref{S-fig:pockets}(c)]. The copies share $\Delta/E_F$ and the pixel counts, and the lattice size is ruled out below, so the change comes from the band structure away from the pockets, whose Fermi energy becomes a small fraction of the bandwidth. Which feature of the band structure sets the offset is not isolated here.

For small pockets, the procedure of Sec.~\ref{S-sec:refined}, applied to half of the one-third-size models with every region and window and $\theta=0$, 0.1, \ldots, 1, selects the full disk with the window $[1.4,1.8]\Delta_{\max}$ and $\theta=0.4$. On the other half it assigns 86.9\% of the readings with an accuracy of 98.3\% (95.1\% without a threshold). For half size, which did not enter the selection, it assigns 91.8\% with an accuracy of 98.4\%. For full-size pockets it is worse than the core, with 94.9\% for the scaled copies and 93.7\% at 79\% assigned over the 1766 calculations of Sec.~\ref{S-sec:refined}, against 99.9\% for the restricted rule. The two rules therefore apply to different regimes. The core with the window from $\Delta_{\min}$ suits pockets with $\bar k\ge0.65/a$, and the disk above $1.4\Delta_{\max}$ suits $\bar k\le0.54/a$.

To check the lattice size, we recomputed 160 copies with half and one third size, at $V=0.6$ and $1.5$, on $384\times384$ and $576\times576$ sites. For the 81 pairs with $b_{\max}\le2.5$, the scaled-core $\ln\Gamma$ changes by less than $\max(0.1,0.1|\ln\Gamma|)$ in 95.7\% of the 162 readings, with a median change of 0.004. The three readings that change by more than 1 lie at $|\ln\Gamma|\approx2$ to 7 and keep their sign. All 91 readings assigned at both sizes agree, and every rule makes the same number of errors at both sizes.

\subsection{Choosing the rule by the pocket size}\label{S-sec:choice}
To test the choice between the two rules, we drew 600 further models as in Sec.~\ref{S-sec:pockets}, at five defect strengths from $V=0.1$ to 1.5, each with its own pocket scale drawn uniformly from $[0.25,1]$, on $N=2\lceil64/s_p\rceil$ sites per side (130 to 510) for scale $s_p$. The 1968 calculations with $b_{\max}\le2.5$ cover mean pocket radii from $\bar k=0.17/a$ to $0.93/a$. The restricted rule is used for $\bar k\ge0.6/a$ and the small-pocket rule below, with the split fixed in advance between the pocket sizes of Sec.~\ref{S-sec:pockets}. Since QPI measures the pocket radii, the choice needs no extra information.

For $\bar k\ge0.6/a$ the restricted rule assigns 92.8\% of the readings with an accuracy of 99.4\% (8 errors in 1323), and for $\bar k<0.6/a$ the small-pocket rule assigns 90.0\% with an accuracy of 97.7\% (52 errors in 2258). Together they assign 91.0\% of the 3936 readings with an accuracy of 98.3\%, against 96.7\% for the restricted rule and 97.8\% for the small-pocket rule alone [Fig.~\ref{S-fig:pockets}(d), (e)]. Between the size classes of Sec.~\ref{S-sec:pockets}, $0.54/a<\bar k<0.65/a$, the choice errs in 3 of 543 readings, and the split is not critical. Moved between $0.45/a$ and $0.80/a$, it gives 98.3\% to 98.5\%. The ten models left out because of their overlap do not change these numbers (98.3\% of 90.9\% assigned for all 600 models). The accuracy falls for the smallest pockets, to 95.5\% at 86.6\% assigned for $\bar k<0.3/a$ (19 errors in 421, 17 of them $s_\pm$ read as $s_{++}$) and to 89\% for the 48 calculations with $\bar k<0.22/a$, below every pocket of Sec.~\ref{S-sec:pockets}, against 98.7\% for $\bar k\ge0.3/a$. There the offset in the window $[1.4,1.8]\Delta_{\max}$ spreads again, with a 90th percentile of 1.2, against 0.3 to 0.8 for $0.3/a\le\bar k<0.8/a$ [Fig.~\ref{S-fig:pockets}(f)]. No region, window and threshold of this set reaches 98\% at a fraction assigned of at least 75\% for $\bar k<0.3/a$ (at most 97.1\%), while the threshold 0.8 instead of 0.4 gives 97.8\% at 65\% assigned.

\subsection{Further adatoms and nonmagnetic defects}\label{S-sec:defects}
With exact multiple scattering among up to eight adatoms with parallel or random moments, at least four sites apart, further adatoms never changed a correct sign of the single adatom, for all interregion vectors (20 models in two geometries) and for the restricted rule (80 models). For the restricted rule they shift $\ln\Gamma$ by $-0.025$ to $+0.033$ (10th to 90th percentiles) and by at most 0.34, and the rule assigns 577 of the 600 readings with two to eight adatoms, all correctly [Fig.~\ref{S-fig:defects}(a)]. For pockets one third of the size and the small-pocket rule, four adatoms leave the accuracy at 97.3\% (single adatom, 97.1\%). Every channel intensity grows by the structure factor 4 of four equal scatterers, $\ln\Gamma$ moves by less than 0.08, and no sign changes.

Four or sixteen nonmagnetic defects at random positions lower $\ln\Gamma$ for both signs. For the restricted rule (50 models with $b_{\max}\le2.5$) the medians of the shift are 0.41 ($s_{++}$) and 0.22 ($s_\pm$) for sixteen defects, with a broad spread (10th percentile $-2.3$ for $s_{++}$). The rule then assigns 90.2\% of the 1600 readings with an accuracy of 98.3\%, and without a threshold it is correct for 96.6\% of them. All 24 errors read $s_{++}$ as $s_\pm$, in 10 of the 14 defect configurations of each of two hole-electron models. In one ($b_{\max}=0.66$) the single adatom gives $\ln\Gamma(s_{++})=+1.20$ and the configurations $-0.89$ to $-1.67$. In the other ($b_{\max}=2.30$) the single adatom already gives $-0.35$, below the threshold, and the configurations $-0.99$ to $-1.60$. For pockets one third of the size, nonmagnetic defects lower the accuracy of the small-pocket rule from 97.1\% to 93.0\% at 83.0\% assigned, for one and four adatoms alike [Fig.~\ref{S-fig:defects}(b)]. They add charge-channel intensity, by median factors of 13 and 59 for 4 and 16 defects around one adatom, but almost no spin-channel intensity (median change 0.2\%, 90th percentile 2\%). The reason is time reversal. The tip-odd channels vanish at a nonmagnetic defect (Sec.~\ref{S-sec:trs}), and its multiple scattering with the adatom is weak. $\Gamma$ then compares the spin channels of the adatom with charge channels dominated by the other defects, whose couplings no longer cancel. The 36 readings that turn wrong are all $s_\pm$ read as $s_{++}$, and a higher threshold does not help ($\theta=1$ gives 93.9\% at 49\% assigned). The sign rule therefore needs fields of view without nonmagnetic defects, while further magnetic adatoms of the same species do no harm. Near nonmagnetic defects a negative $\ln\Gamma$ is not conclusive.

\subsection{Self-consistent gaps and lattice size}\label{S-sec:selfconsistent}
\begin{figure}[t]
\includegraphics[width=\textwidth]{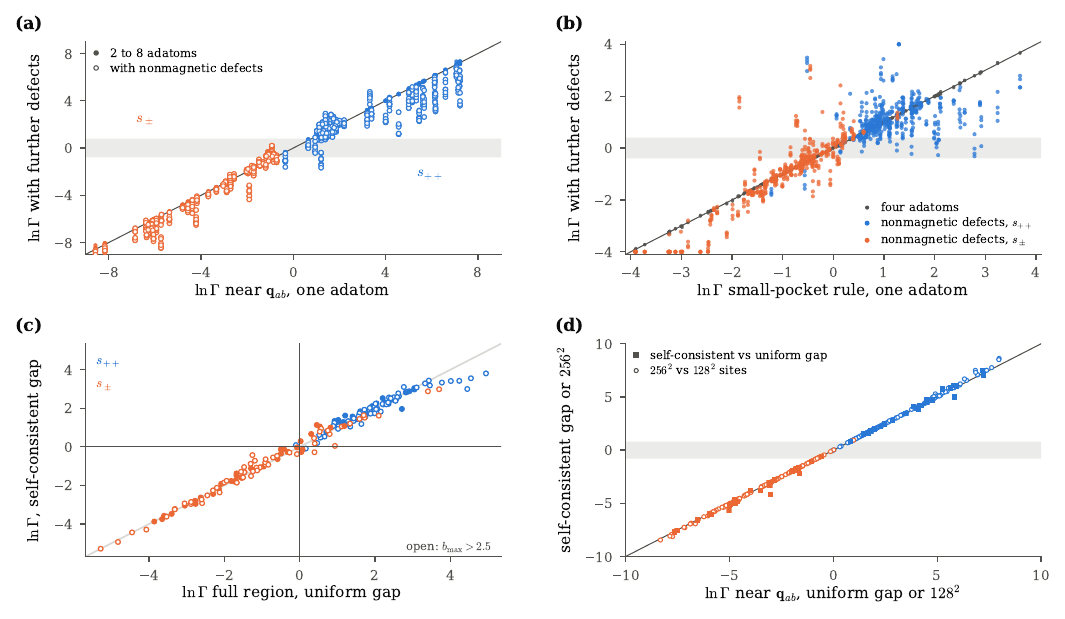}
\caption{\textbf{Further adatoms, gap suppression and lattice size keep the sign, but nonmagnetic defects can change it.} (a)~$\ln\Gamma$ near $\mathbf q_{ab}$ with two to eight adatoms (filled) and with 4 or 16 nonmagnetic defects (open) against that of the single adatom of the same model, for $s_{++}$ (blue) and $s_\pm$ (orange), $b_{\max}\le2.5$. Gray band, $|\ln\Gamma|\le0.8$. (b)~$\ln\Gamma$ of the small-pocket rule with four adatoms (gray) or with 4 or 16 nonmagnetic defects (blue for $s_{++}$, orange for $s_\pm$) against that of the single adatom, for pockets one third of the size. Gray band, $|\ln\Gamma|\le0.4$. Values beyond $\pm4$ are drawn at the edge. (c)~$\ln\Gamma$ from all interregion vectors with the self-consistent gap against the uniform gap, filled for $b_{\max}\le2.5$. (d)~$\ln\Gamma$ near $\mathbf q_{ab}$ with the self-consistent gap against the uniform gap (squares), and on $256\times256$ against $128\times128$ sites (circles).}
\label{S-fig:defects}
\end{figure}

A magnetic adatom suppresses the gap around it. We solve the gap equation with on-site pairing interactions fitted to the bulk gaps (pair-hopping fraction 0.5, temperature $0.1\Delta_a$) on a $32\times32$ torus with the adatom. The change of the gaps then enters exactly as an extended defect in a $96\times96$ host, and we compare $\ln\Gamma$ with that of the uniform gap (32 models, $V=0.3$, 1 and 2). All 96 calculations converge. The gap at the adatom changes by a median of 38\% (10th to 90th percentiles 11\% to 80\%) and changes sign in two of 192 cases. With all interregion vectors, the sign agrees with the uniform gap in 31 of 33 calculations with $b_{\max}\le2.5$. In both disagreements the uniform gap gives the wrong sign, $\ln\Gamma(s_\pm)=+0.074$ and $+0.041$, and the self-consistent gap the correct one, $-0.14$ and $-0.27$. Over all 96 calculations self-consistency turns four wrong signs into correct ones and one correct sign into a wrong one, at $b_{\max}=8.2$, where $\ln\Gamma(s_{++})$ moves from $+0.16$ to $-0.09$ [Fig.~\ref{S-fig:defects}(c)]. It shifts $\ln\Gamma$ by $-0.28$ to $+0.21$ for $s_{++}$ and $-0.22$ to $+0.30$ for $s_\pm$ (10th to 90th percentiles). Between $24\times24$ and $40\times40$ tori the results change by at most 0.004. We also tested the restricted rule on 32 further models on a $24\times24$ torus, at $V=0.3$ and 1, with extended defects of 1 to 61 sites and a largest gap change with a median of 23\% of $\Delta_a$. For the 28 calculations with $b_{\max}\le2.5$, the rule assigns 55 of the 56 readings both with the uniform and with the self-consistent gap, and all assignments agree and are correct [Fig.~\ref{S-fig:defects}(d)].

To check the lattice size, we recomputed 400 calculations of the test half of Sec.~\ref{S-sec:refined} ($V=0.6$ and 1.5) on $192\times192$ and $256\times256$ sites. For the 120 calculations with $b_{\max}\le2.5$, the restricted $\ln\Gamma$ changes between $N=192$ and 256 by a median of 0.002 and at most 0.060, and the signs coincide at $N=128$, 192 and 256. Without a threshold 3 of the 240 readings are wrong at every size, and with $\theta=0.8$ one of 222 assigned readings. Between $N=128$ and 256 the restricted $\ln\Gamma$ changes by more than 0.1 in 28 readings, all with $|\ln\Gamma|>4.6$ and by at most 9\% [Fig.~\ref{S-fig:defects}(d)].

\subsection{Data requirements over the random models}\label{S-sec:randompower}
For every calculation we evaluated the closed form~\eqref{S-eq:powerS} from its window intensities, with $|\mathbf P|=0.5$ and $\rho_0$ the clean density of states at $1.2\Delta_{\max}$. For the restricted rule the core contains 325 of the 6309 pixels of the full disk on $128\times128$ sites. The smaller signal is largely compensated by the smaller noise. In the baseline model the noise for 99\% probability changes by less than a factor of 1.7 in either direction (Sec.~\ref{S-sec:stats}). For the test calculations of Sec.~\ref{S-sec:refined} with $b_{\max}\le2.5$, the weaker of the two signs needs $\nu^*=0.0025$ with the full disk and $0.0024$ with the restricted rule (medians, with 10th and 90th percentiles of 0.0006 and 0.008 for both). The ratio of the two lies between 0.55 and 1.8 for 80\% of the calculations. By defect strength the medians are 0.001 at $V=0.1$, 0.003 at $V=0.3$ and 0.004 to 0.005 at $V=0.6$, below the baseline values. The window above $1.4\Delta_{\max}$ of the small-pocket rule carries a weaker signal. For the scaled copies with the field of view of each size it needs $\nu^*=0.0010$ at half size and 0.0006 at one third (medians of the weaker sign, with 10th percentiles of $2\times10^{-4}$ and $7\times10^{-5}$), against 0.0026 for the scaled core at full size. For the models with continuous pocket sizes, the choice by $\bar k$ needs median noise levels of $\nu^*=0.0024$ for $\bar k\ge0.6/a$ and 0.0011 below.

\subsection{Assumptions of the random models}\label{S-sec:assumptions}
The random models above share several restrictions. The potential and the exchange of the adatom have the same orbital matrix with equal diagonal elements, the potential is repulsive, the bands have no spin-orbit coupling, the gap ratio lies between 0.5 and 2, and the maps are taken at zero temperature. We lifted these restrictions one at a time on new models drawn from the same ranges of band parameters, and we excluded no model. Table~\ref{S-tab:assumptions} lists the results of the restricted rule for $b_{\max}\le2.5$.

The orbital structure of the adatom matters most. The cancellation of the couplings requires proportional vertices, condition (c) of Sec.~\ref{S-sec:gamma}. A single adatom level that hybridizes with both pockets satisfies it, with $V_{\rm orb}=J_{\rm orb}=hh^{\rm T}$, where $h$ holds the two hybridization amplitudes. For random amplitudes and random signs of $V$ the rule keeps its accuracy. For the opposite extreme we drew two unrelated symmetric matrices for $V$ and $J$, with random signs of all elements (diagonal elements between 0.3 and 1, off-diagonal elements between 0.2 and 1 in magnitude). The accuracy then falls to 97.3\% of the assigned readings, and the errors affect both signs. A second adatom species detects most of them. For two adatoms with independent matrices on the same band structure, both readings are assigned and agree in 75\% of 29\,019 pairs, and then 99.8\% are correct. They are assigned and disagree in 3.5\%. Step (iv) of the protocol is therefore necessary when the orbital structure of the adatom is unknown.

Spin-orbit coupling does not change the accuracy for proportional vertices. We drew Rashba couplings up to $\alpha=0.3$ on both orbitals, equal to the gap $\Delta_a$, with the moment and the tip along $\hat{\mathbf z}$ or $\hat{\mathbf x}$. Larger gap ratios lower the contrast, so that more readings stay below the threshold. For ratios from 3 to 5 the rule assigns less than half of the readings. Thermal broadening, applied as the convolution of the maps with $-f'(E)$ (gap ratios from 0.71 to 1.4, $V=0.1$ to 1), has little effect up to $k_BT=0.1\Delta_{\max}$. At $k_BT=0.3\Delta_{\max}$ the thermal width, about $3.5k_BT$, exceeds the energy window of the rule. For $\Delta_{\max}=2.3$~meV, as in FeSe~\cite{Sprau2017}, $0.1\Delta_{\max}$ corresponds to 2.7~K.

\begin{table}[t]
\caption{\textbf{The restricted rule tolerates most deviations from the random models, but not unrelated orbital matrices.} Readings of the restricted rule (window from $\Delta_{\min}$ to $1.8\Delta_{\max}$, vectors within $0.5/a$ of $\mathbf q_{ab}$) with $b_{\max}\le2.5$, fraction correct without a threshold, fraction assigned with $|\ln\Gamma|>0.8$, and fraction of these that is correct. Six defect strengths from $V=0.1$ to 2.5 (four up to 1 for the thermal rows), $J/V\in[0.3,1]$, exact $T$ matrix, $128\times128$ sites. The rows use 800 models (orbital matrices), 200 (spin-orbit coupling), 400 (gap ratios) and 100 (temperature).}
\label{S-tab:assumptions}
\begin{tabular}{lrrrr}
\hline\hline
Adatom, host or temperature & Readings & Correct & Assigned & Correct if assigned\\
\hline
one matrix, equal diagonal, $V>0$ (control) & 5121 & 99.0\% & 93.9\% & 99.7\%\\
one matrix, random signs of $V$ and $\gamma$ & 5121 & 97.8\% & 89.9\% & 99.5\%\\
one hybridized level, $V_{\rm orb}=J_{\rm orb}=hh^{\rm T}$ & 6722 & 99.2\% & 94.3\% & 99.8\%\\
two unrelated matrices for $V$ and $J$ & 13518 & 94.6\% & 88.0\% & 97.3\%\\
one matrix, Rashba coupling $\alpha\le0.3$ & 1264 & 99.0\% & 94.9\% & 99.9\%\\
two unrelated matrices, $\alpha\le0.3$ & 1685 & 94.5\% & 89.0\% & 97.2\%\\
hybridized level, gap ratio 2 to 3 & 1561 & 98.2\% & 77.1\% & 99.8\%\\
hybridized level, gap ratio 3 to 5 & 1971 & 92.0\% & 46.2\% & 98.5\%\\
control at $T=0$ ($\eta=0.05\Delta_{\max}$) & 567 & 99.8\% & 95.2\% & 100.0\%\\
$k_BT=0.1\Delta_{\max}$ & 567 & 99.6\% & 93.5\% & 100.0\%\\
$k_BT=0.2\Delta_{\max}$ & 567 & 96.8\% & 82.0\% & 99.8\%\\
$k_BT=0.3\Delta_{\max}$ & 567 & 86.9\% & 75.7\% & 97.0\%\\
\hline\hline
\end{tabular}

\end{table}

\subsection{More than two pockets}\label{S-sec:threepockets}
With $n$ pockets, the relative signs form $n-1$ independent products. Each pair $(i,j)$ whose interpocket vector $\mathbf q_{ij}$ differs from all other interpocket and intrapocket vectors gives its own reading $s_{ij}$. The readings must satisfy $s_{ij}s_{jk}s_{ki}=+1$ around every closed loop of pockets, which checks them without a model. We tested this on a three-orbital model with a hole pocket at $\Gamma$, $\xi_a=2(\cos k_x+\cos k_y)-3$, and electron pockets at $X=(\pi,0)$ and $Y=(0,\pi)$, $\xi_b=2\cos k_x-2\cos k_y+3.4$ and $\xi_c=-2\cos k_x+2\cos k_y+3.4$, with singlet gaps $\Delta_a=0.3$, $s_b\Delta_a$ and $s_c\Delta_a$. The adatom has $V=0.5$, $J=0.3$ and the interorbital ratio 0.5 between all orbitals, and the tip filter projects on $(a+b+c)/\sqrt3$. The cores of radius $0.5/a$ lie at $(\pi,0)$, $(0,\pi)$ and $(\pi,\pi)$ (exact $T$ matrix, $128\times128$ sites, $b_{\max}=2.1$). Table~\ref{S-tab:threepocket} shows that all three readings are correct for the three sign structures, including one with opposite signs on the two electron pockets, and that every loop product is $+1$. Pairs that share an interpocket vector cannot be separated in this way. Examples are electron pockets folded onto the same point and concentric pockets, whose interpocket vectors overlap with the intrapocket ones, as for the helicity bands of Sec.~\ref{S-sec:helicity}. These cases need templates from a band-structure model.

\begin{table}[t]
\caption{\textbf{Each pair of pockets is read separately in a three-pocket model.} Window-integrated $\ln\Gamma$ at the cores around the three interpocket vectors, for three structures of the gap signs on the electron pockets at $X$ and $Y$ relative to the hole pocket at $\Gamma$ (exact $T$ matrix, $128\times128$ sites).}
\label{S-tab:threepocket}
\begin{tabular}{lrrr}
\hline\hline
Signs at $X$, $Y$ relative to $\Gamma$ & $\Gamma X$ & $\Gamma Y$ & $XY$\\
\hline
$+,+$ & $+2.12$ & $+2.12$ & $+8.51$\\
$-,-$ & $-1.61$ & $-1.61$ & $+7.99$\\
$+,-$ & $+1.90$ & $-1.49$ & $-10.27$\\
\hline\hline
\end{tabular}

\end{table}

\section{A single connected Fermi surface}\label{S-sec:dwave}
\begin{figure}[t]
\includegraphics[width=0.62\textwidth]{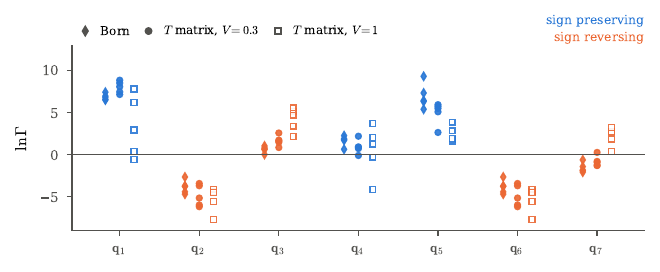}
\caption{\textbf{On a single connected Fermi surface the rule fails at some octet vectors.} $\ln\Gamma$ at the seven octet vectors of the $d$-wave model, colored by the relative sign of the connected gap-edge points, in the Born approximation (diamonds) and with the $T$ matrix for $V=0.3$ (filled circles) and $V=1$ (open squares). Each vector shows five energies from $0.15\Delta_0$ to $0.45\Delta_0$ ($256\times256$ sites).}
\label{S-fig:dwave}
\end{figure}

For each energy $E$ we locate the point $\mathbf k$ on the Fermi surface of the $d$-wave model, between the node and the antinode, where $|\Delta_{\mathbf k}|=E$, and construct the seven octet vectors $\mathbf q_i=\mathbf k-\mathbf k'_i$ to the symmetry-related points $\mathbf k'_i$ of the constant-energy contour~\cite{McElroy2003,WangLee2003}. The relative sign $\sgn(\Delta_{\mathbf k}\Delta_{\mathbf k'_i})$ is $+1$ for $\mathbf q_1$, $\mathbf q_4$ and $\mathbf q_5$, and $-1$ for $\mathbf q_2$, $\mathbf q_3$, $\mathbf q_6$ and $\mathbf q_7$. The intensities are summed over disks of radius $0.06$ around each vector, and $\ln\Gamma$ is evaluated at five energies from $0.15\Delta_0$ to $0.45\Delta_0$. Figure~\ref{S-fig:dwave} shows the results. The rule is correct at $\mathbf q_1$, $\mathbf q_2$, $\mathbf q_5$ and $\mathbf q_6$ at all energies for weak scattering, it fails at $\mathbf q_3$, and it is unreliable at $\mathbf q_4$ and $\mathbf q_7$. For $V=1$ it also fails at $\mathbf q_1$ at the highest energy. On a single connected Fermi surface, pairs of points with both relative signs contribute to the same vector, and scattering off the octet points is not negligible, so the two-region structure of Sec.~\ref{S-sec:gamma} is absent. The rule is designed for regions that are separated in momentum.

\section{Statistics of the sign}\label{S-sec:stats}
Each of the four spectra $\rho_{\pm\mathbf P}(\mathbf R,\pm E)$ carries independent white noise of standard deviation $\sigma_m$ per pixel and energy. The channels of Eq.~\eqref{S-eq:inversion4} are orthogonal combinations of the four spectra, so their noise is independent, with variances $\sigma_m^2/4$ for $\rho_0$ and $\rho_c$ and $\sigma_m^2/4|\mathbf P|^2$ for $\rho_s$ and $\rho_{cs}$. After the Fourier transform over a field of view of $n_R$ pixels, each $\mathbf q$ pixel of channel $X$ carries Gaussian noise $n$ with $\langle|n|^2\rangle=s_X^2=n_R\sigma_X^2$. The real-space noise is real, so $n(-\mathbf q)=n(\mathbf q)^*$. The noise is circular complex Gaussian and independent between different pairs $\{\mathbf q,-\mathbf q\}$, and real on the self-conjugate pixels $\mathbf q=-\mathbf q$.

Noise raises each intensity by a floor and adds to its variance. For a pixel with signal $\mu$, $|\mu+n|^2=|\mu|^2+2\,\mathrm{Re}(\mu^*n)+|n|^2$ has mean $|\mu|^2+s^2$ and variance $2s^2|\mu|^2+s^4$, because $\mathrm{Re}(\mu^*n)$ has variance $|\mu|^2s^2/2$, $|n|^2$ is exponentially distributed, and the two are uncorrelated. Summing over $M$ independent pixels and energies, the intensity with the noise floor subtracted, $\tilde W_X=\hat W_X-Ms_X^2$, is unbiased with variance $2s_X^2W_X+Ms_X^4$. The regions $Q$ used here are symmetric under $\mathbf q\to-\mathbf q$, and the signal is Hermitian too, $\delta\rho_X(-\mathbf q)=\delta\rho_X(\mathbf q)^*$. The two pixels of a pair then contribute the same intensity, and a self-conjugate pixel has twice the variance of a circular one, so that with $M$ counting all pixels
\begin{equation}
v_X=2\bigl(2s_X^2W_X+Ms_X^4\bigr)
\label{S-eq:vX}
\end{equation}
exactly. All numbers below use Eq.~\eqref{S-eq:vX}, and the Monte Carlo simulations draw noise with $n(-\mathbf q)=n(\mathbf q)^*$. Treating the pixels as independent would overestimate the probability of a correct sign.

\begin{figure}[t]
\includegraphics[width=0.75\textwidth]{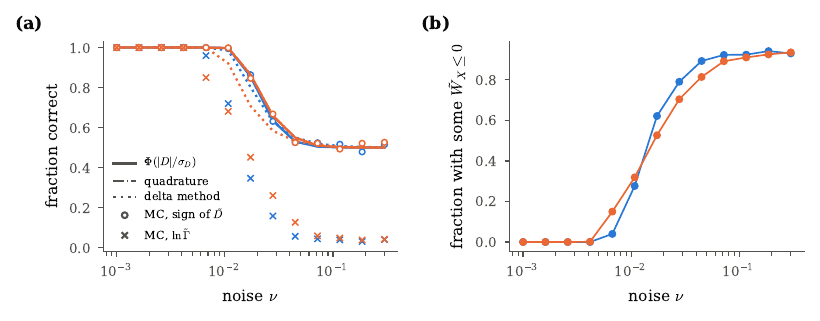}
\caption{\textbf{The closed-form probability of a correct sign agrees with Monte Carlo simulations.} Two-pocket model ($V=0.5$, $|\mathbf P|=0.5$, $128\times128$ sites, nine energies). (a)~Probability of a correct sign from Eq.~\eqref{S-eq:powerS} (solid), from Eq.~\eqref{S-eq:quadrature} (dash-dotted) and from the delta method for $\ln\tilde\Gamma$ (dotted), with Monte Carlo (MC) simulations for the sign of $\tilde D$ (circles) and of $\ln\tilde\Gamma$ (crosses), for $s_{++}$ (blue) and $s_\pm$ (orange), 800 realizations each with noise that is white in real space. (b)~Fraction of realizations in which some intensity with the noise floor subtracted is not positive, so that $\ln\tilde\Gamma$ is undefined.}
\label{S-fig:stats}
\end{figure}

Without noise the rule reads $\sgn\ln\Gamma=\sgn D$ with $D=W_sW_0-W_cW_{cs}$. The estimate $\ln\tilde\Gamma$ is undefined whenever one of the $\tilde W_X$ is not positive, which for $V=0.5$ happens in about a third of the realizations at the noise level of 99\% probability, and in more than half at 1.5 times that level [Fig.~\ref{S-fig:stats}(b)]. We therefore use the cross difference $\tilde D=\tilde W_s\tilde W_0-\tilde W_c\tilde W_{cs}$, which is always defined and has the same sign as $D$ without noise. Because the four channels are independent, products of independent unbiased estimates are unbiased, and
\begin{equation}
\langle\tilde D\rangle=D,\qquad
\sigma_D^2=\mathrm{var}\,\tilde D=v_sv_0+v_sW_0^2+v_0W_s^2+v_cv_{cs}+v_cW_{cs}^2+v_{cs}W_c^2
\label{S-eq:Dmoments}
\end{equation}
exactly, using $\mathrm{var}(XY)=\mathrm{var}X\,\mathrm{var}Y+\mathrm{var}X\,\langle Y\rangle^2+\mathrm{var}Y\,\langle X\rangle^2$ for independent $X$ and $Y$.

For $M\gg1$ each $\tilde W_X$ is Gaussian by the central limit theorem. Treating $\tilde D$ as Gaussian gives \Meq{power},
\begin{equation}
P_{\rm correct}\simeq\Phi\bigl(|D|/\sigma_D\bigr).
\label{S-eq:powerS}
\end{equation}
The product structure makes $\tilde D$ skewed when the relative noise of the intensities is not small. A more accurate form keeps the $\tilde W_X$ Gaussian but does not linearize the products. For given $\tilde W_0=w_0$ and $\tilde W_{cs}=w_{cs}$, $\tilde D$ is Gaussian with mean $w_0W_s-w_{cs}W_c$ and variance $w_0^2v_s+w_{cs}^2v_c$, and
\begin{equation}
P(\tilde D>0)=\bigl\langle\Phi\bigl[(w_0W_s-w_{cs}W_c)/(w_0^2v_s+w_{cs}^2v_c)^{1/2}\bigr]\bigr\rangle_{w_0,w_{cs}},
\label{S-eq:quadrature}
\end{equation}
where the average is over the two independent Gaussian variables. The integrand depends only on the polar angle of $(w_0,w_{cs})$, so the average reduces to a one-dimensional integral over this angle with the closed-form angular density of the Gaussian vector, which we evaluate with the trapezoidal rule. A two-dimensional Gauss-Hermite quadrature would converge slowly, because the integrand is discontinuous at the origin. For structured signals on about 4000 pixels, with independent pixels and with real-space noise, Eq.~\eqref{S-eq:quadrature} agrees with Monte Carlo simulations within $1.7$ binomial standard errors from probabilities near one down to $0.65$ and $0.77$. Eq.~\eqref{S-eq:powerS} underestimates the probability by up to $8.5$ standard errors where it is high, and is therefore conservative there. The standard errors are binomial, with $p(1-p)$ floored at $10^{-4}$. For the two-pocket model of \Mfig{stats}, with $M=56781$ pixels and energies, Eqs.~\eqref{S-eq:powerS} and~\eqref{S-eq:quadrature} agree with Monte Carlo simulations within $3.4$ standard errors at all noise levels and polarizations tested, with 800 realizations per point. Over 288 random configurations, Eq.~\eqref{S-eq:quadrature} agrees with Monte Carlo simulations within 2.7 standard errors, and Eq.~\eqref{S-eq:powerS} lies between $4.1$ standard errors below and $2.5$ above. The delta method for $\ln\tilde\Gamma$, $\mathrm{var}\ln\tilde\Gamma\simeq\sum_Xv_X/W_X^2$, is accurate only while all $\tilde W_X>0$ with high probability, and it overestimates the probability near the threshold [Fig.~\ref{S-fig:stats}(a)].

In the two-pocket model with $|\mathbf P|=0.5$ and a $128\times128$ field of view, a correct sign with probability 0.99 requires $\sigma_m\le\nu^*\rho_0$, where $\rho_0$ is the channel-0 density of states at $1.2\Delta$. The threshold is $\nu^*=0.0056$ and $0.0032$ for $V=0.2$ ($s_{++}$ and $s_\pm$), $0.0118$ and $0.0119$ for $V=0.5$, and $0.0124$ and $0.0171$ for $V=1.5$. Treating the pixels as independent would give values larger by the factor $2^{1/4}\approx1.19$. For weakly polarized tips the noise of the spin channels dominates $\sigma_D$, and $\nu^*\propto|\mathbf P|$ [\Mfig{stats}(b)]. The signal of one defect is concentrated within its decay length, while the noise per $\mathbf q$ pixel grows with $n_R$, so the field of view should be a few decay lengths around each defect. Intensities of several defects of the same species add, which increases $D/\sigma_D$ roughly in proportion to their number. The restricted rule uses only the 325 pixels within $0.5/a$ of $\mathbf q_{ab}$, against 6309 for the disk, and gives $\nu^*=0.0051$ and $0.0041$ for $V=0.2$, $0.0079$ and $0.0127$ for $V=0.5$, and $0.0203$ and $0.0194$ for $V=1.5$. The baseline model is favorable, however. Over the random models (Sec.~\ref{S-sec:randompower}) the weaker of the two signs needs $\nu^*=0.0025$ with the disk and $0.0024$ with the restricted rule (medians).

Shot noise sets a lower bound for the measuring time. For a junction conductance $G_t$ at bias $V_b$ and a lock-in modulation $V_m$ (rms), the relative noise in the bandwidth $\Delta f$ is $\nu=(2eV_b\Delta f/G_t)^{1/2}/V_m$. With $G_t=100$~nS, $V_b=3$~mV and $V_m=0.2$~mV this gives $\nu=4.9\times10^{-4}(\Delta f/{\rm Hz})^{1/2}$. A noise level of $0.0024$ then takes 21~ms per value, with $\Delta f=1/2\tau$ for the averaging time $\tau$. The maps at $128\times128$ pixels, nine energies, two biases and two polarizations need 3.4~h, and 16~h for $\nu=0.0011$. Amplifier noise and mechanical noise add to these times, and several adatoms in the field of view shorten them.

The likelihood-ratio test of Sec.~\ref{S-sec:helicity}, applied to the two-pocket model with the channels whitened by their noise variances, is more sensitive than the double ratio for weak scattering, because it uses the full $(\mathbf q,E)$ structure of the templates. For strong scattering the first-order templates are wrong. For $V=1.5$ in the $s_\pm$ state the test picks $s_{++}$ in every realization up to $\nu=0.045$, and in $88\%$ and $67\%$ of them at $\nu=0.12$ and $0.3$, while the double ratio gives the correct sign wherever its probability is high [\Mfig{stats}(c)].

Exact templates are affordable, because the defect-induced maps are linear in the entries of the on-site $T$ matrix, Eq.~\eqref{S-eq:dA}. With $K^X_{bc}(\mathbf R)=[G(-\mathbf R)XG(\mathbf R)]_{cb}$ and its Fourier transform $\mathcal F K^X_{bc}(\mathbf q)$,
\begin{equation}
\delta\rho_X(\mathbf q)=\frac{i}{4\pi}\sum_{bc}\Bigl[T_{bc}\,\mathcal FK^X_{bc}(\mathbf q)-T^*_{bc}\,\bigl(\mathcal FK^X_{bc}(-\mathbf q)\bigr)^*\Bigr].
\label{S-eq:templatebank}
\end{equation}
Precomputing $\mathcal FK^X_{bc}$ on the masked pixels reduces each template to a small matrix product, which makes a global search over the couplings affordable. For each hypothesis we search a $49\times49$ grid of $(V,J)\in[-3,3]^2$ on the noiseless data and refine the best point with the Nelder-Mead method~\cite{NelderMead1965}. For each noisy realization we refine again, starting from that optimum, which for the correct hypothesis is the true $(V,J)$. A grid search per realization would be more conservative. For $V=1.5$ and $J=0.9$ the fit of the correct hypothesis recovers $(V,J)$ to better than $5\times10^{-10}$. With real-space noise the sign is correct in all 24 realizations at each of $\nu=0.0067$, $0.017$ and $0.045$, for $s_{++}$ and for $s_\pm$, where the first-order templates fail for $s_\pm$ in all of them. For $V=0.5$ both kinds of templates give the correct sign in all realizations. Exact templates require the band structure and the orbital structure of the defect, while the double ratio requires neither.

\subsection{Noise beyond the white-noise model}\label{S-sec:noise}
The white-noise model describes the random error of a spectroscopic map. Current-amplifier, lock-in and shot noise are additive and nearly independent from pixel to pixel and from energy to energy. Shot noise grows with the current, which makes $\sigma_m$ depend on energy, and Eq.~\eqref{S-eq:vX} then holds with the variance of each energy. Three other kinds of error matter in practice.

Multiplicative noise from fluctuations of the tip height, or from normalization at a setpoint, multiplies a whole spectrum. It is correlated across energies, so summing over the window averages it less than white noise, and normalization also mixes the channels (Sec.~\ref{S-sec:channels}). Constant-height maps avoid the normalization.

Slow drift and $1/f$ noise are correlated in space and concentrate at small wave vectors. At the interpocket vectors the relevant quantity is the noise power at $\mathbf q_{ab}$, which is lower than for white noise of the same total variance. Drift also distorts the lattice and blurs the Fourier peaks, which drift correction removes.

Systematic differences between the maps of the two tip polarizations are specific to this method. A relative gain error $g$ of the $-\mathbf P$ maps gives, to first order in $g$,
\begin{equation}
\tilde\rho_s=\rho_s-\frac{g}{2|\mathbf P|}\,\rho_c,\qquad \tilde\rho_{cs}=\rho_{cs}-\frac{g}{2|\mathbf P|}\,\rho_0,
\label{S-eq:gainleak}
\end{equation}
so the large charge channels leak into the spin channels. A misregistration $\boldsymbol\delta$ of the two maps multiplies one of them by $e^{-i\mathbf q\cdot\boldsymbol\delta}$ in Fourier space and leaks charge intensity at second order in $\mathbf q\cdot\boldsymbol\delta$ when the maps are real in $\mathbf q$. Unequal polarizations act like a gain error of the tip-odd part (Sec.~\ref{S-sec:channels}). Table~\ref{S-tab:leaks} lists $\ln\Gamma$ of the two-pocket model (hole-electron geometry, $V=0.5$, $|\mathbf P|=0.5$, core, $128\times128$ sites) with these errors applied to the computed maps of the $-\mathbf P$ tip. For $J=0.6V$ a 5\% gain error or a misregistration by $0.05a$ changes $\ln\Gamma$ by at most 0.18. For $J=0.2V$ the spin channels are three times smaller in amplitude, and the change reaches 0.96. No sign changes in either case. The null test at a nonmagnetic defect, step (i) of the protocol in the main text, measures the leak directly, since there the spin channels must vanish.

\begin{table}[t]
\caption{\textbf{Differences between the maps of the two tip polarizations shift $\ln\Gamma$ without reversing it.} Window-integrated $\ln\Gamma$ of the two-pocket model with a relative gain error or a misregistration along $\hat{\mathbf x}$ of the maps measured with $-\mathbf P$ ($V=0.5$, $|\mathbf P|=0.5$, exact $T$ matrix, $128\times128$ sites).}
\label{S-tab:leaks}
\begin{tabular}{lrrrr}
\hline\hline
 & \multicolumn{2}{c}{$J=0.6V$} & \multicolumn{2}{c}{$J=0.2V$}\\
Error of the $-\mathbf P$ maps & $s_{++}$ & $s_\pm$ & $s_{++}$ & $s_\pm$\\
\hline
none & $+2.07$ & $-2.35$ & $+2.01$ & $-2.54$\\
gain, 1\% & $+2.10$ & $-2.33$ & $+2.10$ & $-2.40$\\
gain, 2\% & $+2.14$ & $-2.30$ & $+2.19$ & $-2.26$\\
gain, 5\% & $+2.25$ & $-2.21$ & $+2.49$ & $-1.82$\\
shift, $0.01a$ & $+2.06$ & $-2.35$ & $+2.00$ & $-2.47$\\
shift, $0.02a$ & $+2.05$ & $-2.33$ & $+1.95$ & $-2.29$\\
shift, $0.05a$ & $+1.99$ & $-2.21$ & $+1.70$ & $-1.59$\\
\hline\hline
\end{tabular}

\end{table}

\section{The relative phase of a multiband superconductor}\label{S-sec:phase}
Let the two regions carry the gaps $\Delta_i$ and $\Delta_j=|\Delta_j/\Delta_i|\,\Delta_ie^{i\phi}$, without host hybridization. The first-order numerators of Sec.~\ref{S-sec:born} contain the gaps through $\mathrm{Re}\,\Delta_i^*\Delta_j=|\Delta_i\Delta_j|\cos\phi$ and $\mathrm{Im}\,\Delta_i^*\Delta_j=|\Delta_i\Delta_j|\sin\phi$, and the imaginary parts cancel between the processes $i\to j$ and $j\to i$. Intraregion terms do not depend on $\phi$, because a gauge rotation of one region leaves them unchanged. Every first-order map is therefore $\delta\rho_X=M_X^{(0)}+\cos\phi\,M_X^{(1)}$ with $M_0^{(1)}=M_{cs}^{(1)}=0$. The intensities $W_0$ and $W_{cs}$ do not depend on $\phi$, and
\begin{equation}
W_X(\phi)=A_X+B_X\cos\phi+C_X\cos^2\phi\qquad(X=c,s).
\label{S-eq:Wquad}
\end{equation}
The coefficients carry $V^2$ for $X=c$ and $(J\hat{\mathbf P}\cdot\mathbf S)^2$ for $X=s$. Their ratios depend on the band structure, the gap magnitudes and the window, and through the intraregion background also on the orbital structure of the defect and the filter. Host hybridization adds small $\phi$-dependent terms to the energy-even channels, as it does for the sign (Sec.~\ref{S-sec:born}). Under the conditions of the exact inversion (Sec.~\ref{S-sec:gamma}), extended to complex singlet gaps, $W_c\propto\Sigma(-\cos\phi)$ and $W_s\propto\Sigma(\cos\phi)$ with $\Sigma(c)=a+2bc+dc^2$. Here $a=\sum|L_A|^2$, $b=\sum\mathrm{Re}\,L_A^*L_B$ and $d=\sum|L_B|^2$ are built from the maps $L_A$ and $L_B$ with the numerators $z^2+\xi\xi'$ and $|\Delta_i\Delta_j|$. Then
\begin{equation}
\Gamma(\phi)=\frac{a+2b\cos\phi+d\cos^2\phi}{a-2b\cos\phi+d\cos^2\phi},\qquad \Gamma(\pi-\phi)=\frac1{\Gamma(\phi)},
\label{S-eq:gammaphi}
\end{equation}
which contains the exact inversion at $\phi=0$ and gives $\Gamma(\pi/2)=1$. Its derivative is $d\ln\Gamma/d\cos\phi=4b(a-d\cos^2\phi)/[\Sigma(\cos\phi)\Sigma(-\cos\phi)]$, so for $b\neq0$ the double ratio is monotonic in $\cos\phi$ on $[-1,1]$ if and only if $a\ge d$. At the gap edge, on shell and for equal magnitudes, the numerators become $|\Delta|^2(1\pm\cos\phi)$ and the ratio approaches $[(1+\cos\phi)/(1-\cos\phi)]^2$, which the broadening and the window keep finite. The intraregion background of Sec.~\ref{S-sec:gamma} adds $\phi$-independent terms to $M^{(0)}_c$ and $M^{(0)}_s$. Equation~\eqref{S-eq:Wquad} still holds, but $\Gamma(\pi/2)\neq1$. Over 400 random models the first-order identities hold to $2.4\times10^{-15}$, and all 800 first-order curves satisfy $a\ge d$ and are therefore monotonic.

The sign of $\sin\phi$ is hidden at zero field. Without spin-orbit coupling and with singlet pairing, spin rotations commute with the host. Let the tip polarization and all moments lie in a plane with normal $\mathbf n$, which is always the case for a single adatom, and let $R_{\mathbf n}$ be the spin rotation by $\pi$ about $\mathbf n$. It reverses $\mathbf P$ and every $\mathbf S$, and so does time reversal, which in addition maps $\Delta_j\to\Delta_j^*$, that is, $\phi\to-\phi$. At zero field and for a real filter, the antiunitary $R_{\mathbf n}\Theta$ therefore maps the measurement with $(\phi,\mathbf P,\mathbf S)$ onto the one with $(-\phi,\mathbf P,\mathbf S)$, and Eq.~\eqref{S-eq:covariance} gives
\begin{equation}
\rho_X(\mathbf R,E;\phi)=\rho_X(\mathbf R,E;-\phi)
\label{S-eq:phieven}
\end{equation}
for all four channels, at every position and energy, to all orders in the defects and with the exchange field of the tip. The double ratio is a function of $\cos\phi$, and no tunneling measurement at zero field determines $\sgn\sin\phi$. For nonmagnetic defects this follows already from Sec.~\ref{S-sec:trsb} and the spin-rotation argument of Sec.~\ref{S-sec:trs}.

With spin-orbit coupling only $\Theta$ remains, and Eq.~\eqref{S-eq:covariance} gives $\rho_{\mathbf P}(\phi,\mathbf S)=\rho_{-\mathbf P}(-\phi,-\mathbf S)$, so that $\Gamma(\phi;\mathbf S,\mathbf P)=\Gamma(-\phi;-\mathbf S,-\mathbf P)$. Suppose in addition that a lattice mirror or twofold rotation $M$ fixes the adatom site, reverses both $\mathbf S$ and $\mathbf P$, and is a symmetry of the gaps, of the orbital matrices of the defect and of the filter. Any vertical mirror does this for $\mathbf S\parallel\mathbf P\parallel\hat{\mathbf z}$ in the model. Then $M\Theta$ maps $\phi\to-\phi$ at fixed $\mathbf S$ and $\mathbf P$ and carries each map into its image under $M$, $\rho_X(\mathbf R;-\phi)=\rho_X(M\mathbf R;\phi)$. Intensities over symmetric regions, and hence $\Gamma$, stay even in $\phi$, and $\sgn\sin\phi$ resides only in the part of the maps that is odd under $M$, which vanishes without spin-orbit coupling. Its sign depends on the band structure and must be read with templates. The same argument makes the tip-odd map of the detector of Sec.~\ref{S-sec:trsb} exactly odd under $M$. For generic directions of $\mathbf S$ and $\mathbf P$ no such $M$ exists, and $\ln\Gamma$ acquires a part odd in $\phi$. In an orbital field, $\Theta$ maps $(\phi,B)$ to $(-\phi,-B)$. For one domain measured at $\pm B$, below the field that switches it, the field-odd part of the data therefore equals the part odd in $\phi$ at fixed field, from which $\sgn\sin\phi$ follows, relative to the field, with templates.

\begin{figure}[t]
\includegraphics[width=\textwidth]{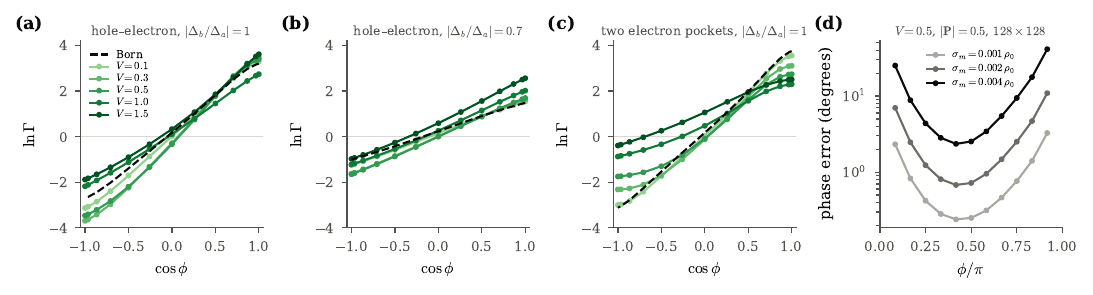}
\caption{\textbf{$\ln\Gamma$ is a calibration curve for $\cos\phi$ that depends on the scattering strength.} (a) to (c)~Window-integrated $\ln\Gamma$ versus $\cos\phi$ in the Born approximation (dashed) and with the $T$ matrix for $V=0.1$, $0.3$, $0.5$, $1.0$ and $1.5$ (light to dark), for the hole-electron geometry with $|\Delta_b/\Delta_a|=1$ and $0.7$ and for two electron pockets ($128\times128$ sites, $\eta=0.1\Delta$, $J=0.6V$). (d)~Standard deviation of $\phi$ from the delta method for $\ln\tilde\Gamma$ versus $\phi$ for three noise levels ($V=0.5$, $|\mathbf P|=0.5$, nine energies).}
\label{S-fig:phase}
\end{figure}

Figure~\ref{S-fig:phase} shows the window-integrated $\ln\Gamma$ versus $\cos\phi$ for the two-pocket model ($128\times128$ sites, window $[\Delta,1.8\Delta]$, $\phi$ in steps of $\pi/12$). In the Born approximation $\ln\Gamma$ falls from $+3.20$ at $\phi=0$ through $+0.17$ at $\phi=\pi/2$ to $-2.70$ at $\phi=\pi$ in the hole-electron geometry. With $|\Delta_b/\Delta_a|=0.7$ the values are $+1.48$, $+0.23$ and $-1.00$, and with two electron pockets $+3.74$, $+0.17$ and $-3.12$. At all 13 phases the curves are monotonic in $\cos\phi$ in all three cases, in the Born approximation and with the $T$ matrix for $V=0.1$ to $1.5$ ($b_{\max}$ up to $4.8$). The $T$-matrix curves depend on the defect strength. In the hole-electron geometry $\ln\Gamma(\pi/2)$ ranges from $-0.34$ to $+0.33$ and $\ln\Gamma(\pi)$ from $-3.69$ to $-1.89$. Reading these curves with the Born curve would misplace $\cos\phi$ at $\phi=\pi/2$ by $0.05$ for $V=0.1$ and $0.16$ for $V=0.5$, and at other phases by up to $0.14$ and $0.29$. With two electron pockets and $V=1.5$ the curve is shifted upward, to $+1.05$ at $\phi=\pi/2$ and $-0.40$ at $\phi=\pi$. With spin-orbit coupling ($\alpha=0.3$, $64\times64$ sites, $\phi=\pm\pi/3$, $V=1.5$, $E=1.2\Delta$) the maps at $\pm\phi$ are mirror images to $9\times10^{-15}$ for $\mathbf S\parallel\mathbf P\parallel\hat{\mathbf z}$, and they differ from each other by up to $1.3\%$ of the maximum of $\rho_c$. For $\mathbf S=(0.6,0,0.8)$ and $\mathbf P=(0,0.6,0.8)$ ($V=0.5$), $\ln\Gamma$ changes by $9\times10^{-4}$ between $\phi=\pm\pi/3$ on $128\times128$ sites and by $0.03$ on $32\times32$ sites.

With the noise model of Sec.~\ref{S-sec:stats} ($V=0.5$, $|\mathbf P|=0.5$, nine energies, $128\times128$ field of view), the delta method for $\ln\tilde\Gamma$ is accurate when every $\tilde W_X$ exceeds its standard deviation many times, which holds at low noise. At $\phi=\pi/2$ the slope is $d\ln\Gamma/d\cos\phi=4.04$, and $\sigma_m=0.001$, $0.002$ and $0.004\,\rho_0$ give $\mathrm{sd}\ln\tilde\Gamma=0.017$, $0.050$ and $0.176$, that is, statistical errors of $\pm0.004$, $\pm0.012$ and $\pm0.044$ in $\cos\phi$. Monte Carlo simulations with real-space noise give $0.050$ at $\sigma_m=0.002\,\rho_0$. Toward $\phi=0$ and $\pi$ the phase error grows faster than $1/|\sin\phi|$, to $7^\circ$ at $\phi=15^\circ$ and $11^\circ$ at $\phi=165^\circ$ for $\sigma_m=0.002\,\rho_0$ [Fig.~\ref{S-fig:phase}(d)]. Errors of $\pm0.04$ to $\pm0.01$ in $\cos\phi$ thus need a noise level three to six times lower than the sign, and the calibration errors below add to them. Near an $s_\pm$ state, $\cos\phi=-1+\epsilon^2/2$, so a time-reversal-breaking phase shifts $\ln\Gamma$ only at second order. At $\sigma_m=0.002\,\rho_0$ the shift reaches $2.33$ standard deviations at $\epsilon\approx0.5$ ($29^\circ$), provided $\ln\Gamma(\pi)$ is known to better than about $0.1$, which requires exact templates. The double ratio therefore detects broken time reversal without spin-orbit coupling, but only for large $\epsilon$, whereas the detector of Sec.~\ref{S-sec:trsb} is linear in $\epsilon$ and needs spin-orbit coupling.

Over 400 random models with the exact $T$ matrix ($V=0.1$ to $1.5$), 96\% of the curves with $b_{\max}\le1$ are monotonic with the correct signs at $\phi=0$ and $\pi$, but only 90.4\% of the 856 with $b_{\max}\le2.5$. Of these, 4.2\% are not monotonic and 6.1\% have a wrong sign at an end. For two electron pockets with $1\le b_{\max}<2.5$ the fraction is 78\%. Reading exact data with the Born curve misplaces $\cos\phi$ by up to 0.09, 0.21, 0.37, 0.50 and 0.59 at $V=0.1$, 0.3, 0.6, 1 and 1.5 (medians over the models of the largest error over the phases), where the median $b_{\max}$ is 0.30, 0.90, 1.8, 3.0 and 4.5. Readings outside the range of the Born curve, which occur in 36 to 52\% of the curves, count as $\cos\phi=\pm1$. With the curve of the neighboring defect strength the same median is 0.14 to 0.29. The statistical error of the delta method agrees with Monte Carlo simulations within 8\% wherever every intensity exceeds ten standard deviations. Quantitative readings of $\cos\phi$ therefore need exact templates with fitted couplings, and the Born curve gives only a rough reading even for the weakest scatterers.

\begin{figure}[t]
\includegraphics[width=\textwidth]{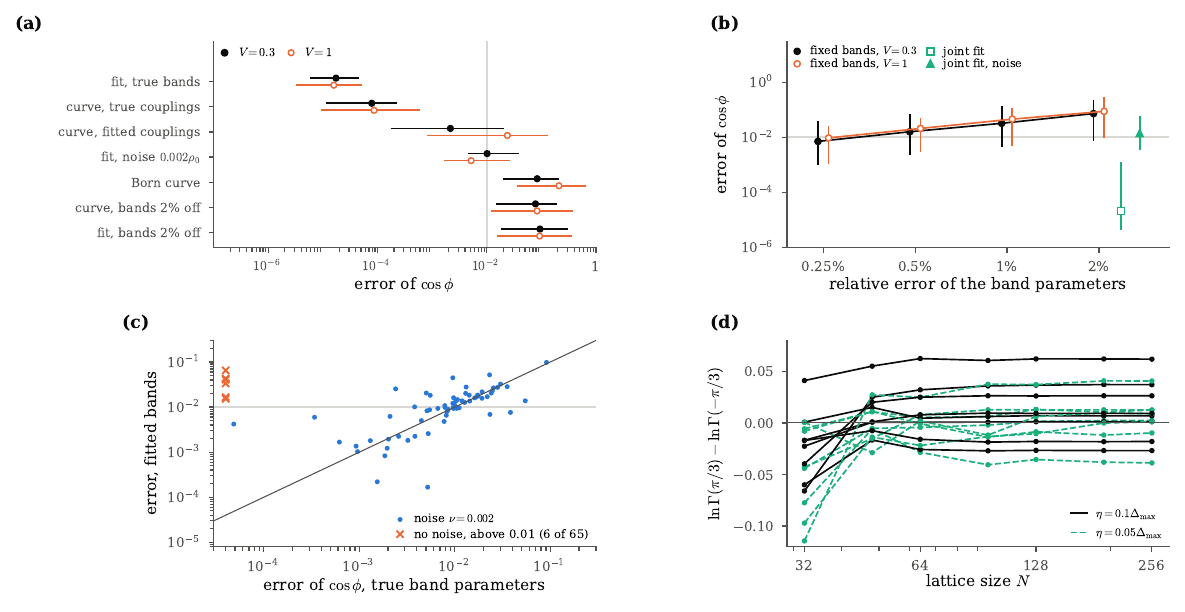}
\caption{\textbf{Reading $\cos\phi$ needs exact templates and accurate band parameters.} (a)~Error of $\cos\phi$, median and 10th to 90th percentiles, for $V=0.3$ (filled) and $V=1$ (open). The readings are the fit of the maps with exact templates of the true band structure, readings of $\ln\Gamma$ with the exact curve of the true couplings and with couplings fitted to $\rho_0$ and $\rho_{cs}$, rms error of the fit with noise, the Born curve, and the curve and the fit with band parameters off by 2\%. (b)~Error of $\cos\phi$ of the fit with fixed band parameters versus their relative error, median and 10th to 90th percentiles, and after a joint fit of band parameters, phase and couplings from a start with errors of 2\%, without noise (square) and with noise $\nu=0.002$ (triangle). The gray line marks 0.01. (c)~Error of $\cos\phi$ of the joint fit with four starts against that of the fit with the true band parameters, for the same noisy data ($\nu=0.002$, $|\mathbf P|=0.5$). Crosses at the left edge, the noiseless calculations above 0.01. (d)~Part of $\ln\Gamma$ odd in $\phi$ with spin-orbit coupling versus the lattice size, for eight random models at $\eta=0.1\Delta_{\max}$ (black) and $0.05\Delta_{\max}$ (green).}
\label{S-fig:phaserandom}
\end{figure}

To test fits with exact templates, we drew 40 further models with similar gaps, with true phases within $\pm\pi/24$ of $\pi/6$, $\pi/3$, $\pi/2$, $2\pi/3$ and $5\pi/6$, at $V=0.3$ and 1 ($96\times96$ sites). The fit compares the four exact channel maps at the interregion vectors with exact templates of the true band structure, defect orbitals and tip filter, and varies $\phi$, $V$ and $J$. For the 210 calculations with $b_{\max}\le2.5$ the fit recovers $\cos\phi$ within 0.01 in 209 (median error $2\times10^{-5}$, largest 0.024). Real-space white noise with $\sigma_m=0.002\,\rho_0$ and $|\mathbf P|=0.5$ gives an rms error of 0.008 (median over all 400 calculations, 90th percentile 0.030). Reading $\ln\Gamma$ with the exact curve of the true couplings gives errors of about $10^{-4}$, and with couplings fitted to the $\phi$-blind channels $\rho_0$ and $\rho_{cs}$ alone 0.002 at $V=0.3$ and 0.024 at $V=1$ (medians), while the Born curve gives 0.084 and 0.21 [Fig.~\ref{S-fig:phaserandom}(a)].

The fit is sensitive to the band structure. With hoppings, chemical potentials and gap ratio given independent relative errors of 2\%, the median error rises to 0.094 at $V=0.3$ and 0.093 at $V=1$, and to 0.078 and 0.083 for the curve with fitted couplings. For 20 further models with the seven band parameters given relative errors $\epsilon_{\rm rel}\mathbf z$, with one random unit vector $\mathbf z$ per model and $\epsilon_{\rm rel}=0.25\%$, $0.5\%$, $1\%$ and $2\%$, the error of $\cos\phi$ grows linearly with $\epsilon_{\rm rel}$ [Fig.~\ref{S-fig:phaserandom}(b)]. Its median over 720 calculations is 0.0071, 0.016, 0.032 and 0.073 at $V=0.3$ and 0.0095, 0.021, 0.046 and 0.087 at $V=1$, about four times $\epsilon_{\rm rel}$. Even at $\epsilon_{\rm rel}=0.25\%$ only 59\% ($V=0.3$) and 47\% ($V=1$) of the calculations with $b_{\max}\le2.5$ stay within 0.01. A reading of $\cos\phi$ to 0.01 with fixed band parameters therefore requires them to about 0.25\%.

A joint fit of the band parameters together with $\phi$, $V$ and $J$ minimizes the squared deviations of the four whitened maps and starts from band parameters with errors of 2\%. It recovers $\cos\phi$ within 0.01 in 81 of 90 noiseless calculations with $b_{\max}\le2.5$ (median error $2\times10^{-5}$, against 0.073 at the start). In these 81 the band parameters are recovered to $4\times10^{-8}$. The nine failures belong to two models, in which the fit ends in a secondary minimum. With noise at $\nu=0.002$ and $|\mathbf P|=0.5$, the median error falls from 0.075 at the start to 0.014, although the band parameters are not recovered. With four starts and tighter bounds on the corrections ($\pm6\%$), on 20 new models at $V=0.3$, the fit recovers $\cos\phi$ within 0.01 in 59 of 65 noiseless calculations, and the six failures again come from two models with secondary minima. With noise its median error is 0.0104, against 0.0097 for the fit with the true band parameters to the same data [Fig.~\ref{S-fig:phaserandom}(c)]. With noise the joint fit thus reads $\cos\phi$ nearly as well as the true band structure.

The part of $\ln\Gamma$ that is odd in $\phi$, $\ln\Gamma(\pi/3)-\ln\Gamma(-\pi/3)$, converges in the lattice size for eight random models with spin-orbit coupling ($\alpha=0.3$) and generic directions of $\mathbf S$ and $\mathbf P$ ($V=0.5$) [Fig.~\ref{S-fig:phaserandom}(d)]. At $\eta=0.1\Delta_{\max}$ it changes by at most 0.19\% between $N=384$ and 512, with magnitudes from $1.2\times10^{-3}$ to $6.2\times10^{-2}$ and either sign. At $\eta=0.05\Delta_{\max}$ seven of the eight models change by less than 2\% between $N=384$ and 512, and the magnitudes lie between $5.5\times10^{-4}$ and $4.1\times10^{-2}$. Over 400 random models on $64\times64$ sites, where it is not converged, the magnitude has a median of 0.012, a 90th percentile of 0.13 and a maximum of 1.1. The odd part is therefore finite and model dependent, and $\sgn\sin\phi$ is encoded in the data at this level, to be read with templates.

In Ba$_{1-x}$K$_x$Fe$_2$As$_2$, where time reversal is broken for $0.7<x<0.85$~\cite{Grinenko2020}, the double ratio supplies $\cos\phi$ between pockets connected by $Q$, provided they are separated in momentum, while $\sgn\sin\phi$ requires the spin-orbit coupling of the bands and templates. The dependence of interband QPI on $\cos\phi$ at nonmagnetic scatterers was discussed for $s+is$ pairing with incipient bands~\cite{Boeker2017}, and the magnetization pattern that a defect induces distinguishes $s+is$ from $s+id$ pairing~\cite{LinMaitiChubukov2016}. The coupling-free form of the first-order curve, Eq.~\eqref{S-eq:gammaphi}, the evenness in $\phi$, Eq.~\eqref{S-eq:phieven}, the mirror structure with spin-orbit coupling, and the statistics are new here.

\section{Rashba superconductors and the $\mathbb Z_2$ invariant}\label{S-sec:helicity}
For $h_e=\xi_{\mathbf k}+\alpha\mathbf g_{\mathbf k}\cdot\bsig$ with in-plane $\hat{\mathbf g}_{\mathbf k}$, the helicity projectors are $P_\lambda(\mathbf k)=\frac12(\sigma_0+\lambda\hat{\mathbf g}_{\mathbf k}\cdot\bsig)$ with energies $\varepsilon_\lambda=\xi+\lambda\alpha|\mathbf g|$. The pairing $D=\Delta_s+\Delta_p\hat{\mathbf g}\cdot\bsig$ commutes with $P_\lambda$, so the Hamiltonian is block diagonal in helicity,
\begin{equation}
H(\mathbf k)=\sum_{\lambda=\pm}\bigl(\varepsilon_\lambda\tau_z+\delta_\lambda\tau_x\bigr)\otimes P_\lambda(\mathbf k),\qquad \delta_\lambda=\Delta_s+\lambda\Delta_p ,
\label{S-eq:Hhel}
\end{equation}
and $G(\mathbf k)=\sum_\lambda G_\lambda(\mathbf k)\otimes P_\lambda(\mathbf k)$ with $G_\lambda=(z+\varepsilon_\lambda\tau_z+\delta_\lambda\tau_x)/(z^2-\varepsilon_\lambda^2-\delta_\lambda^2)$. Both helicity surfaces enclose one time-reversal-invariant momentum, so $N=\sgn(\delta_+\delta_-)$~\cite{QHZ2010,SatoFujimoto2009}. The two parameter sets of \Mfig{topo} have the same $|\delta_\pm|$ and differ only in the sign of $\delta_-$.

Clean spectra cannot tell the two values of $N$ apart. The local Green function $g_0$ is the Brillouin-zone average of $\sum_\lambda G_\lambda\otimes P_\lambda$. The spin part of $P_\lambda$ is odd in $\mathbf k$ and averages to zero, so $g_0$ is spin independent. The charge and density traces then contain $z$ and $\varepsilon_\lambda$ but not the sign of $\delta_\lambda$, and all four clean channels are identical for $N=\pm1$. On the lattice $\hat{\mathbf g}$ is undefined at the four time-reversal-invariant momenta, which gives a relative difference of $3.5\times10^{-6}$ on $64\times64$ sites.

\begin{figure}[t]
\includegraphics[width=\textwidth]{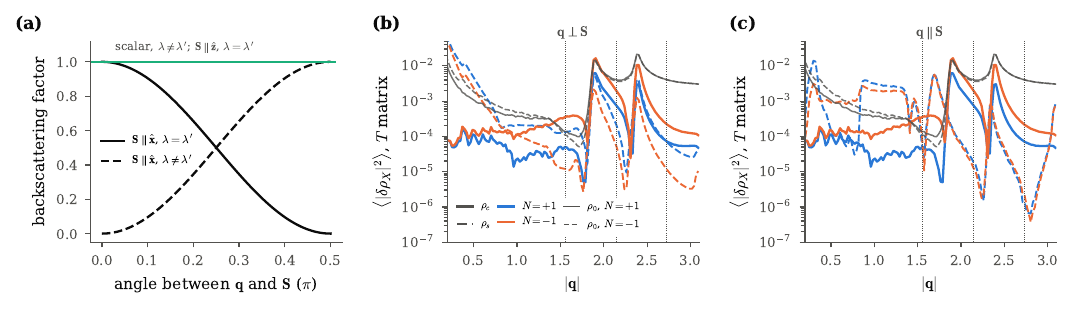}
\caption{\textbf{Spin selection rules make the energy-odd channels sensitive to the $\mathbb Z_2$ invariant.} (a)~Spin factors of backscattering, Eq.~\eqref{S-eq:spinfactors}, versus the angle between $\mathbf q$ and an in-plane moment $\mathbf S\parallel\hat{\mathbf x}$. The scalar factor between helicities and the perpendicular magnetic factor within a helicity band are equal to one. (b), (c)~Radial profiles of $\rho_c$ (solid) and $\rho_s$ (dashed) for $N=+1$ (blue) and $N=-1$ (orange) with the exact $T$ matrix ($V=0.3$, $J=0.18$, $E=0.37$, $256\times256$ sites, $\eta=0.012$), for $\mathbf q\perp\mathbf S$ and $\mathbf q\parallel\mathbf S$. Gray, $\rho_0$ for $N=+1$ (solid) and $N=-1$ (dashed), which coincide in the Born approximation but not with the $T$ matrix. Dotted lines mark $2k_+$, $q_b$ and $2k_-$.}
\label{S-fig:rashba}
\end{figure}

The spin texture of the helicity bands imposes selection rules on scattering. In the Born approximation the tip-even channels carry the spin factor of the scalar vertex, and the tip-odd channels that of the magnetic vertex,
\begin{equation}
M^{\rm sc}_{\lambda\lambda'}=\Tr[P_\lambda(\mathbf k)P_{\lambda'}(\mathbf k')]=\tfrac12\bigl(1+\lambda\lambda'\hat{\mathbf g}\cdot\hat{\mathbf g}'\bigr),\qquad
M^{\mathbf n}_{\lambda\lambda'}=\Tr[\mathbf n\cdot\bsig\,P_\lambda\,\mathbf n\cdot\bsig\,P_{\lambda'}]=\tfrac12\bigl(1+\lambda\lambda'[2(\mathbf n\cdot\hat{\mathbf g})(\mathbf n\cdot\hat{\mathbf g}')-\hat{\mathbf g}\cdot\hat{\mathbf g}']\bigr),
\label{S-eq:spinfactors}
\end{equation}
for $\hat{\mathbf P}\parallel\mathbf S\parallel\mathbf n$, where we used $(\mathbf n\cdot\bsig)(\hat{\mathbf g}\cdot\bsig)(\mathbf n\cdot\bsig)=2(\mathbf n\cdot\hat{\mathbf g})\,\mathbf n\cdot\bsig-\hat{\mathbf g}\cdot\bsig$. For backscattering, $\hat{\mathbf g}'=-\hat{\mathbf g}$, the scalar factor is $\frac12(1-\lambda\lambda')$, so nonmagnetic backscattering occurs only between helicities. For $\mathbf n=\hat{\mathbf z}\perp\hat{\mathbf g}$ the magnetic factor is $\frac12(1+\lambda\lambda')$, so backscattering by a perpendicular moment occurs only within a helicity band. It enters the tip-odd channels, in line with the finding that such backscattering appears in the magnetization pattern around a magnetic molecule on a spin-orbit-split surface~\cite{Strozecka2011}. For an in-plane moment along $\hat{\mathbf x}$, $\hat{\mathbf g}$ is $\hat{\mathbf k}$ rotated by $-\pi/2$, and the factor becomes $\frac12(1+\lambda\lambda'\cos2\theta)$, with $\theta$ the angle between $\mathbf q=2\mathbf k$ and $\mathbf S$ [Fig.~\ref{S-fig:rashba}(a)]. For $\mathbf q\perp\mathbf S$ in-plane magnetic backscattering is interhelicity, and for $\mathbf q\parallel\mathbf S$ it is intrahelicity. With the exact $T$ matrix the energy-odd channels of $N=\pm1$ still differ by factors of a few, while beyond the Born approximation the energy-even channels differ as well [Fig.~\ref{S-fig:rashba}(b), (c)]. The cross terms between the scalar vertex and the tip-odd channels, and between the magnetic vertex and the tip-even channels, cancel between the time-reversed processes $\mathbf k\to\mathbf k'$ and $-\mathbf k'\to-\mathbf k$, as required by Eq.~\eqref{S-eq:Sparity}.

In this model the double ratio has an offset, for two reasons. Interhelicity scattering, which alone carries the sign of $\delta_+\delta_-$, spans $k_--k_+<q<k_++k_-$. Intrahelicity scattering spans $0<q<2k_\lambda$ and thus overlaps with it at every interhelicity vector, including $q_b=k_++k_-<2k_-$. In addition, the scalar and magnetic factors~\eqref{S-eq:spinfactors} differ. Conditions (b) and (c) of Sec.~\ref{S-sec:gamma} fail, and $\ln\Gamma$ over all vectors with $0.1<|\mathbf q|<3$ is $1.47$, $1.45$, $1.33$ and $1.24$ for $N=+1$ and $0.26$, $0.17$, $-0.12$ and $-0.35$ for $N=-1$ at $V=0.1$, $0.3$, $1$ and $2$. The two cases remain separated by more than one unit of $\ln\Gamma$, but the threshold between them depends on the model.

We therefore assign $N$ with a likelihood-ratio test. The two hypotheses $N=\pm1$ predict the channel data $\bm\mu_N(\theta)=V\mathbf a_N+J\mathbf b_N$ in the Born approximation, with the unit-coupling templates $\mathbf a_N$ and $\mathbf b_N$ computed from the band structure and the unknown couplings $\theta=(V,J)$. For Gaussian noise of variance $\sigma^2$ per real component, the generalized likelihood ratio is
\begin{equation}
L=\frac{R_{-1}-R_{+1}}{2\sigma^2},\qquad R_N=\min_{\theta\in\mathbb R^2}\|\mathbf d-\bm\mu_N(\theta)\|^2,
\label{S-eq:glrt}
\end{equation}
where the minimum is a linear least-squares projection over all four channels, and the assignment is $N=\sgn L$. The energy-even channels are identical under both hypotheses (Sec.~\ref{S-sec:born}), so they fix $\theta$ without favoring either, and the energy-odd channels decide. We test the rule on data from the exact $T$ matrix at five energies from $0.36$ to $0.44$, on $128\times128$ sites with $\eta=0.02$. The noise is white in real space, so that $\mathbf q$ and $-\mathbf q$ carry complex-conjugate noise, and its variance is $\kappa$ times the mean charge-channel intensity per pixel. With all vectors $0.1<|\mathbf q|<3$ the assignment is correct in all 200 realizations up to $\kappa\approx100$ and in at least $98\%$ up to $\kappa\approx300$, for $V=0.3$ and $V=1$ [\Mfig{topo}(c)]. In a second set with 40 realizations per point it is correct in all realizations up to $\kappa=10$ for $V=0.1$, $0.3$, $1$ and $2$. The largest Born parameters in the window are $0.36$, $1.18$ and $2.37$ ($N=-1$) and $0.43$, $1.42$ and $2.85$ ($N=+1$) for $V=0.3$, $1$ and $2$. A ring $|q-q_b|<0.15$ is much less informative, because it discards the interhelicity scattering at other angles. For 600 random Rashba superconductors the test with exact templates assigns $N$ correctly in every realization up to $\kappa=10$, in 99.9\% at $\kappa=100$ and in 95.3\% at $\kappa=1000$, and with Born templates in 99.5\% at $\kappa=100$.

The method requires that the helicity splitting of the Fermi surface, $k_--k_+$, is resolved in $\mathbf q$, so that the field of view must exceed $2\pi/(k_--k_+)$, and that the energy window is small compared with the helicity gaps. For Rashba splittings of $0.01$ to $0.1$~\AA$^{-1}$ this means fields of view of 60 to 600~\AA.

\section{Chiral superconductors and vortex cores}\label{S-sec:chiral}
For a spinless superconductor time reversal is complex conjugation in the site basis. It maps the Hamiltonian with chirality $\chi$, vortex winding $n_v$ and Peierls phases $a_{ij}$ to the one with $(-\chi,-n_v,-a_{ij})$, up to a global gauge phase, and it leaves the electron local density of states $\rho(\mathbf r,E)=\sum_n|u_n(\mathbf r)|^2\delta(E-E_n)$ invariant. Hence $\rho(E;\chi,n_v,B)=\rho(E;-\chi,-n_v,-B)$ exactly, which holds numerically to machine precision. A field $B\hat{\mathbf z}$ creates vortices whose pair phase $\vartheta$ winds by $2\pi n_v$. Far from the core the supercurrent vanishes, and the fluxoid condition $\hbar\oint\nabla\vartheta\cdot d\bm\ell=q\Phi$ with pair charge $q=-2e$ gives $n_v=-\sgn B$ for a vortex that carries one flux quantum $h/2e$. At zero field, time-reversal-even data such as the local density of states are therefore the same for $\chi$ and $-\chi$, and they determine $\chi$ only at finite field. Probes odd under time reversal, such as the polar Kerr effect or a spin-polarized tip in a spinful chiral superconductor with spin-orbit coupling, are not restricted in this way.

The chirality fixes the angular momentum of the zero mode in the vortex core. In the continuum the pairing operator of a vortex is $\{\Delta(r)e^{in_v\theta},(\partial_x+i\chi\partial_y)\}/2k_F$, and $\partial_x+i\chi\partial_y=e^{i\chi\theta}(\partial_r+i\chi r^{-1}\partial_\theta)$ raises the angular momentum by $\chi$. A solution with $u\propto e^{i\ell\theta}$ therefore has $v\propto e^{i(\ell-n_v-\chi)\theta}$. The zero mode is self-conjugate, $v=u^*$, which requires $\ell-n_v-\chi=-\ell$, so
\begin{equation}
\ell=\tfrac12(n_v+\chi).
\label{S-eq:ell}
\end{equation}
For a vortex antiparallel to the chirality, $\chi n_v=-1$, $\ell=0$ and $u(0)\neq0$, which gives a zero-bias peak at the center. For a parallel vortex $\ell=\chi=\pm1$, and $u\propto J_1(k_Fr)$ vanishes at the center, so the zero-bias spectral weight forms a ring~\cite{Volovik1999,KallinBerlinsky2016}. On a square lattice with the vortex at a plaquette center, a rotation by $\pi/2$ combined with a gauge transformation is a symmetry, angular momentum is defined modulo four, and the same argument gives $2\ell\equiv n_v+\chi$ modulo four. The rule then holds modulo two, with $\ell$ even for the antiparallel and odd for the parallel vortex.

\begin{figure}[t]
\includegraphics[width=0.75\textwidth]{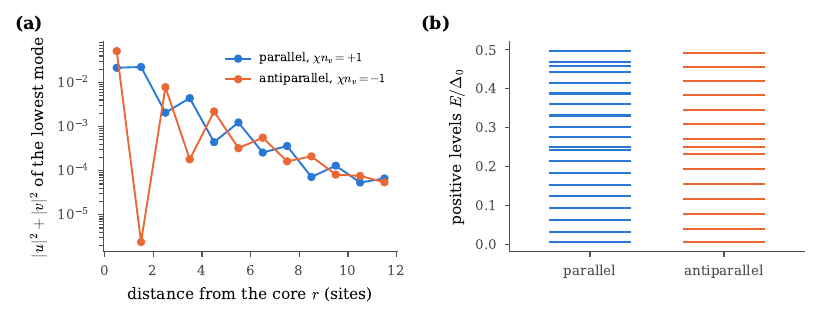}
\caption{\textbf{Vortices parallel and antiparallel to the chirality have different core modes.} Lattice model with $L=40$, $\Delta_0=0.4$, $\mu=-2$, $\xi_v=2$. (a)~Weight $|u|^2+|v|^2$ of the lowest positive mode, averaged over shells of unit width around the core, for vortices parallel ($\chi n_v=+1$) and antiparallel ($\chi n_v=-1$) to the chirality. (b)~Positive levels below $0.5\Delta_0$.}
\label{S-fig:chiral}
\end{figure}

Figure~\ref{S-fig:chiral} shows the lowest mode and the positive levels of the lattice model on $40\times40$ sites for both orientations, with Chern number $-\chi$ of the uniform state~\cite{FukuiHatsugaiSuzuki2005}. The lowest mode, a hybrid of the core and edge zero modes split to $E=0.0026$ and $0.0023$ by the finite size, is concentrated on the four sites next to the core for the antiparallel vortex and has a smaller weight there for the parallel one. The four central sites sit at $r=0.71$, where $J_0^2$ and $J_1^2$ differ less than at $r=0$, and the zero-bias local density of states there is larger by a factor of only $2.3$ for the antiparallel vortex. Since $J_0(x)=J_1(x)$ at $x=1.4347$, this four-site readout loses its contrast near $k_Fa=1.4347\sqrt2=2.03$. A vortex centered on a site avoids this. A rotation by $\pi/2$ about that site, combined with a gauge transformation, is then a symmetry, and a state with odd $\ell$, such as the zero mode of the parallel vortex, vanishes on the central site. On a $41\times41$ lattice with the same parameters the zero-bias density of states on the central site is larger by a factor of 45 for the antiparallel vortex, and the parallel vortex has its central weight at $E=0.25\Delta_0$ instead [\Mfig{topo}(d)]. Because $n_v=-\sgn B$, the zero-bias core conductance is larger for $\sgn(\chi B)=+1$. The rule needs the core states to be resolved, which in a real material requires temperatures and broadening small compared with the level spacing $\sim\Delta_0^2/E_F$, and vortices separated by several coherence lengths.

\begin{figure}[t]
\includegraphics[width=\textwidth]{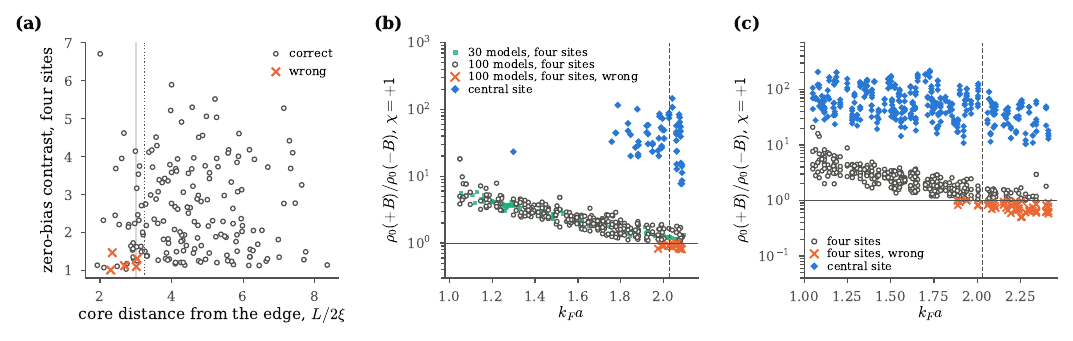}
\caption{\textbf{Read at the center of the core, the vortex rule holds in all random models.} (a)~Zero-bias contrast on the four sites next to a plaquette-centered core, the ratio of the larger to the smaller zero-bias density of states at the two field orientations, versus the distance $L/2$ of the core from the edge in units of $\xi=v_F/\Delta_0$, for 30 models on three lattice sizes. Gray line, $3\xi$. Dotted line, $3.25\xi$. (b)~Ratio of the zero-bias densities of states at $\pm B$ for $\chi=+1$ versus the Fermi wave vector, on the four sites for the 30 models of (a) and for 100 further models with $L/2\ge3.25\xi$ (crosses, wrong), and on the central site of a site-centered core for the 36 failed and 30 correct calculations (diamonds). The dashed line marks $J_0(k_Fa/\sqrt2)=J_1(k_Fa/\sqrt2)$. (c)~The same ratio for 100 new models at four sizes, on the central site of a site-centered core (diamonds) and on the four sites next to a plaquette-centered core (circles, with crosses for wrong readings).}
\label{S-fig:vortexrandom}
\end{figure}

Random chiral models draw $\mu$, $\Delta_0$ and $\xi_v\in[1,3]$ uniformly. We first read the rule on the four sites next to a plaquette-centered core, for 30 models with $\mu\in[-3,-1]$ and $\Delta_0\in[0.25,0.6]$ on $L\times L$ lattices with $L=30$, 40 and 50 and both chiralities. With the coherence length $\xi=v_F/\Delta_0$, the rule is correct in 153 of the 155 calculations with the core at least $3\xi$ from the edge [Fig.~\ref{S-fig:vortexrandom}(a)]. The two failures lie at the margin, with $L/2=3.01\xi$ and $3.03\xi$, and the median contrast is 2.3. For 100 further models with $\Delta_0\in[0.35,0.6]$ at five sizes, with the core $2.75\xi$ to $3.75\xi$ from the edge, the four-site readout is correct in 291 of the 307 calculations with $L/2\ge3.25\xi$. Every failure has the larger zero-bias density of states at $-B$, with a small contrast (median 1.12, against 2.11 for the correct readings), and the failures cluster at large Fermi wave vectors. The rule is correct for all 254 calculations with $k_Fa<1.95$ but for only 37 of the 53 with $k_Fa\ge1.95$ [Fig.~\ref{S-fig:vortexrandom}(b)]. The cause is the readout. The four sites lie at $r=a/\sqrt2$, where the zero modes with $\ell=0$ and $|\ell|=1$ have weights $\propto J_0(k_Fr)^2$ and $J_1(k_Fr)^2$, which are equal at $k_Fa=2.03$. Near this value the contrast is small and its sign is set by lattice and finite-size details. We recomputed the failed calculations with one more site, so that the core is centered on a site, and read the rule on that site. All 36 then give the correct sign, with contrasts of 7.7 to 146, and so do 30 randomly chosen correct ones with $k_Fa=1.83$ to 2.09.

A readout at the center of a site-centered core avoids this problem. For 100 new models with $\mu\in[-3,-0.5]$, $k_Fa$ runs from 1.05 to 2.41, beyond the crossing at 2.03. Each model is computed at four sizes, with the core 3 to 3.75 coherence lengths from the edge. The central site of a site-centered core gives the correct sign in all 400 calculations, with contrasts of 10 to 220 (median 50, and 37 for $k_Fa\ge1.95$) [Fig.~\ref{S-fig:vortexrandom}(c)]. The four sites next to a plaquette-centered core give the correct sign in all 256 calculations with $k_Fa<1.8$, but in only 96 of the 144 with $k_Fa\ge1.8$. All 48 failures have $k_Fa\ge1.88$ and contrasts of 1.00 to 2.0, and their number does not fall with the size, so they come from the readout and not from the finite lattice. The covariance under time reversal holds to $1.4\times10^{-15}$.

\section{Experimental protocol and candidate materials}\label{S-sec:protocol}
The predictions can be tested with established spin-polarized STM. The protocol of the main text has four steps. (i)~Verify that the spin channels vanish at a nonmagnetic defect, using an antiferromagnetic tip with negligible stray field and no applied field (Sec.~\ref{S-sec:trs}). The same null test measures the leak of charge intensity into the spin channels from differences between the maps of the two tip polarizations (Sec.~\ref{S-sec:noise}). (ii)~Acquire constant-height spectroscopic maps around isolated magnetic adatoms (Fe, Mn, or Cr) or native magnetic defects, recording both tip polarizations at biases $\pm E$ over an energy range from the smaller gap to twice the larger gap. The adatom moment must have a mean polarization and must not follow the tip. A small field can hold it, and reversing this field then replaces the reversal of the tip, Eq.~\eqref{S-eq:fieldtip}. The temperature should not exceed about $0.1\Delta_{\max}/k_B$ (Sec.~\ref{S-sec:assumptions}). Nearby nonmagnetic defects should be avoided (Sec.~\ref{S-sec:defects}), and setpoint normalization must be excluded because it mixes the channels (Sec.~\ref{S-sec:channels}). (iii)~Construct the four channels with Eq.~\eqref{S-eq:inversion4} and check that the charge channel shows the interpocket scattering contours (Sec.~\ref{S-sec:orbitals}). Evaluate $\Gamma$ using wave vectors within $0.5/a$ of $\mathbf q_{ab}$ and the window from the smaller gap to $1.8\Delta_{\max}$. For $\bar k<0.6/a$, use all interpocket vectors at energies from $1.4\Delta_{\max}$ to $1.8\Delta_{\max}$ (Sec.~\ref{S-sec:choice}). Evaluate the statistical confidence with \Meq{power} and assign the gap sign only when $|\ln\Gamma|>0.8$, or $0.4$ for small pockets. (iv)~Repeat the measurement with a second adatom species and a narrower energy window. The sign of $\ln\Gamma$ must remain unchanged. This tests the assumption of proportional orbital matrices (Sec.~\ref{S-sec:assumptions}).

Iron-based superconductors are natural first platforms for this method. FeSe and LiFeAs contain both hole and electron pockets, whereas (Li,Fe)OHFeSe hosts only electron pockets. Existing QPI measurements in these systems~\cite{Sprau2017,Chi2014,Du2018}, which report a sign change, provide direct benchmarks. The gap ratios lie in the tested range. The largest gaps are 2.3 and 1.5~meV on the two pockets of FeSe~\cite{Sprau2017}, and a model of LiFeAs uses gaps from 2.5 to 5~meV~\cite{Altenfeld2018}. The hole pockets of LiFeAs around the zone center share their vectors to the electron pockets, so that reading them separately needs different energy windows or templates (Sec.~\ref{S-sec:threepockets}). Ba$_{1-x}$K$_x$Fe$_2$As$_2$, with reported time-reversal-symmetry breaking~\cite{Grinenko2020} and predicted defect signatures~\cite{Boeker2017,LinMaitiChubukov2016}, provides a complementary test of complex pairing phases (Secs.~\ref{S-sec:trsb} and~\ref{S-sec:phase}). Spin-polarized STM measurements of magnetic adatoms on superconductors are already established~\cite{Cornils2017,Heinrich2018,WangD2021}, so the required instruments exist. The noise level of Sec.~\ref{S-sec:stats} is the main experimental demand.

\section{Limitations}\label{S-sec:limits}
(i)~The exact inversion~\eqref{S-eq:inversionS} is a first-order result. Beyond first order the sign of $\ln\Gamma$ is established numerically. In the baseline model it holds up to $b_{\max}\approx8$ in the hole-electron geometry, and for two electron pockets up to $b_{\max}\approx5.7$ with equal gaps and up to $b_{\max}\approx2.5$ with $|\Delta_b/\Delta_a|=0.7$. It fails for $|\Delta_b/\Delta_a|\le0.35$ with two electron pockets at $V=0.5$, and for gap ratios above 3 the restricted rule often gives no assignment. Deep bound states of the adatom signal strong scattering, for which the accuracy falls to about 90\%. (ii)~With all interregion vectors, intraregion and multiple scattering bias $\ln\Gamma$ toward $s_{++}$. The restricted rule removes this bias for pockets of typical size, with 99.0\% correct readings for $b_{\max}\le2.5$ on models not used to choose it. For pockets two or three times smaller the bias returns at the gap edge. The small-pocket rule reads 98\% of the assigned cases, and the choice between the two rules by the mean pocket radius reads 98.3\% overall but 95.5\% for $\bar k<0.3/a$. The small-pocket rule needs lower noise, by a median factor of two to four, and has not been tested with self-consistent gaps. (iii)~Nonmagnetic defects in the field of view add charge but almost no spin intensity, which lowered the accuracy of both rules. The method needs fields of view without nonmagnetic defects, while further magnetic adatoms of the same species do no harm. (iv)~Strongly unequal gaps and form factors that are not proportional shift the threshold. For unrelated orbital matrices of the potential and the exchange, 97\% of the assigned readings are correct, and two adatom species must agree (Sec.~\ref{S-sec:assumptions}). The shift is large enough in the Rashba model to require a likelihood-ratio test with templates from a band-structure model. (v)~On a single connected Fermi surface, as for the $d$-wave octet, the rule fails at some vectors. (vi)~Self-consistent suppression of the gap near the adatom, with on-site pairing, changed none of the signs of the restricted rule. Longer-range pairing interactions and Kondo screening of the adatom moment, which would reduce the spin channels, are not included. (vii)~The tip must not perturb the sample beyond its own exchange field and time-reversal-even potentials, which Eq.~\eqref{S-eq:tipparity} covers. Stray fields of ferromagnetic tips create vortices and are avoided with antiferromagnetic tips. (viii)~The vortex rule for chiral superconductors requires resolved core states, a core at least about three coherence lengths from the edge, and a readout at the center of a site-centered core. On the four sites around a plaquette-centered core it fails near the crossing $J_0=J_1$ at $k_Fa=2.03$. (ix)~The phase meter needs exact templates with fitted couplings and an accurate band structure. With fixed band parameters a reading of $\cos\phi$ to 0.01 needs them to about 0.25\%. A joint fit of band parameters, phase and couplings recovers $\cos\phi$ within 0.01 for about 90\% of noiseless maps, and with noise its error comes within 8\% of that with the true band parameters. It reads $\cos\phi$ only, and $\sgn\sin\phi$ needs spin-orbit coupling and templates, or a field and templates. (x)~The calculations use lattice models with up to $576\times576$ sites, random band structures, disorder ensembles, and self-consistent gaps on small tori. Realistic band structures of specific materials, three-dimensional effects and the tip-sample junction beyond a filter are left for future work. (xi)~The adatom must scatter between the orbitals of the two pockets, and the tip must couple to both. Otherwise the interpocket signal disappears and a sign-independent background sets $\ln\Gamma$ (Sec.~\ref{S-sec:orbitals}). (xii)~For triplet pairing the contrast depends on the angle between the moment and the $\mathbf d$ vector and vanishes for a moment perpendicular to it. Only two triplet models were tested (Sec.~\ref{S-sec:triplet}). (xiii)~With more than two pockets, pairs that share an interpocket vector, such as concentric pockets, need templates from a band-structure model (Sec.~\ref{S-sec:threepockets}). (xiv)~Systematic differences between the maps of the two tip polarizations leak charge intensity into the spin channels, more strongly for weak exchange (Sec.~\ref{S-sec:noise}). (xv)~The adatom moment is static. A fluctuating moment reduces the spin signal by its mean polarization, and a moment without mean polarization or one that follows the tip gives none (Sec.~\ref{S-sec:trs}).

\end{document}